\documentclass[journal=jctcce,manuscript=article]{achemso}
\usepackage{graphicx} 
\usepackage{amsmath}
\usepackage{natbib}
\usepackage{tikz,lipsum,lmodern}
\usetikzlibrary {graphs}
\usepackage[most]{tcolorbox}
\usepackage{mathtools}
\usepackage{quantikz}
\usepackage{booktabs}
\usepackage[colorinlistoftodos, textsize=small]{todonotes}
\newcommand{\irfan}[1]{%
  \todo[inline,color=blue!40, author=Irfan]{#1}%
}

\usepackage{braket}

\title{Efficient quantum circuits for spin-adapted fermionic double excitation operators}

\author{Oskar Graulund Lentz Rasmussen}
\affiliation[SDU]{Department of Physics, Chemistry and Pharmacy, University of Southern Denmark, Campusvej~55, DK--5230 Odense M, Denmark}
\email{oskr@sdu.dk}

\author{Irfansha Shaik}
\affiliation{Kvantify Aps, Copenhagen, Denmark}

\author{Erik Kjellgren}
\affiliation[SDU]{Department of Physics, Chemistry and Pharmacy, University of Southern Denmark, Campusvej~55, DK--5230 Odense M, Denmark}

\begin{document}

\begin{abstract}
We present efficient and exact quantum circuits for spin-adapted fermionic double excitation operators. The circuits are based on a sector decomposition of the spin-adapted operators unlike previous approaches and use no ancilla qubits. We explain the principles of the sector decomposition and the construction of the new circuits. We also describe how agentic tools were used to accelerate the circuit discovery and optimization process. The new circuits use up to $80\%$ fewer two-qubit gates compared to previous circuits, significantly improving their viability in near-term quantum computing applications.  
\end{abstract}

\section{Introduction}

In non-relativistic quantum chemistry, the central problem is to find the wavefunction with the lowest eigenvalue of the electronic Hamiltonian.
It is known that \emph{true} wavefunctions of the electronic Hamiltonian fulfill the same symmetries as the electronic Hamiltonian\cite{Helgaker2000-tn}.
Namely, conservation of the number of electrons, $\hat{N}$, conservation of the $z$-axis projected spin, $\hat{S}_z$, and the total spin squared, $\hat{S}^2$.
Considerable effort has been put into developing ansatze for quantum chemistry that only consider two of the aforementioned symmetries, $\hat{N}$ and $\hat{S}_z$.
These ansatze come in different variants of Trotterized unitary coupled cluster (UCC) or ADAPT. 
These include the Trotterized UCC with fermionic operators\cite{Romero2019-qr,Grimsley2020-ie}, QEB-UCC\cite{yordanov2020efficient}, and the corresponding ADAPT variants, fermionic-ADAPT\cite{Grimsley2019-jp}, and QEB-ADAPT\cite{yordanov2020efficient,Yordanov2021-sp}.
These ansatze are able to converge to the lowest eigenvalue, however, if the lowest eigenvalue is another spin-state than the spin-state of interest, then they might variationally collapse to the spin-state with the lowest energy\cite{Bertels2022-av,Jain2026-ui,Magoulas2025-fa}.

Ansatze that solve the problem of variational collapse by preserving the $\hat{S}^2$ symmetry and thus guaranteeing finding a solution in the same spin-state as the reference have already been proposed. 
These ansatze include QNP\cite{Anselmetti2021-ch}, tUPS\cite{Burton2024-dl}, ADAPT with spin-adapted singles and pair-doubles\cite{Burton2023-sa,Jain2026-ui,Magoulas2025-fa}.
These ADAPT ansatze, including only spin-adapted singles and pair-doubles, have been shown to be prone to getting stuck in local minima\cite{Burton2023-sa,Jain2026-ui,Magoulas2025-fa}.
When spatial symmetry is enforced, the spin-adapted single excitation operators and pair-double excitation operators are not enough to form a universal set\cite{Magoulas2026-vj}. 
A way to alleviate these problems is to build an ADAPT pool that is more expressive by including all possible spin-adapted doubles\cite{Jain2026-ui,Magoulas2025-fa,Magoulas2026-vj}, or build a spin-adapted UCC expansion.
The remaining spin-adapted double excitation operators, beyond pair doubles, are,
\begin{align}
    \hat{A}_{PP}^{QR} &= \frac{1}{\sqrt{2}} \left(\hat{A}_{P \uparrow P \downarrow}^{Q \uparrow R \downarrow} - \hat{A}_{P \uparrow P \downarrow}^{Q \downarrow R \uparrow}\right)\label{eq:sa1}\\
    \hat{A}_{PQ}^{RR} &= \frac{1}{\sqrt{2}} \left(\hat{A}_{P \uparrow Q \downarrow}^{R \uparrow R \downarrow} - \hat{A}_{P \uparrow Q \downarrow}^{R \downarrow R \uparrow}\right)\label{eq:sa2}\\
    ^{[0]}\hat{A}_{PQ}^{RS} &= \frac{1}{2} \left(\hat{A}_{P \uparrow Q \downarrow}^{R \uparrow S \downarrow} - \hat{A}_{P \uparrow Q \downarrow}^{R \downarrow S \uparrow} - \hat{A}_{P \downarrow Q \uparrow}^{R \uparrow S \downarrow} + \hat{A}_{P \downarrow Q \uparrow}^{R \downarrow S \uparrow}\right)\label{eq:sa3}\\
    ^{[1]}\hat{A}_{PQ}^{RS} &= \frac{1}{\sqrt{3}} \left(\hat{A}_{P \uparrow Q\uparrow}^{R \uparrow S \uparrow} + \hat{A}_{P \downarrow Q\downarrow}^{R \downarrow S \downarrow} + \frac{1}{2} \left(\hat{A}_{P \uparrow Q\downarrow}^{R \uparrow S \downarrow} + \hat{A}_{P \uparrow Q\downarrow}^{R \downarrow S \uparrow} + \hat{A}_{P \downarrow Q\uparrow}^{R \uparrow S \downarrow} + \hat{A}_{P \downarrow Q\uparrow}^{R \downarrow S \uparrow}\right)\right)\label{eq:sa4}
\end{align}
These four operators together with pair-double excitations form the complete set of spin-adapted double excitation operators.
The first two operators are identical up to a sign through the relation $\hat{A}_{PP}^{QR} = - \hat{A}_{QR}^{PP}$.
Efficient implementation of these operators on state-vector simulators has been investigated\cite{Kjellgren2025-aa,Magoulas2025-op}, and used in state-averaged simulations\cite{Kjellgren2026-ve}.

To use the operators on quantum devices, a circuit representation of the operators needs to be constructed.
For single- and double-excitation non-spin-adapted fermionic operators and qubit-excitation-based operators, efficient circuits have been constructed by using the fact that the Jordan-Wigner mapping yields commuting Pauli strings\cite{yordanov2020efficient}, yielding circuits for the double excitation operators using only 13 $CX$ gates.
The double excitation circuits were later improved to 12 $CX$ gates using agentic optimization workflows\cite{Shaik2026-el}.
This technique has also been generalized to arbitrary excitation rank by Magoulas and Evangelista\cite{Magoulas2023-sv}.
These types of operators have also been generalized to work for complex rotation angles\cite{Harada2026-en}. 

The spin-adapted operators in Eqs. (\ref{eq:sa1})--(\ref{eq:sa4}) do not give a set of commuting Pauli strings when mapped using the Jordan-Wigner mapping, hence, the same techniques used for the non-spin-adapted fermionic operators cannot be directly applied.
The non-commuting constituent terms of the spin-adapted double excitation generators complicate their quantum circuit implementations. Previous approaches have relied on decompositions based on the Lie algebra of the generators \cite{Jain2026-ui, Magoulas2025-fa}. While those approaches produce exact circuits that commute with the $\hat{S}^2$ operator, the circuits are expensive. For example, the circuit for $\exp \left(\theta \, ^{[1]}\hat{A}_{PQ}^{RS} \right)$ costs more than $1000$ two-qubit gates in the implementation by Magoulas and Evangelista in Ref. \citenum{Magoulas2025-fa}.

In this work, we present new and efficient quantum circuits for the three spin-adapted double excitation operators $\exp \left(\theta \hat{A}_{PP}^{QR} \right)$, $\exp \left(\theta \, ^{[0]}\hat{A}_{PQ}^{RS} \right)$, and $\exp \left(\theta \, ^{[1]}\hat{A}_{PQ}^{RS} \right)$. The circuits were discovered and optimized with the help of agentic tools, and we have verified the correctness of the circuits extensively numerically and in part symbolically. The circuits are based on the sector decomposition that we explain in Sec. \ref{sec:sector_decompositions}. The optimized circuits use up to $80 \%$ fewer two-qubit gates compared to the previous best circuits in Ref. \citenum{Magoulas2025-fa} and use no ancilla qubits. The exact counts are summarized in Table \ref{table_gate_counts} where we report on two types of new circuits. The first type we call the intuitive circuits. We explain those in detail in the main text for the $\exp \left(\theta \hat{A}_{PP}^{QR} \right)$ operator, and in the appendix for the remaining two. The second type of circuit we call the optimized circuits. Those are circuits that either improve the intuitive circuits directly or rely on a construction different from the sector decomposition. Agentic tools were used extensively for this part, and we give an introduction to their use in the context of quantum circuit discovery and optimization in Sec. \ref{sec:circuit_discovery}. All our circuits use rotation angles that are linear in $\theta$ except for the optimized circuit for $\exp \left(\theta \, ^{[1]}\hat{A}_{PQ}^{RS} \right)$ where the rotation angles are still analytic.
\begin{table}
 \caption{The number of two-qubit gates ($CX$ / $CZ$) in the new quantum circuits with reductions reported in parentheses. Gates that implement the fermionic phase are not counted.}
 \label{table_gate_counts}
\begin{center}
\begin{tabular}{lccc} 
 \toprule
  Operator & Ref. \citenum{Magoulas2025-fa} & This work, intuitive & This work, optimized\\ 
 \cmidrule(lr){1-4}
 $\exp \left(\theta \hat{A}_{PP}^{QR} \right)$ & \phantom{0}$72$ & \phantom{0}$48$ $(-33.3\%)$ & \phantom{0}$35$ $(-51.4\%)$\\ 
 $\exp \left(\theta \, ^{[0]}\hat{A}_{PQ}^{RS} \right)$ & $352$ & $174$ $(-50.6\%)$ & $104$ $(-70.5\%)$\\ 
 $\exp \left(\theta \, ^{[1]}\hat{A}_{PQ}^{RS} \right)$ & $1042$ & $376$ $(-63.9\%)$ & $206$ $(-80.2\%)$\\
 \bottomrule
\end{tabular}
\end{center}
\end{table}
%

\section{Circuit Discovery using Agentic tools} \label{sec:circuit_discovery}

In recent months, there has been significant progress in large language models (LLMs) and agentic tools (LLMs with tool calling), helping rapid advances in a wide range of domains~\cite{RomeraParedes2024-funsearch,Novikov2025-alphaevolve,Gottweis2026-coscientist,Swanson2025-virtuallab}.
The use of agentic tools for improving quantum circuits is growing rapidly~\cite{Gu2026-llmcircuits,Khattar2026-verifiable,Long2026-ecdsafail,Crichigno2026-agents}. Recently, Shirobokov et al.~\cite{Shirobokov2026-verified} used the freedom in the algorithm specification (correctness only on physically allowed states and up to an error epsilon, with proofs checked in Lean) to significantly reduce the fault tolerant cost using AI agents.
Similarly, often one does not need the exact circuits for some applications. For example, Mantilla Calderón et al.~\cite{MantillaCalderon2026-tgates} only require the energy to be within chemical accuracy, and they took advantage of this freedom (product formula structure and the synthesis precision of each rotation) to significantly reduce the T-gate cost of the final circuit. Agentic tools have been used in other quantum simulation and chemistry problems. Crichigno and Flammia~\cite{Crichigno2026-agents} used agentic loops for quantum simulation compilation (fermion-to-qubit encodings, layout, and synthesis of $CX$-phase circuits using phase polynomial equivalences), Finger et al.~\cite{Finger2026-discovery} used them to evolve ansatz algorithms for molecular ground states, and Shaik~\cite{Shaik2026-el} used LLMs to speed up the discovery loop for the optimization of the double qubit excitation operator resulting in an efficient implementation with just 12 $CX$ gates using existing compilers.
Also, Magoulas and Evangelista~\cite{Magoulas2025-fa} have used LLMs to infer candidate closed-form expressions for the Wei-Norman angles from Fourier series for the spin-adapted double excitation operators.

\subsection{Compilation}

Current compilers can be broadly divided into two categories, optimal~\cite{ShaikvdP2023,shaikvdP2025cliffordsynthesis,shaikvdP2026cliffordsynthesisplanning,Tan2020-olsq,Patel2008-linear,Amy2019-cnotphase} and heuristic~\cite{qiskit,Sivarajah2021-tket,Duncan2020-pyzx,Nam2018-automated,Hietala2021-voqc,Younis2021-bqskit}. While they both preserve the unitary of the input, they differ in whether the result is guaranteed to be optimal in some circuit metric.
While heuristic compilers are efficient and optimal compilers give guarantees on small instances, both target a specific unitary given by some algorithm i.e., given an input circuit synthesize an equivalent circuit that is better in some metric.
Moreover, they only see the circuit after the high-level gates have been decomposed, so the choices made in that decomposition are already fixed. For the spin-adapted operators in this paper, thousands of compiler runs on finished circuits (e.g., with Qiskit~\cite{qiskit}, TKET~\cite{Sivarajah2021-tket} and PyZX~\cite{Duncan2020-pyzx}) reduced the depth but not the two-qubit gate count.
Interestingly, there is an enormous freedom in many steps of the compilation pipeline.
From the specification of the algorithms to formulation of the high-level gates,
one can take several steps to reduce the resources.

\subsection{Agentic set up}

\begin{figure}[ht]
  \centering
  \includegraphics[width=0.85\linewidth]{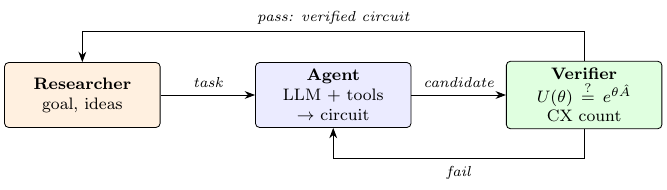}
  \caption{Researcher-guided agentic loop. The agent proposes and implements a circuit; an independent verifier compares its full unitary with $\exp \left( \theta\hat A\right)$ for 1000 values of $\theta\in[-4\pi,4\pi]$ (maximum entry-wise error below $10^{-9}$, no global-phase freedom) and counts $CX$ gates from the QASM. Failures go back to the agent; verified circuits go to the researcher, who steers the next iteration.}
  \label{fig:agentic-loop}
\end{figure}

We used agentic tools (LLMs with tool calling) in a loop guided by a researcher (Fig.~\ref{fig:agentic-loop}).
In particular, we used the frontier models Claude Opus 5.5, GPT-6.1 Sol, Gemini Carbon, and Kimi k3 in a coding-agent environment (for example, VS Code)
where they could read and write files, execute Python,
and call standard libraries.
We primarily used Qiskit~\cite{qiskit} for circuit construction, synthesis of uniformly controlled rotations, and transpilation.
For numerical and symbolic manipulation of the spin-adapted generators and rotation angles, we used SciPy~\cite{Virtanen2020-scipy} and SymPy~\cite{Meurer2017-sympy}.
For small constraint problems, we used Z3~\cite{deMoura2008-z3}.

The researcher fixes the target operator, the specification (exactly $\exp \left( \theta\hat A  \right)$ on all inputs and for all $\theta$),
and the cost metric (for example, $CX$ count), and proposes a direction.
The agent turns a direction into code: it builds candidate circuits,
writes small search routines when a component must be found rather than derived, and reports gate counts and depths.
Verification is crucial for agentic discovery loops (see Fig.~\ref{fig:agentic-loop}).
Since the operators act on at most eight qubits, the verification step is cheap and exhaustive over the computational basis,
so aggressive rewrites can be explored safely.

The key structural idea behind the construction of the new spin-adapted circuits is the \textit{sector decomposition} that we describe in detail in Sec.~\ref{sec:sector_decompositions}. A feature of the sector decomposition is that it avoids many separate controlled rotations. At a high-level, once the \textit{frame unitary} $U$ (introduced below) is fixed,
the $\theta$-dependence reduces to a single uniformly controlled rotation,
and the remaining freedom lies in $\theta$-independent parts
that the agent can vary and test independently: which parities or features define the sectors,
how the frame is realized (e.g., the search-based frame for the isolated sector of $\exp(\theta \,^{[1]}\hat A_{PQ}^{RS})$, Sec.~\ref{sec:1_a_pqrs_frame}), and how the uniformly controlled rotations are decomposed.
In addition to the sector decomposition, a few other ideas worked for the optimized circuits:
\begin{itemize}
    \item Sharing a single frame by all sectors and taking advantage of zero inputs i.e., where the operator does not act (Sec.~\ref{sec:0_a_pqrs_circuit}).
    \item Expanding the $\theta$-dependent phases over AND features, applied with relative-phase Toffoli gates, instead of only linear parities, for a cheaper uniformly controlled rotation decomposition (Sec.~\ref{sec:ppqr_circuit}).
    \item An Euler-like decomposition that reuses the $\exp \left( \theta \, ^{[0]}\hat A_{PQ}^{RS}\right)$ circuit for $\exp \left( \theta \, ^{[1]}\hat A_{PQ}^{RS} \right)$, followed by cancelling commuting $CX$ pairs across whole blocks (Sec.~\ref{sec:1_a_pqrs_circuit}).
\end{itemize}

\section{Sector decomposition} \label{sec:sector_decompositions}
The authors of Ref. \citenum{Magoulas2025-fa} use the Wei-Norman decomposition for an exact factorization of the spin-adapted double excitation operators in terms of basis elements of their Lie algebras. The simplest operator $\exp \left( \theta \hat{A}_{PP}^{QR} \right)$ is written as a product of 5 factors. Each factor is either a normal double excitation operator or a controlled ditto, resulting in many multicontrolled rotations. The multicontrolled rotations are costly and account for many of the total number of two-qubit gates when decomposed: roughly $80\%$ of the 72 $CX$s in the circuit for $\exp\left(\theta \hat{A}_{PP}^{QR} \right)$. Similarly, for $\exp \left(\theta \, ^{[0]}\hat{A}_{PQ}^{RS} \right)$ and $\exp \left( \theta \, ^{[1]}\hat{A}_{PQ}^{RS}\right)$, the decompositions account for roughly $89\%$ and $85\%$ of the $352$ and $1042$ two-qubit gates, respectively.

The lower cost of the circuits that we present in this work can be attributed partly to the fact that they use fewer separated, multicontrolled rotations. We realize this by using a different operator decomposition. As a specification, we require our circuit to be exact, i.e., equal to $\exp \left(\theta \hat{A} \right)$ on all inputs and for all $\theta$. However, the specification only fixes what $\exp \left(\theta \hat{A} \right)$ does, and not how it is implemented. 

We decompose the spin-adapted operators using what we call the sector decomposition. The sector decomposition uses the fact that determinants can be partitioned into different \textit{sectors} based on how they transition under the action of the spin-adapted operator. On each sector, the spin-adapted operator will act differently, and it can be decomposed as a product of \textit{sector operators},
\begin{equation} \label{eq:sector_dec}
    \exp \left(\theta \hat{A} \right) = \prod_j \exp \left(\theta \hat{A}_j \right).
\end{equation}
Here, the index $j$ runs over all sectors, and $\exp \left(\theta \hat{A}_j \right)$ is a sector operator which acts the same as $\exp \left(\theta \hat{A} \right) $ on sector $j$, but as the identity outside of it. The sector operators can be viewed as different blocks of $\exp \left(\theta \hat{A} \right)$ in its block-diagonal matrix form (the fermionic phase will complicate things, but we can always consider the operators in their qubit forms as we explain in Sec.~\ref{sec:transformation_to_qubit}). There is some freedom in how the partitioning into sectors is done: at a coarse level the sectors could be based just on the number of electrons, but it might make sense to do a finer partitioning. We provide concrete examples when we explain the circuits for the spin-adapted operators in later sections.

On some sectors, the spin-adapted operator may act simply as a plain double excitation operator, and the implementation of the circuit for the corresponding sector operator is simple. We do not consider the sectors in isolation, however. Instead, we aim to perform a unitary transformation of $\exp \left(\theta \hat{A}\right)$ which transforms all the sector operators in such a way that their exponentials are realized with a rotation on the same qubit:
\begin{equation} \label{generator_transformation}
    U \exp \left(\theta \hat{A} \right) U^{\dagger} = \prod_j \exp \left( -i\theta Y \times P_j  \right).
\end{equation}
Here, $P_j$ is a projection operator, possibly multiplied by a sector-dependent factor. The projection implies that the rotation is implemented as a controlled $R_y$ gate, and the control qubits and control state will depend on the sector. In other words, we construct one $\theta$-independent \emph{frame} (the $U$ in Eq.~\eqref{generator_transformation}) which moves all the rotations of different determinants onto one qubit. Then all the $\theta$ dependence is a single multiplexed / uniformly controlled rotation on that qubit. 
The great advantage of the sector decomposition when combined with the transformation by the frame unitary is exactly that it allows the rotations to be realized with a single multiplexed gate instead of many separate, multicontrolled rotations like the Wei-Norman-based circuits. Of course, the frame unitary should be realizable as a quantum circuit and not excessively costly. We show and explain implementations in later sections.

\section{Qubit single and double excitations: illustrative examples}
We will illustrate our approach to explaining the construction of the spin-adapted quantum circuits with some simpler examples first. In general, however, we shall look at how an anti-Hermitian generator $\hat{A}$ changes under conjugation by unitaries $U_1, U_2, \ldots ,U_m$ that admit known and efficient quantum circuit constructions
\begin{equation} \label{eq:the_first}
    \hat{A} \rightarrow U_m\ldots U_2 U_1 \hat{A} U_1^{\dagger} U_2^{\dagger} \ldots U_m^{\dagger}.
\end{equation}
In the language of the previous section, $U_m \cdots U_2 U_1$ is the frame that we denoted simply by $U$ in Eq.~\eqref{generator_transformation}. The frame is the unitary which changes $\hat{A}$ such that $\exp(\theta U_m\ldots U_2 U_1 \hat{A} U_1^{\dagger} U_2^{\dagger} \ldots U_m^{\dagger})$ is implementable as a single uniformly controlled rotation. The relation
\begin{equation} \label{construction_approach}
 \exp(\theta \hat{A}) = U_1^{\dagger} U_2^{\dagger} \ldots U_m^{\dagger} \exp(\theta U_m\ldots U_2 U_1 \hat{A} U_1^{\dagger} U_2^{\dagger} \ldots U_m^{\dagger}) U_m \ldots U_2 U_1
\end{equation}
then provides the recipe for how to construct the quantum circuit.
\subsection{Notational remarks}
Before continuing, we shall briefly explain the notational style that we use in the remainder of the text. In general, we explicitly label all qubits in the systems that we consider, and we tag associated quantum states and operators with the labels. For example, for a two-qubit system with qubits labelled $x$ and $y$, we write the zero state as $\ket{0_x 0_y}:= \ket{0_x} \otimes \ket{0_y}$ or $\ket{0_y 0_x}$. The dimension of the full Hilbert space should be clear in all cases, and we sometimes omit tensor products with identities. For example, we might write the projection onto the zero state of qubit $x$ for the two-qubit system as $\ket{0_x}\bra{0_x}$ instead of $I_{y} \otimes \ket{0_x}\bra{0_x}$. Therefore, if an operator does not contain labels for all qubits in the system, identities on unreferenced qubits are assumed. We also use the shorthand notation $I_{yx} = I_{y} \otimes I_x$, and for any two operators or matrices $A$ and $B$, $AB = A \times B$ always refers to composition or matrix multiplication and not to a tensor product. In some cases, this will be the same in our notation, however, e.g. $A_y B_x = (A_y \otimes I_x)  (I_y \otimes B_x)= A_y \otimes B_x$.

We use uppercase letters $P$, $Q$, $R$, and $S$ for spatial orbital indices, and $\cdot \uparrow$ and $\cdot \downarrow$ for spin orbital indices with $\uparrow$ and $\downarrow$ denoting alpha and beta electron spin, respectively. In the Jordan-Wigner (JW) mapping which we assume throughout the article, a spin orbital is represented by a qubit, and we use the terms qubit / spin orbital interchangeably. Lowercase letters $x$, $y$, $v$, and $w$ are used as general qubit indices.

\subsection{Qubit single excitation}
As a first introductory example, we briefly explain and verify the well-known quantum circuit for the qubit single excitation operator $\exp\left(\theta \hat{B}_x^y\right)$ which is constructed from two $CX$ gates and a $CR_y$ gate\cite{yordanov2020efficient}. In the context of the sector decomposition, we can regard this operator as consisting of a single non-trivial sector which includes the determinants with only one electron: $\ket{1_y0_x}$ and $\ket{0_y1_x}$. Equivalently, we can say that the sector includes the determinants where $\pi_{xy} := n_x \oplus n_y$ is $1$, where $n_x$ and $n_y$ are the occupation numbers of the spin orbitals $x$ and $y$.

The anti-Hermitian generator is
\begin{equation} \label{qubit_single_exci}
    \hat{B}^{y}_{x} = \hat{b}^{\dagger}_y \hat{b}_x - \hat{b}^{\dagger}_x \hat{b}_y = \ket{1_y 0_x} \bra{0_y 1_x} - \ket{0_y 1_x} \bra{1_y 0_x},
\end{equation}
for boson creation (annihilation) operators $\hat{b}^{\dagger}_i$ ($\hat{b}_i$), and with the JW mapping implied in the second equality. Conjugation with $CX_{x \rightarrow y}$ (control $\rightarrow$ target) yields
\begin{align} \label{qubit_single_excitation_parity_basis}
\begin{split}
    CX_{x \rightarrow y} \hat{B}^{y}_{x}  CX_{x \rightarrow y} &= \ket{1_y 0_x} \bra{1_y 1_x} - \ket{1_y 1_x} \bra{1_y 0_x} \\
    &= \ket{1_y} \bra{1_y} \otimes \ket{0_x} \bra{1_x} -\ket{1_y} \bra{1_y} \otimes \ket{1_x} \bra{0_x} \\
    &= \ket{1_y} \bra{1_y} \otimes \left(\ket{0_x} \bra{1_x} - \ket{1_x} \bra{0_x}\right) \\
    &= \ket{1_y} \bra{1_y} \otimes \left(-iY_x\right).
\end{split}
\end{align}
For every unitary that we conjugate with, we will be adding that unitary to the quantum circuit that implements the exponential of the generator, following Eq.~\eqref{construction_approach}. The effect of $CX_{x \rightarrow y}$ on a statevector is to encode the parity of qubits $x$ and $y$ on qubit $y$, i.e. $y$ will store $\pi_{xy}$. Therefore, we say that the operator in Eq.~\eqref{qubit_single_excitation_parity_basis} applies $-iY$ to qubit $x$ if the parity of the pair $\{x, y \}$ is $1$. We express Eq.~\eqref{qubit_single_excitation_parity_basis} in an alternative way as
\begin{equation} \label{cond_notation}
    CX_{x \rightarrow y} \hat{B}^{y}_{x}  CX_{x \rightarrow y} = [\pi_{xy}=1] (-iY_x),
\end{equation}
where $[\pi_{xy}=1]$ is to be understood as a condition: it is equal to the identity if $\pi_{xy}=1$; otherwise it vanishes. Throughout the article, any condition $[\cdot]$ always refers to the input state that Eq.~\eqref{construction_approach} is applied to unless otherwise stated. In the present example, $\pi_{xy}$ refers to the parity of the pair $\{x, y \}$ \textit{before} the transformation by $CX$ and not after.

\begin{figure}
    \centering
    \includegraphics[width=0.3\linewidth]{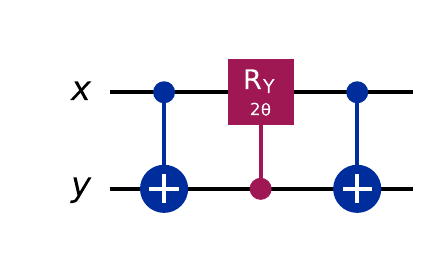}
    \caption{The quantum circuit for $\exp \left(\theta \hat{B}_x^y \right)$}
    \label{fig:singles}
\end{figure}

From Eq.~\eqref{qubit_single_excitation_parity_basis}, we arrive at the usual quantum circuit for $\exp\left(\theta \hat{B}^{y}_{x}\right)$ with only a few extra steps. Exponentiating $\theta \times \left(\mathrm{CX}_{x \rightarrow y} \hat{B}^{y}_{x}  \mathrm{CX}_{x \rightarrow y}\right)$ for some rotation angle $\theta$ gives
\begin{align} \label{controlled_ry}
\begin{split}
    \exp\left(\theta \left(CX_{x \rightarrow y} \hat{B}^{y}_{x}  CX_{x \rightarrow y}\right)\right) &= \sum_{n=0}^{\infty} \frac{\left( \ket{1_y} \bra{1_y} \otimes (- \theta iY_x)\right)^n}{n!}  \\
    &= I_{yx} + \ket{1_y} \bra{1_y} \otimes \sum_{n=1}^{\infty} \frac{\left(-i \theta Y_x\right)^n}{n!} \\
    &= I_{yx}  - \ket{1_y} \bra{1_y} + \ket{1_y} \bra{1_y} \otimes \exp\left(-i\theta Y_x\right).
\end{split}
\end{align}
Eq.~\eqref{controlled_ry} is $R_y\left(2\theta\right):= \exp\left(-i\theta Y\right)$ applied to qubit $x$ if qubit $y$ is in the one state, and it is the identity otherwise: i.e. a $CR_y$ gate. Using Eq.~\eqref{construction_approach} with a single unitary $U_1 = CX_{x \rightarrow y}$, the circuit construction is then clear. The circuit is shown in Fig.~\ref{fig:singles}.

\subsection{Qubit double excitation}
\begin{figure}
    \centering
    \includegraphics[width=0.35\linewidth]{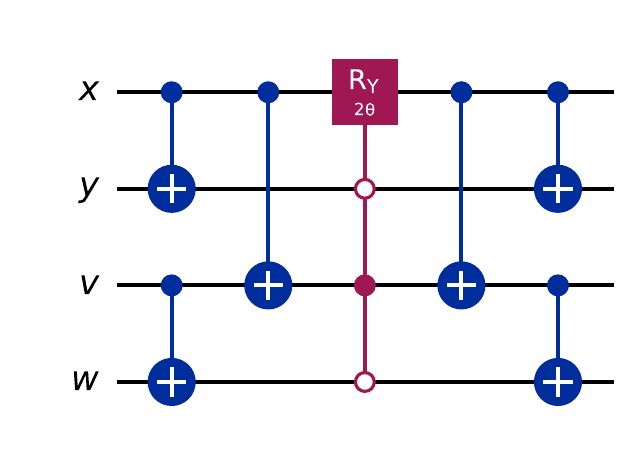}
    \caption{The quantum circuit for $\exp \left(\theta \hat{B}_{xy}^{vw} \right)$}
    \label{fig:double}
\end{figure}

As a last introductory example, we also look at the qubit double excitation operator $\exp\left(\theta \hat{B}_{xy}^{vw}\right)$. We can regard this operator as consisting of a single non-trivial sector with determinants characterized by the parities $\pi_{xy} = \pi_{vw} = 0$ and $\pi_{xv} = 1$. The generator is
\begin{align} \label{qubit_double_exci}
\begin{split}
    \hat{B}_{xy}^{vw} &= \hat{b}^{\dagger}_v \hat{b}^{\dagger}_w \hat{b}_y \hat{b}_x - \hat{b}^{\dagger}_x \hat{b}^{\dagger}_y \hat{b}_w \hat{b}_v \\
    &= \ket{1_v 1_w 0_y 0_x} \bra{0_v 0_w 1_y 1_x} - \ket{0_v 0_w 1_y 1_x} \bra{1_v 1_w 0_y 0_x}.
\end{split}
\end{align}
Encoding the parities of the pairs $\{x, y\}$ and $\{v, w\}$ on $y$ and $w$ with the transformation $U_1 := CX_{x \rightarrow y} CX_{v \rightarrow w}$, we get
\begin{align} \label{qubit_double_excitation_parity_basis}
\begin{split}
    U_1\hat{B}_{xy}^{vw}U_1^{\dagger} &= \ket{1_v 0_w 0_y 0_x} \bra{0_v 0_w 0_y 1_x} - \ket{0_v 0_w 0_y 1_x} \bra{1_v 0_w 0_y 0_x} \\ &=
     \ket{0_w 0_y} \bra{0_w 0_y} \otimes \left(\ket{1_v 0_x} \bra{0_v 1_x} - \ket{0_v 1_x} \bra{1_v 0_x}\right) \\ &=
     \ket{0_w 0_y} \bra{0_w 0_y} \otimes \hat{B}^{v}_{x},
\end{split}
\end{align}
where the qubits have been reordered in the second and last equality to emphasize that this is a single qubit excitation between qubits $v$ and $x$ conditioned on $y$ and $w$ being in the zero states. Since $y$ and $w$ encode the parities of their respective qubit pairs, we can write this with the conditional notation introduced in Eq.~\eqref{cond_notation} as
\begin{equation}
    U_1\hat{B}_{xy}^{vw}U_1^{\dagger} = [\pi_{xy} = 0] [\pi_{vw}=0] \hat{B}^{v}_{x},
\end{equation}
where we now have two conditions that must be met for the operator to be non-vanishing. Taking the exponential gives (notice the similarity with Eq.~\eqref{controlled_ry})
\begin{equation} \label{qubit_double_exci_central_part}
    \exp\left(\theta U_1\hat{B}_{xy}^{vw}U_1^{\dagger} \right) = I_{wyvx} -  \ket{0_w 0_y} \bra{0_w 0_y} + \ket{0_w 0_y} \bra{0_w 0_y} \otimes \exp\left(\theta \hat{B}_x^v\right),
\end{equation}
which is a qubit single excitation between qubits $x$ and $v$ controlled on qubits $y$ and $w$ being in the zero states. This can be implemented with a circuit similar to the circuit for $\exp\left(\theta \hat{B}_x^v\right)$ discussed in the previous section: adding two extra control qubits to the central $CR_y$ (giving a $C^3R_y$ gate) will give Eq.~\eqref{qubit_double_exci_central_part}. Following Eq.~\eqref{construction_approach}, conjugating with $CX_{x \rightarrow y} CX_{v \rightarrow w}$ then gives the circuit construction for $\exp\left(\theta \hat{B}_{xy}^{vw}\right)$. The circuit is shown in Fig.~\ref{fig:double}.

In general, for some anti-Hermitian $\hat{A}$, an operator $\exp\left([\mathrm{conditions}] \theta \hat{A}\right)$ in our notation can be realized by applying $\exp\left(\theta \hat{A}\right)$ if the conditions are met, and the identity if they are not. This can generally be accomplished via multicontrolled gates so long as the conditions are encoded on one or more qubits.

\section{Fermionic phase} \label{sec:transformation_to_qubit}
Due to the fermionic phase that arises from the anticommutation relations of the fermionic annihilation and creation operators, the spin-adapted fermionic operators depend on the ordering of the spatial orbitals while the qubit counterparts do not. By qubit counterparts, we mean the same operators as in Eqs.~\eqref{eq:sa1}-\eqref{eq:sa4}, but with all fermionic double excitations replaced with qubit excitations. We denote them $\hat{B}_{PP}^{QR}$, $\hat{B}_{PQ}^{RR}$, $ ^{[0]}\hat{B}_{PQ}^{RS}$, and $^{[1]}\hat{B}_{PQ}^{RS}$.

Expanding the spin-adapted fermionic operators in terms of Pauli strings in the JW mapping, one may arrive at the qubit operators by replacing all Pauli $Z$ operators with identities. We call the unitary which performs this transformation the fermionic layer, $F$: 
\begin{equation} \label{eq:fermion_to_qubit}
    F \hat{A} F^{\dagger} = \hat{B}
\end{equation}
This decomposition allows us to treat the core parts of the fermionic operators - i.e., the rotations between states - without any reference to the fermionic phase or the qubit ordering. We provide recipes for constructing the fermionic layers for the spin-adapted operators in later sections for particular qubit orderings. With the fermionic layers in place, we can then focus on finding quantum circuit implementations of the spin-adapted \textit{qubit} operators $\exp \left(\theta \hat{B}_{PP}^{QR} \right)$ etc. In this section, we explain the general principles for how the transformation to the qubit form can be done.

First, consider the fermionic single excitation generator $\hat{A}_{x}^{y}$,
\begin{equation} \label{fermionic_single_excitation_generator}
    \hat{A}_{x}^{y} = \hat{a}^{\dagger}_{y} \hat{a}_{x} - \hat{a}^{\dagger}_{x} \hat{a}_{y}. 
\end{equation}
The annihilation and creation operators $\hat{a}_j$ and $\hat{a}_j^{\dagger}$ in the JW mapping can be written in terms of Pauli strings as\cite{yordanov2020efficient}
\begin{align}
    \hat{a}_j &= I_{>j} \otimes \frac{1}{2} \left( X_j + iY_j \right) \otimes Z_{< j}, \\
    \hat{a}_j^{\dagger} &= I_{>j} \otimes \frac{1}{2} \left( X_j - iY_j \right) \otimes Z_{< j},
\end{align}
where we have used the notation $I_{>j}$ to denote the Pauli string with identities on all qubits with indices greater than $j$, and similarly for $Z_{<j}$ with the Pauli $Z$ operator. The bosonic operators $\hat{b}_j$ and $\hat{b}^{\dagger}_j$ are the same but with identities on \textit{all} qubits except $j$. For convenience, we define $Q:= \frac{1}{2} \left(X + i Y \right) = \ket{0}\bra{1}$ (not to be confused with a spatial orbital index). Some useful relations that we will be using are
\begin{gather}
    QZ  = -Q, \quad ZQ = Q, \quad ZQ^{\dagger} = -Q^{\dagger}, \quad Q^{\dagger}Z = Q^{\dagger}, \\
    CZ (Q\otimes Z) CZ = Q \otimes I, \quad CZ (Q^{\dagger}\otimes Z) CZ = Q^{\dagger} \otimes I. \label{cz_identities}
\end{gather}

As an example, we look at $\hat{A}_{x}^{y}$ for a system with five qubits and $y = 4$ and $x = 2$ as the \textit{active qubits}. The first term $\hat{a}^{\dagger}_{y} \hat{a}_{x}$ is:
\begin{align} \label{phase_five_qubit_example}
    \begin{split}
        \hat{a}^{\dagger}_{y} \hat{a}_{x} = \hat{a}^{\dagger}_{4} \hat{a}_{2} &= 
        (I_5 \otimes Q^{\dagger}_4 \otimes Z_3 \otimes Z_2 \otimes Z_1) \\
        & \times  (I_5 \otimes I_4 \otimes I_3 \otimes Q_2 \otimes Z_1) \\
        &= I_5 \otimes Q^{\dagger}_4 \otimes Z_3 \otimes Q_2 \otimes I_1.
    \end{split}
\end{align}
A $Z$ operator appears on qubit $3$ in the product, so we say that qubit $3$ \textit{contributes with a phase} in $\hat{A}_{2}^{4}$. It follows from Eq.~\eqref{cz_identities} that conjugating with $CZ_{2,3}$ or $CZ_{4,3}$ will change the $Z$ operator on qubit $3$ to the identity:
\begin{align}
\begin{split}
    CZ_{2,3} \left(\hat{a}^{\dagger}_{4} \hat{a}_{2} \right) CZ_{2,3} &= CZ_{2,3} (I_5 \otimes Q^{\dagger}_4 \otimes Z_3 \otimes Q_2 \otimes I_1) CZ_{2,3} \\
    &= I_5 \otimes Q^{\dagger}_4 \otimes I_3 \otimes Q_2 \otimes I_1.
\end{split}
\end{align}
We shall say that the conjugation makes qubit $3$ \textit{$Z$-free}. The same is the case for the Hermitian conjugate $\hat{a}^{\dagger}_{2} \hat{a}_{4}$, so conjugating $\hat{A}_{2}^{4}$ with $CZ_{2,3}$ will change it to its qubit form,
\begin{equation}
    CZ_{2,3} \left( \hat{A}_{2}^{4} \right) CZ_{2,3} = \hat{B}_{2}^{4}.
\end{equation}

The generalization to arbitrary qubit numbers and indices $x$ and $y$ is straightforward. From Eq.~\eqref{phase_five_qubit_example}, it is clear that $Z$ operators will appear on all qubits with indices between $x$ and $y$, exclusive. Every such qubit needs a $CZ$ if we wish to transform to the qubit form. Also, the relative order of $x$ and $y$ does not matter: $x < y$ and $y < x$ both give the same result. Finally, instead of using a $CZ$ for every qubit between $x$ and $y$, we can, equivalently, accumulate the parity of those qubits with a $CX$ staircase followed by a single $CZ$ on $x$ or $y$.

The treatment of the fermionic double excitation generator,
\begin{equation} \label{fermionic_double_exci}
    \hat{A}_{xy}^{vw} = \hat{a}^{\dagger}_v \hat{a}^{\dagger}_w \hat{a}_{y} \hat{a}_{x} - \hat{a}^{\dagger}_x \hat{a}^{\dagger}_y \hat{a}_{w} \hat{a}_{v},
\end{equation}
is similar, but the relative order of the qubits $x$, $y$, $v$, and $w$ makes a difference. We look at an example with $9$ qubits. Take $x = 2$, $y = 4$, $v = 6$ and $w = 8$ as the active qubits. The first term $\hat{a}^{\dagger}_v \hat{a}^{\dagger}_w \hat{a}_{y} \hat{a}_{x}$ in Eq.~\eqref{fermionic_double_exci} is
\begin{align} \label{fermionic_double_exci_paulis}
\begin{split}
    \hat{a}^{\dagger}_v \hat{a}^{\dagger}_w \hat{a}_{y} \hat{a}_{x} = \hat{a}^{\dagger}_6 \hat{a}^{\dagger}_8 \hat{a}_{4} \hat{a}_{2}
    &= (I_9 \otimes I_8 \otimes I_7 \otimes Q^{\dagger}_6 \otimes Z_5 \otimes Z_4 \otimes Z_3 \otimes Z_2 \otimes Z_1) \\
    & \times (I_9 \otimes Q^{\dagger}_8 \otimes Z_7 \otimes Z_6 \otimes Z_5 \otimes Z_4 \otimes Z_3 \otimes Z_2 \otimes Z_1) \\
    & \times (I_9 \otimes I_8 \otimes I_7 \otimes I_6 \otimes I_5 \otimes Q_4 \otimes Z_3 \otimes Z_2 \otimes Z_1) \\
    & \times (I_9 \otimes I_8 \otimes I_7 \otimes I_6 \otimes I_5 \otimes I_4 \otimes I_3 \otimes Q_2 \otimes Z_1) \\
    & = I_9 \otimes Q_8^{\dagger} \otimes Z_7 \otimes Q_6^{\dagger} \otimes I_5 \otimes 
    Q_4 \otimes Z_3 \otimes Q_2 \otimes I_1.
\end{split}
\end{align}
A $Z$ operator appears on every non-active qubit that has an odd number of active qubits "on its left side" (i.e. the value of the index of the non-active qubit is less than the values of the indices of an odd number of active qubits). This is generally the case regardless of the ordering of the active qubits. For example, a $Z$ appears on qubit $3$ above because three qubits $y$, $v$, and $w$ are on its left side. In this case, $\hat{a}^{\dagger}_v \hat{a}^{\dagger}_w \hat{a}_{y} \hat{a}_{x}$ (and therefore $\hat{A}_{xy}^{vw}$) can be transformed to its qubit form by conjugating with $CZ$s between any of the active qubits and qubits $3$ and $7$. However, if we exchange the indices of $x$ and $y$ or $v$ and $w$ but not both, a minus sign will be introduced, and the same conjugation will transform $\hat{A}_{xy}^{vw}$ to $-\hat{B}_{xy}^{vw}$. Therefore, if $y < x$ or $w < v$, but not both, we also need to take care of a minus sign. This can be done simply by conjugating with a $Z$ operator on one of the active qubits.

When dealing with the spin-adapted fermionic operators, the main difference from the example above is that those operators are sums of double excitation generators, so the fermionic layer should transform multiple generators to their qubit forms simultaneously.

\section{Results}
In this section, we present exact, ancilla-free quantum circuits for the qubit forms of the spin-adapted excitation operators $\exp \left(\theta \hat{A}_{PP}^{QR} \right)$, $\exp \left(\theta \, ^{[0]} \hat{A}_{PQ}^{RS} \right)$, and $\exp \left(\theta \, ^{[1]} \hat{A}_{PQ}^{RS} \right)$. $\hat{A}_{QR}^{PP} = -\hat{A}_{PP}^{QR}$ so the treatment of $\exp \left(\theta \hat{A}_{PP}^{QR} \right)$ generalizes to $\exp \left(\theta \hat{A}_{QR}^{PP} \right)$. The circuits are based on the sector decomposition described in Sec.~\ref{sec:sector_decompositions}, and all rotation angles are linear in $\theta$ except in the the optimized circuit for $\exp \left(\theta \, ^{[1]} \hat{A}_{PQ}^{RS} \right)$.

We explain the construction of the intuitive circuit for $\exp \left(\theta \hat{A}_{PP}^{QR} \right)$ in detail while thorough explanations for $\exp \left(\theta \, ^{[0]} \hat{A}_{PQ}^{RS} \right)$ and $\exp \left(\theta \, ^{[1]} \hat{A}_{PQ}^{RS} \right)$ are given in Appendices \ref{app:0_a_pqrs} and \ref{app:1_a_pqrs}. For all three operators, we describe how to construct the fermionic layer. We also briefly outline the differences between the intuitive circuits and the optimized circuits. QASM code for all circuits is available at https://doi.org/10.5281/zenodo.25087730.

\subsection{$\hat{A}_{PP}^{QR}$}
We consider the spin-adapted generator $\hat{A}_{PP}^{QR}$ from Eq.~\eqref{eq:sa1} first. It is repeated here for convenience:
\begin{equation*}
    \hat{A}_{PP}^{QR} = \frac{1}{\sqrt{2}} \left(\hat{A}_{P \uparrow P \downarrow}^{Q \uparrow R \downarrow} - \hat{A}_{P \uparrow P \downarrow}^{Q \downarrow R \uparrow}\right).
\end{equation*}

\begin{figure}
    \centering
    \includegraphics[width=0.44\linewidth]{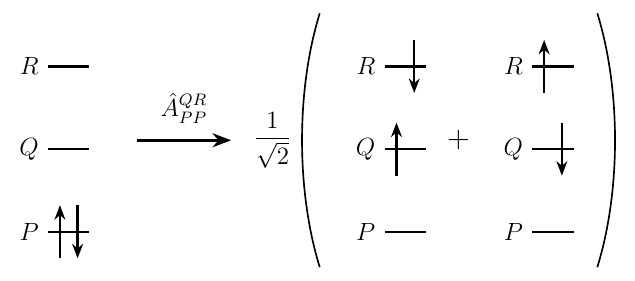}
    \caption{Graphical representation of how the operator $\hat{A}_{PP}^{QR}$ works on a reference state.}
    \label{fig:A_PPQR_graphical}
\end{figure}

The effect of $\hat{A}_{PP}^{QR}$ on a reference state with two electrons in the spatial orbital $P$ is illustrated in Fig.~\ref{fig:A_PPQR_graphical}. We assume a blocked spin-order in the determinant representation where the spin orbitals are separated into an $\alpha$ and a $\beta$ block: the order influences the fermionic signs.

\subsubsection{Circuit for the fermionic layer} \label{sec:ppqr_fermionic_layer}
We are interested in finding a circuit for the fermionic layer $F$ which takes $\hat{A}_{PP}^{QR}$ to its qubit form:
\begin{equation}
    F \hat{A}_{PP}^{QR} F^{\dagger} = \hat{B}_{PP}^{QR}.
\end{equation}

$F$ depends on the ordering of the orbitals. We will derive the circuit for the case $P < Q < R$ in the blocked spin-order convention, i.e. we look at states of the general form
\begin{equation*}
    \ket{ \{d_{\downarrow}\}, q_{R \downarrow}, \{c_{\downarrow}\}, q_{Q \downarrow}, \{b_{\downarrow}\}, q_{P \downarrow}, \{a_{\downarrow}\} , \{d_{\uparrow}\},  q_{R \uparrow}, \{c_{\uparrow}\}, q_{Q \uparrow}, \{b_{\uparrow}\}, q_{P \uparrow}, \{a_{\uparrow}\}},
\end{equation*}
where $\{a_{\uparrow}\}$ refers to the set of qubits with indices $k < P\uparrow$ for an index variable $k$, $\{ b_{\uparrow} \}$ to the set with indices $P \uparrow < k < Q \uparrow$, and so forth.

Looking at the first double excitation generator $\hat{A}_{P \uparrow P \downarrow}^{Q \uparrow R \downarrow}$ of $\hat{A}_{PP}^{QR}$, we insert an asterisk symbol above the active qubits on the statevector below, and color non-active qubits that contribute with a phase in blue:
\begin{equation*}
    \ket{ \{d_{\downarrow}\}, \overset{*}{q_{R \downarrow}}, \textcolor{blue}{\{c_{\downarrow}\}}, \textcolor{blue}{q_{Q \downarrow}}, \textcolor{blue}{\{b_{\downarrow}\}}, \overset{*}{q_{P \downarrow}}, \{a_{\downarrow}\} , \{d_{\uparrow}\},  q_{R \uparrow}, \{c_{\uparrow}\}, \overset{*}{q_{Q \uparrow}}, \textcolor{blue}{\{b_{\uparrow}\}}, \overset{*}{q_{P \uparrow}}, \{a_{\uparrow}\}}.
\end{equation*}
Colored qubits are those with a $Z$ operator acting on them if $\hat{A}_{P \uparrow P \downarrow}^{Q \uparrow R \downarrow}$ is written out in terms of Pauli operators, like the example in Eq.~\eqref{fermionic_double_exci_paulis} from the previous section. We show the non-active qubits that contribute with a phase in the second generator $\hat{A}_{P \uparrow P \downarrow}^{Q \downarrow R \uparrow}$ of $\hat{A}_{PP}^{QR}$ similarly:
\begin{equation*}
    \ket{ \{d_{\downarrow}\}, q_{R \downarrow}, \{c_{\downarrow}\}, \overset{*}{q_{Q \downarrow}}, \textcolor{cyan}{\{b_{\downarrow}\}}, \overset{*}{q_{P \downarrow}}, \{a_{\downarrow}\} , \{d_{\uparrow}\},  \overset{*}{q_{R \uparrow}}, \textcolor{cyan}{\{c_{\uparrow}\}}, \textcolor{cyan}{q_{Q \uparrow}}, \textcolor{cyan}{\{b_{\uparrow}\}}, \overset{*}{q_{P \uparrow}}, \{a_{\uparrow}\}}
\end{equation*}

$\{b_{\uparrow}\}$ and $\{b_{\downarrow} \}$ contribute with phases to both double excitation generators. Conjugation of $\hat{A}_{PP}^{QR}$ with a $CX$ staircase on all qubits in the union $\{b_{\uparrow}\} \cup \{b_{\downarrow} \}$ followed by a $CZ$ on $P \uparrow$ or $P \downarrow$ will therefore make those qubits $Z$-free.

$\{c_\downarrow \}$ contributes with phases only to the first generator. Conjugation with a $CX$ staircase on the qubits in the set followed by a $CZ$ on $Q \uparrow $ or $R \downarrow$ will make the qubits $Z$-free. The second generator is unaffected by the conjugation since it does not have $Q \uparrow$ or $R \downarrow$ as active qubits. The set $\{ c_{\uparrow } \}$ for the second generator is handled similarly, but with a $CZ$ on $Q \downarrow$ or $R \uparrow$. Conjugating with a final $CZ$ between $Q \downarrow$ and $Q \uparrow$ will make $Q \downarrow$ $Z$-free in the first generator, and $Q \uparrow$ $Z$-free in the second.

Lastly, we need to take care of a minus sign in the second generator $\hat{A}_{P \uparrow P \downarrow}^{Q \downarrow R \uparrow}$ since $R \uparrow < Q \downarrow$ and $P \uparrow < P \downarrow$ in our ordering. The minus sign is dealt with by conjugating with a $Z$ operator on either $Q \downarrow$ or $R \uparrow$: this will have no effect on the first generator.

In summary - in the qubit order considered here - the fermionic layer that transforms $\hat{A}_{PP}^{QR}$ to its qubit form consists of the following parts:
\begin{itemize}
    \item $CX$ staircase on $\{b_\uparrow \} \cup \{b_{\downarrow} \}$ followed by a $CZ$ on $P \uparrow$ or $P \downarrow$.
    \item $CX$ staircase on $\{c_\downarrow \}$ followed by a $CZ$ on $Q \uparrow$ or $R \downarrow$.
    \item $CX$ staircase on $\{ c_{\uparrow } \}$ followed by a $CZ$ on $Q \downarrow$ or $R \uparrow$.
    \item $CZ$ between $Q \uparrow$ and $Q \downarrow$.
    \item $Z$ on $Q \downarrow$ or $R \uparrow$.
\end{itemize}
The total cost in terms of two-qubit gates of conjugating with the fermionic layer is
\begin{equation} \label{a_ppqr_fermionic_layer_cost}
    4 \times (Q-P) + 4 \times (R - Q ) - 6.
\end{equation}
For adjacent spatial orbitals $P$, $Q$, and $R$ (for example, $P = 0$, $Q = 1$, and $R = 2$), two $CZ$ gates are required. We shall not consider other qubit orderings here, but the ordering will affect the cost.

\subsubsection{Unitary for the frame}
We restrict our attention to $\hat{A}_{PP}^{QR}$ in its qubit form $\hat{B}_{PP}^{QR} = \frac{1}{\sqrt{2}} \left(\hat{B}_{P \uparrow P \downarrow}^{Q \uparrow R \downarrow} - \hat{B}_{P \uparrow P \downarrow}^{Q \downarrow R \uparrow}\right)$. We seek a circuit for the frame unitary which transforms the operator as in Eq.~\eqref{generator_transformation}.

The first transformation that we do is encode the parities of the pairs $\{P\uparrow,P\downarrow \}$, $\{Q \uparrow, R\downarrow  \}$, and $\{ Q \downarrow, R \uparrow\}$ on $P \downarrow, R \downarrow$, and $R \uparrow$, respectively, by conjugating with $CX$ gates. It is the specific values of those parities that we use to define our determinant sectors below. Define
\begin{equation} \label{ppqr_u1}
    U_1 := CX_{P \uparrow \rightarrow P \downarrow} CX_{Q \uparrow \rightarrow R \downarrow} CX_{Q \downarrow \rightarrow R \uparrow}.
\end{equation}
We then have (like Eq.~\eqref{qubit_double_excitation_parity_basis} but with two terms)
\begin{equation} \label{b_ppqr_after_u1}
    U_1 \hat{B}_{PP}^{QR} U_1^{\dagger} = \frac{1}{\sqrt{2}} \ket{0_{P \downarrow}}\bra{0_{P \downarrow}} \otimes \left( \ket{0_{R \downarrow}} \bra{0_{R \downarrow}} \otimes \hat{B}_{P \uparrow}^{Q \uparrow} -  \ket{0_{R \uparrow}} \bra{0_{R \uparrow}} \otimes \hat{B}_{P \uparrow}^{Q \downarrow} \right),
\end{equation}

Our goal then shall be to change this further to a form that only involves terms with $\hat{B}_{P \uparrow}^{Q \uparrow}$. The key observation which allows us to proceed is that $\hat{B}_{P \uparrow}^{Q \uparrow}$ and $\hat{B}_{P \uparrow}^{Q \downarrow}$ rotate into each other under conjugation with the single excitation-type operator $\exp\left(\phi Z_{P \uparrow} \hat{B}^{Q \downarrow}_{Q \uparrow}\right)$ for some rotation angle $\phi$. For example, we have
\begin{equation} \label{hop_rotation_example}
   \exp\left(\frac{\pi}{4} Z_{P \uparrow} \hat{B}^{Q \downarrow}_{Q \uparrow}\right)\left( \frac{1}{\sqrt{2}} \left(  \hat{B}_{P \uparrow}^{Q \uparrow} - \hat{B}_{P \uparrow}^{Q \downarrow}\right) \right) \exp\left(-\frac{\pi}{4} Z_{P \uparrow} \hat{B}^{Q \downarrow}_{Q \uparrow}\right)= \hat{B}_{P \uparrow}^{Q \uparrow}.
\end{equation}

%
We now consider three cases that differ in the parities of the qubit pairs $\{Q \uparrow, R \downarrow \}$ and $\{Q \downarrow, R \uparrow \}$, and we look at how
\begin{equation} \label{b_ppqr_after_u1_selected_part}
    \frac{1}{\sqrt{2}}\left( \ket{0_{R \downarrow}} \bra{0_{R \downarrow}} \otimes \hat{B}_{P \uparrow}^{Q \uparrow} -  \ket{0_{R \uparrow}} \bra{0_{R \uparrow}} \otimes \hat{B}_{P \uparrow}^{Q \downarrow} \right),
\end{equation}
of Eq.~\eqref{b_ppqr_after_u1} behaves in each case. The three cases represent the three non-vanishing determinant sectors of $\hat{B}_{PP}^{QR}$ with the additional requirement that $\pi_{P \uparrow P \downarrow} = 0$. This is enforced by the projection operator $\ket{0_{P \downarrow}}\bra{0_{P \downarrow}}$ in Eq.~\eqref{b_ppqr_after_u1}.

Case 1:
\begin{equation} \label{ppqr_case_1}
   \pi_{Q \uparrow R \downarrow} = \pi_{Q \downarrow R \uparrow} = 0.
\end{equation}
The qubits $R \downarrow$ and $R \uparrow$ are both in the $\ket{0}$ states in this case since they encode the parities $\pi_{Q \uparrow R \downarrow}$ and $\pi_{Q \downarrow R \uparrow}$. It is then clear that Eq.~\eqref{b_ppqr_after_u1_selected_part} behaves exactly as $\frac{1}{\sqrt{2}} \left(\hat{B}_{P \uparrow}^{Q \uparrow} - \hat{B}_{P \uparrow}^{Q \downarrow} \right)$. Conjugation with $\exp\left(\frac{\pi}{4} Z_{P \uparrow} \hat{B}^{Q \downarrow}_{Q \uparrow}\right)$ therefore gives $\hat{B}_{P \uparrow}^{Q \uparrow}$ according to Eq.~\eqref{hop_rotation_example}.

Case 2:
\begin{equation} \label{ppqr_case_2}
    \pi_{Q \uparrow R \downarrow} = 0, \quad \pi_{Q \downarrow R \uparrow} = 1.
\end{equation}
Since $\pi_{Q \downarrow R \uparrow} = 1$, $R \uparrow$ is in the $\ket{1}$ state, and the second term in Eq.~\eqref{b_ppqr_after_u1_selected_part} drops out. The operator behaves as $\frac{1}{\sqrt{2}} \hat{B}_{P \uparrow}^{Q \uparrow}$, and we do not need to conjugate with anything.

Case 3:
\begin{equation} \label{ppqr_case_3}
    \pi_{Q \uparrow R \downarrow} = 1, \quad \pi_{Q \downarrow R \uparrow} = 0.
\end{equation}
The operator behaves as $-\frac{1}{\sqrt{2}} \hat{B}_{P \uparrow}^{Q \downarrow}$. Conjugation with $\exp\left(\frac{\pi}{2} Z_{P \uparrow} \hat{B}^{Q \downarrow}_{Q \uparrow}\right)$ gives
\begin{equation} \label{case_3_transformation}
    \exp\left(\frac{\pi}{2} Z_{P \uparrow} \hat{B}^{Q \downarrow}_{Q \uparrow}\right) \left(-\frac{1}{\sqrt2} \hat{B}_{P \uparrow}^{Q \downarrow}\right) \exp\left(-\frac{\pi}{2} Z_{P \uparrow} \hat{B}^{Q \downarrow}_{Q \uparrow}\right) = \frac{1}{\sqrt{2}}\hat{B}_{P \uparrow}^{Q \uparrow},
\end{equation}
i.e. we get $\hat{B}_{P \uparrow}^{Q \uparrow}$ as desired.

We now proceed as follows: we conjugate $U_1 \hat{B}_{PP}^{QR} U_1^{\dagger}$ with
\begin{equation} \label{ppqr_u2}
    U_2 := \exp\left([\mathrm{case \, 1}] \frac{\pi}{4} Z_{P \uparrow} \hat{B}^{Q \downarrow}_{Q \uparrow}\right) \exp\left([\mathrm{case \, 3}] \frac{\pi}{2} Z_{P \uparrow} \hat{B}^{Q \downarrow}_{Q \uparrow}\right),
\end{equation}
where the $[\text{case x}]$ notation is shorthand for Eqs.~\eqref{ppqr_case_1}-\eqref{ppqr_case_3}, e.g. $[\text{case 1}] = [\pi_{Q \uparrow R \downarrow} = 0][\pi_{Q \downarrow R \uparrow} = 0]$, and we get
\begin{equation} \label{ppqr_after_u2}
   U_2 U_1 \hat{B}_{PP}^{QR} U_1^{\dagger} U_2^{\dagger} = [\pi_{P \uparrow P \downarrow}=0]\left([\mathrm{case \, 1}] \hat{B}_{P \uparrow}^{Q \uparrow} + \frac{1}{\sqrt{2}}[\mathrm{case \, 2}] \hat{B}_{P \uparrow}^{Q \uparrow} + \frac{1}{\sqrt{2}}[\mathrm{case \, 3}] \hat{B}_{P \uparrow}^{Q \uparrow}\right).
\end{equation}
The key point to note is that all terms involve $\hat{B}_{P \uparrow}^{Q \uparrow}$. The unitary form is
\begin{align} \label{ppqr_main}
\begin{split}
    \exp(\theta U_2 U_1 \hat{B}_{PP}^{QR} U_1^{\dagger} U_2^{\dagger} ) &= \exp([\pi_{P \uparrow P \downarrow}=0][\mathrm{case \, 1}] \theta\hat{B}_{P \uparrow}^{Q \uparrow}) \\ &\times \exp([\pi_{P \uparrow P \downarrow}=0][\mathrm{case \, 2}] \frac{\theta}{\sqrt{2}}\hat{B}_{P \uparrow}^{Q \uparrow}) \\ &\times
    \exp([\pi_{P \uparrow P \downarrow}=0][\mathrm{case \, 3}] \frac{\theta}{\sqrt{2}}\hat{B}_{P \uparrow}^{Q \uparrow}).
\end{split}
\end{align}
Each exponential realizes $\exp(\theta U_2 U_1 \hat{B}_{PP}^{QR} U_1^{\dagger} U_2^{\dagger} )$ on a different sector (the sector decomposition), and the exponents are the same except for the conditions and the constant of $1/\sqrt{2}$. We have therefore succeeded in transforming the spin-adapted operator to a basis where the sectors transform similarly, and Eq.~\eqref{ppqr_main} can be implemented as a uniformly controlled rotation as we shall see in the next section.

\subsubsection{Quantum circuit construction} \label{sec:ppqr_circuit}
\begin{figure}
\centering
  \includegraphics[width=1.0\linewidth]{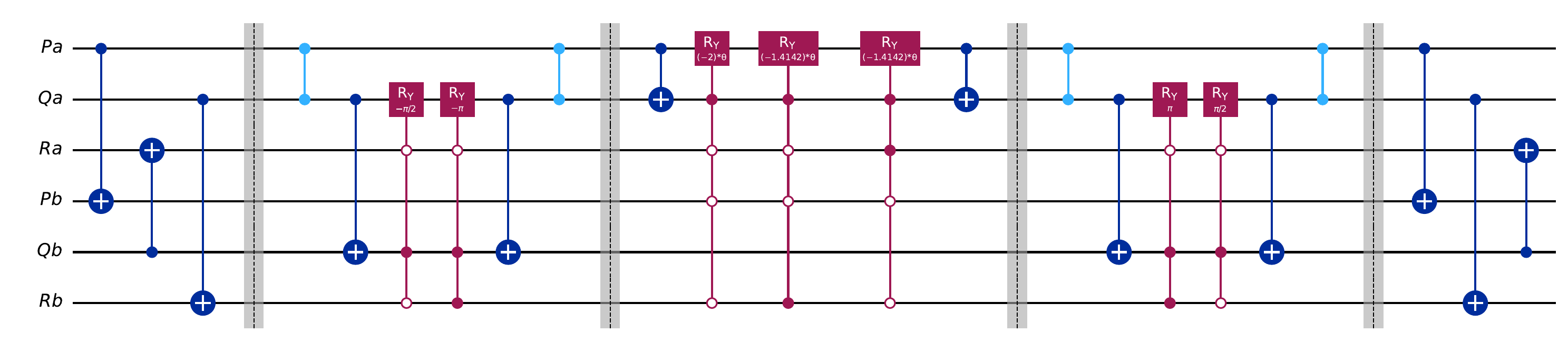}
  \caption{The high-level, intuitive quantum circuit for $\exp \left(\theta \hat{B}_{PP}^{QR} \right)$. Barriers are used only as a visual aid to separate the distinct circuit parts that were discussed in the previous section. $Pa$ and $Pb$ refer to $P \uparrow$ and $P \downarrow$, respectively, and similarly for the other qubits.
  }
  \label{fig:a_ppqr_high_level}
\end{figure}

The intuitive quantum circuit for $\exp\left(\theta \hat{B}_{PP}^{QR}\right)$ is constructed according to Eq.~\eqref{construction_approach}. A high-level implementation is shown in Fig.~\ref{fig:a_ppqr_high_level}, the details of which we explain now. The unitaries of interest are given by Eqs.~\eqref{ppqr_u1}, \eqref{ppqr_u2}, and \eqref{ppqr_main}. We explain circuit constructions for Eqs.~\eqref{ppqr_u2} and \eqref{ppqr_main}.

We look at Eq.~\eqref{ppqr_u2} first. The base operator $\exp\left(\phi Z_{P \uparrow} \hat{B}^{Q \downarrow}_{Q \uparrow}\right)$ is a single excitation with a phase contribution from $Z_{P \uparrow}$. It can be implemented in the standard way for fermionic single excitations: as a regular qubit excitation conjugated with $CZ_{P\uparrow, Q \uparrow}$ or $CZ_{P \uparrow, Q \downarrow}$\cite{yordanov2020efficient}. To realize the excitation with a condition in the exponent, we change the central $CR_y$ gate to a $C^3R_y$ gate that also includes the parity encoding qubits $R \uparrow$ and $R \downarrow$ as controls. The only difference between the circuit implementations of the two different exponentials in Eq.~\eqref{ppqr_u2} is the control state of the parity encoding qubits and the rotation angle: the outer $CZ$ and $CX$ gates are the same. As a result, four two-qubit gates cancel in the middle when the two circuits are composed, and the central motif becomes two adjacent $C^3R_y$ gates (see Fig.~\ref{fig:a_ppqr_high_level}). The $C^3R_y$ gates can be implemented as a uniformly controlled $R_y$ gate, $UCR_y$, e.g. with the off-the-shelf \texttt{UCRYGate} class in \texttt{qiskit} that uses $8$ $CX$ gates for the decomposition\cite{qiskit, bergholm2005quantum, de2025quantum}. 

Eq.~\eqref{ppqr_main} is the product of three qubit excitation operators between the qubits $P \uparrow$ and $Q \uparrow$ with different conditions in the exponents and two different rotation angles. Composing the circuits for the three individual excitations leaves a central part consisting of three adjacent $C^4R_y$ gates on the same target and with the same control qubits: $P \downarrow, R \uparrow, R \downarrow$, and $Q \uparrow$. The $C^4R_y$ gates can be implemented with \texttt{UCRYGate} using $16$ $CX$ gates and $16$ $R_y$ gates with rotation angles that are all linear in $\theta$. 

In summary, the number of two-qubit gates for the different circuit parts are
\begin{itemize}
    \item $U_1$ and $U_1^{\dagger}$: $2 \times 3 =  6$,
    \item $U_2$ and $U_2^{\dagger}$: $2 \times 12 = 24$,
    \item $\exp(\theta U_2 U_1 \hat{B}_{PP}^{QR} U_1^{\dagger} U_2^{\dagger} )$: $18$,
\end{itemize}
which totals $48$. For adjacent spatial orbitals, conjugation with the fermionic layer costs $2$ additional $CZ$ gates. Some other optimizations are possible, and our best, optimized circuit uses $35$ two-qubit gates where much of the improvement comes from cheaper decompositions of the $UCR_y$ gates. The two-qubit gate depths of the intuitive and optimized circuits are $44$ and $28$, respectively.

\subsection{$^{[0]}\hat{A}_{PQ}^{RS}$}
\begin{figure}
    \centering
    \includegraphics[width=0.71\linewidth]{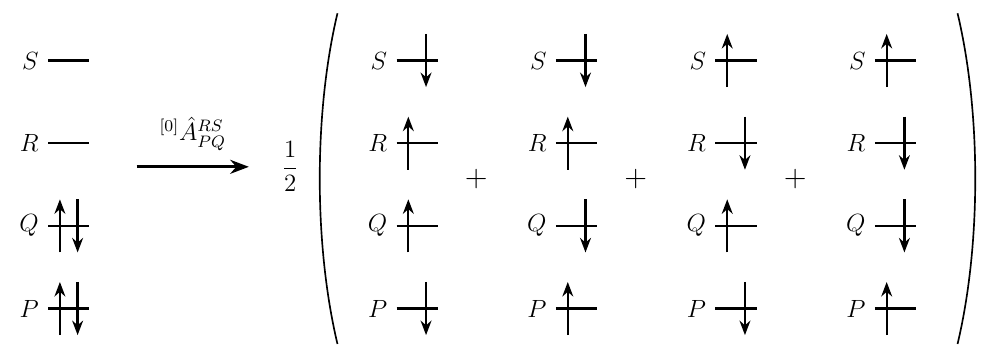}
    \caption{Graphical representation of how the operator $^{[0]}\hat{A}_{PQ}^{RS}$ works on a reference state.}
    \label{fig:0A_PQRS_graphical}
\end{figure}

The next spin-adapted generator that we consider is $^{[0]}\hat{A}_{PQ}^{RS}$ from Eq.~\eqref{eq:sa3},
\begin{equation*} 
    ^{[0]}\hat{A}_{PQ}^{RS} = \frac{1}{2} \left(\hat{A}_{P \uparrow Q \downarrow}^{R \uparrow S \downarrow} - \hat{A}_{P \uparrow Q \downarrow}^{R \downarrow S \uparrow} - \hat{A}_{P \downarrow Q \uparrow}^{R \uparrow S \downarrow} + \hat{A}_{P \downarrow Q \uparrow}^{R \downarrow S \uparrow}\right).
\end{equation*}
The effect of the generator on a reference state with two electrons in the $P$ and $Q$ spatial orbitals is shown in Fig.~\ref{fig:0A_PQRS_graphical}. 
\subsubsection{Circuit for the fermionic layer: summary} \label{fermionic_layer_0_a_pqrs}
The deduction of the fermionic layer for $^{[0]}\hat{A}_{PQ}^{RS}$ is described in Sec.~\ref{app:0_a_pqrs} in the appendix. It is similar to the deduction for $\hat{A}_{PP}^{QR}$. We only state the results here.

If we have the qubit ordering
\begin{equation} \label{qubit_order_a_pqrs}
    \ket{\{e_\downarrow \}, q_{S \downarrow}, \{d_\downarrow \}, q_{R \downarrow}, \{c_\downarrow \}, q_{Q \downarrow}, \{b_\downarrow \}, q_{P \downarrow} ,\{a_\downarrow \}, \{e_\uparrow \}, q_{S\uparrow}, \{d_\uparrow \}, q_{R \uparrow}, \{c_\uparrow \}, q_{Q\uparrow}, \{b_\uparrow \}, q_{P \uparrow}, \{a_\uparrow \}},
\end{equation}
where we use the same notation as previously to denote intermediate qubits, then the fermionic layer $F$ which takes $^{[0]}\hat{A}_{PQ}^{RS}$ to its qubit form can be constructed with the following parts:
\begin{itemize}
    \item $CX$ staircase on $\{c_{\uparrow} \} \cup \{c_{\downarrow}\}$ followed by $CZ$s on any two qubits that do not appear in the same double excitation generator in $^{[0]}\hat{A}_{PQ}^{RS}$. For example: $CZ$s on $P \uparrow$ and $P \downarrow$.
    \item $CX$ staircase on $\{b_{\uparrow}\}$ followed by a $CZ$ on $P \uparrow$ or $Q \downarrow$.
    \item $CX$ staircase on $\{b_{\downarrow}\}$ followed by a $CZ$ on $P \downarrow$ or $Q \uparrow$.
    \item $CX$ staircase on $\{d_{\uparrow}\}$ followed by a $CZ$ on $R \downarrow$ or $S \uparrow$.
    \item $CX$ staircase on $\{d_{\downarrow} \}$ followed by a $CZ$ on $R \uparrow$ or $S \downarrow$.
    \item $CZ$ between $Q \uparrow$ and $Q \downarrow$.
    \item $CZ$ between $R \uparrow$ and $R \downarrow$.
    \item $Z$ operators on $P \uparrow$ and $R \uparrow$, $P\uparrow$ and $S \downarrow$ $Q \downarrow$ and $R \uparrow$, or $Q \downarrow$ and $S \downarrow$.
\end{itemize}
The cost in terms of two-qubit gates of conjugating with $F$ is
\begin{equation} \label{0_apqrs_fermionic_layer_cost}
    4 \times (S - R) + 4 \times (R - Q) + 4 \times (Q - P) - 8 + 2[R > Q + 1],
\end{equation}
where $2$ is added only if $R > Q + 1$ is true; otherwise the last term vanishes.

\subsubsection{Unitary for the frame: summary}
For $^{[0]}\hat{A}_{PQ}^{RS}$, we use the parities of the pairs $\{P \uparrow, Q \downarrow\}$, $\{P \downarrow, Q \uparrow\}$, $\{R \uparrow, S \downarrow\}$, and $\{R \downarrow, S \uparrow\}$ to distinguish the determinant sectors. This leads to nine non-trivial sectors in total. Our general goal is to transform the sector operators so that they are all realized with rotation gates on the same qubit. Four of the sectors can be handled with just two controlled SWAP gates. Another four we transform in a similar way as in Eq.~\eqref{hop_rotation_example} for $\hat{A}_{PP}^{QR}$. We are not able to bring the last sector to the same common form as the other sectors in our intuitive circuit, so it requires its own frame. This imposes an extra cost, since a single $UCR_y$ gate is not sufficient to rotate all the determinants. We refer to Sec.~\ref{app:0_a_pqrs} in the appendix for more details.
\subsubsection{Quantum circuit} \label{sec:0_a_pqrs_circuit}
\begin{figure}
\centering
  \includegraphics[width=0.9\linewidth]{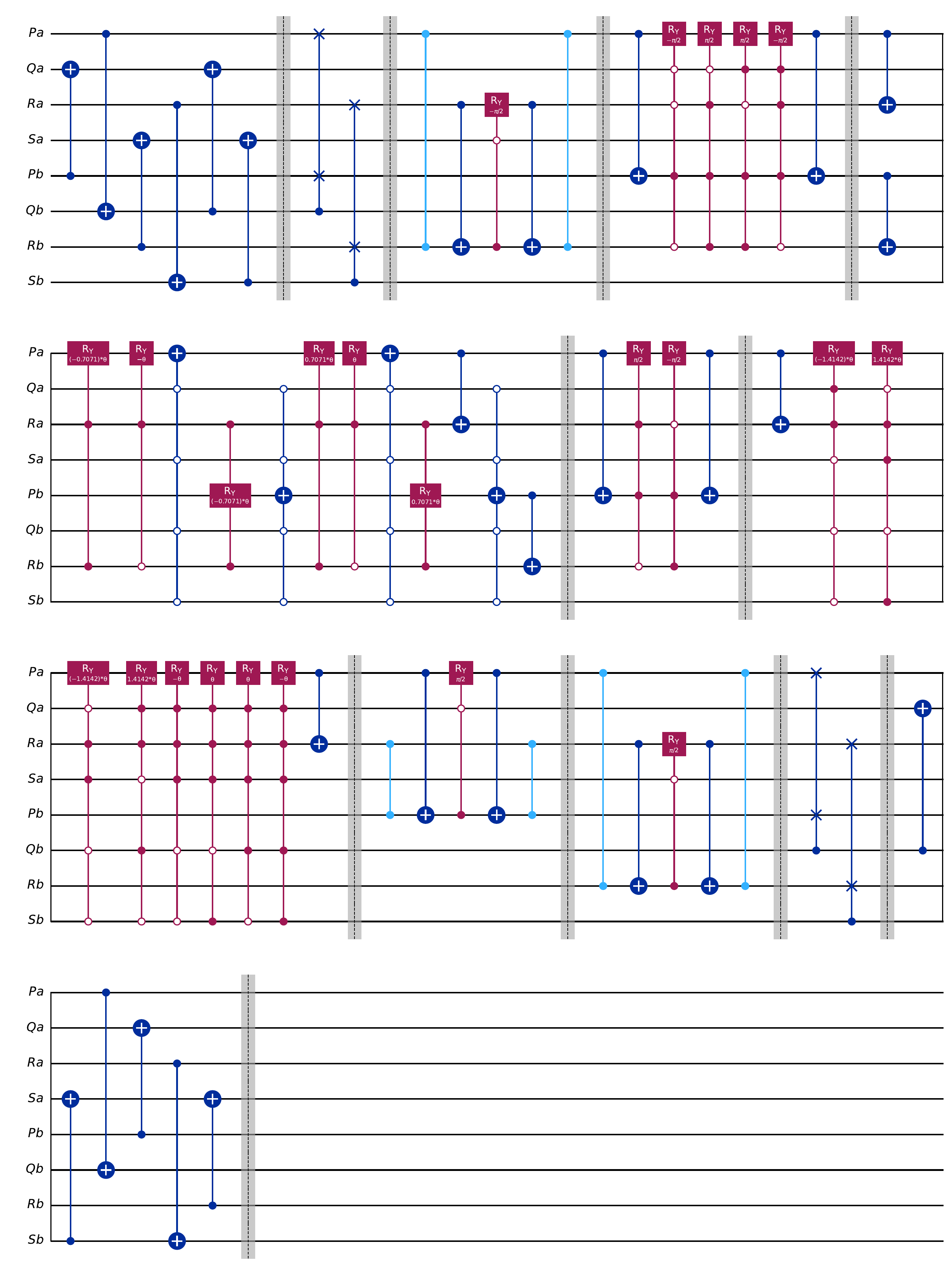}
  \caption{The high-level, intuitive quantum circuit for $\exp\left(\theta \, ^{[0]} \hat{B}_{PQ}^{RS} \right)$. Barriers are used only as a visual aid to separate the conceptually different circuit parts.}
  \label{fig:a_pqrs_high_level}
\end{figure}

The intuitive quantum circuit for $\exp\left(\theta \, ^{[0]} \hat{B}_{PQ}^{RS} \right)$ is shown in Fig.~\ref{fig:a_pqrs_high_level}. Decomposing all the non-trivial controlled gates leads to a circuit with a total of $174$ $CX$ gates (conjugating with the fermionic layer adds $4$ $CZ$s in the simplest case). We were able to improve the intuitive circuit substantially with agentic tools, obtaining an optimized circuit that uses just $104$ $CX$ gates; still with all linear rotation angles. The optimized circuit uses a single frame for all sectors which is where most of the improvement comes from. The $CX$ depths of the intuitive and optimized circuits are $146$ and $82$, respectively.

\subsection{$^{[1]}\hat{A}_{PQ}^{RS}$}
\begin{figure}
    \centering
    \includegraphics[width=1.0\linewidth]{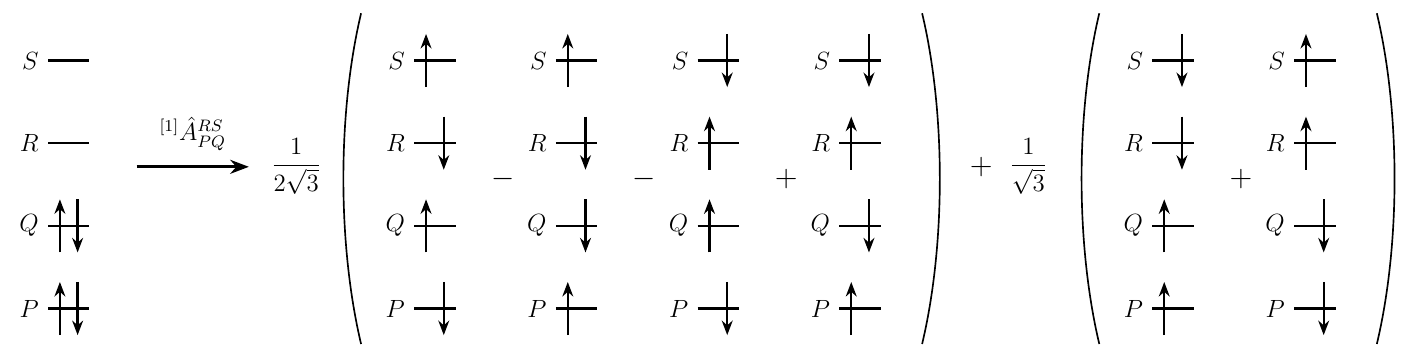}
    \caption{Graphical representation of how the operator $^{[1]}\hat{A}_{PQ}^{RS}$ works on a reference state.}
    \label{fig:1A_PQRS_graphical}
\end{figure}

Lastly, we consider $^{[1]}\hat{A}_{PQ}^{RS}$ from Eq.~\eqref{eq:sa4},
\begin{equation*}
    ^{[1]}\hat{A}_{PQ}^{RS} = \frac{1}{\sqrt{3}} \left(\hat{A}_{P \uparrow Q\uparrow}^{R \uparrow S \uparrow} + \hat{A}_{P \downarrow Q\downarrow}^{R \downarrow S \downarrow} + \frac{1}{2} \left(\hat{A}_{P \uparrow Q\downarrow}^{R \uparrow S \downarrow} + \hat{A}_{P \uparrow Q\downarrow}^{R \downarrow S \uparrow} + \hat{A}_{P \downarrow Q\uparrow}^{R \uparrow S \downarrow} + \hat{A}_{P \downarrow Q\uparrow}^{R \downarrow S \uparrow}\right)\right).
\end{equation*}
The effect of the operator on a reference state is illustrated in Fig.~\ref{fig:1A_PQRS_graphical}.
%
\subsubsection{Circuit for the fermionic layer: summary} \label{fermionic_layer_1_a_pqrs}
With the same qubit order as in Eq.~\eqref{qubit_order_a_pqrs}, the fermionic layer for $^{[1]}\hat{A}_{PQ}^{RS}$ can be constructed as follows:
\begin{itemize}
    \item $CX$ staircase on $\{b_{\uparrow}\}$ followed by a $CZ$ on $P \uparrow$.
    \item $CX$ staircase on $\{b_{\downarrow}\}$ followed by a $CZ$ on $P \downarrow$.
    \item $CX$ staircase on $\{d_{\uparrow}\}$ followed by a $CZ$ on $S \uparrow$.
    \item $CX$ staircase on $\{d_{\downarrow}\}$ followed by a $CZ$ on $S \downarrow$.
    \item $CX$ staircase on $\{c_{\uparrow}\} \cup \{c_{\downarrow}\}$ followed by $CZ$s on $P \uparrow$ and $Q \uparrow$, $R \uparrow$ and $S \uparrow$, $P \downarrow$ and $Q \downarrow$, or $R \downarrow$ and $S \downarrow$.
    \item $CZ$ gates on the pairs $\{Q \uparrow, R \uparrow \}$, $\{S \uparrow, P \downarrow \}$, $\{Q \uparrow, S \uparrow \}$, $\{P \downarrow, Q \downarrow \}$, $\{R \uparrow, P \downarrow \}$, $\{R \uparrow, R \downarrow \}$, and $\{S \uparrow, R \downarrow \}$.
    \item $Z$ operator on $P \downarrow$. 
\end{itemize}
The cost of conjugating with the fermionic layer is
\begin{equation} \label{1_apqrs_fermionic_layer_cost}
    4 \times (S - R) + 4 \times (R - Q) + 4 \times (Q - P) + 2 + 2[R > Q + 1].
\end{equation}
%
\subsubsection{Unitary for the frame: summary} \label{sec:1_a_pqrs_frame}
We explain the construction of the frame unitary for $^{[1]}\hat{B}_{PQ}^{RS}$ in Sec.~\ref{app:1_a_pqrs} in the appendix by considering how the determinants change under the operator. We focus on changes in the determinants rather than changes in the operator, and we use what we call transition graphs to essentially visualize the different determinant sectors. The transition graphs show how the determinants transition to each other under the effect of the operator. We then seek to unitarily transform all determinants such that all transitions on the transition graphs are realized with a flip on the same qubit: a $-iY$ gate which becomes a rotation when exponentiated. This is another way of saying that we bring all the sector operators to a similar form.

As for $^{[0]}\hat{A}_{PQ}^{RS}$, there is also a sector which needs its own frame in the intuitive circuit for $\exp\left(\theta \, ^{[1]}\hat{A}_{PQ}^{RS}\right)$. All other sectors share a frame. The high-level gates used for the construction of the shared frame are the same as in previous circuits: controlled SWAP gates and multicontrolled rotations with $\theta$-independent rotation angles. An appropriate frame for the isolated sector was found in the agentic workflow with a beam search algorithm.

\subsubsection{Quantum circuit} \label{sec:1_a_pqrs_circuit}
\begin{figure}
    \centering
    \includegraphics[width=0.64\linewidth]{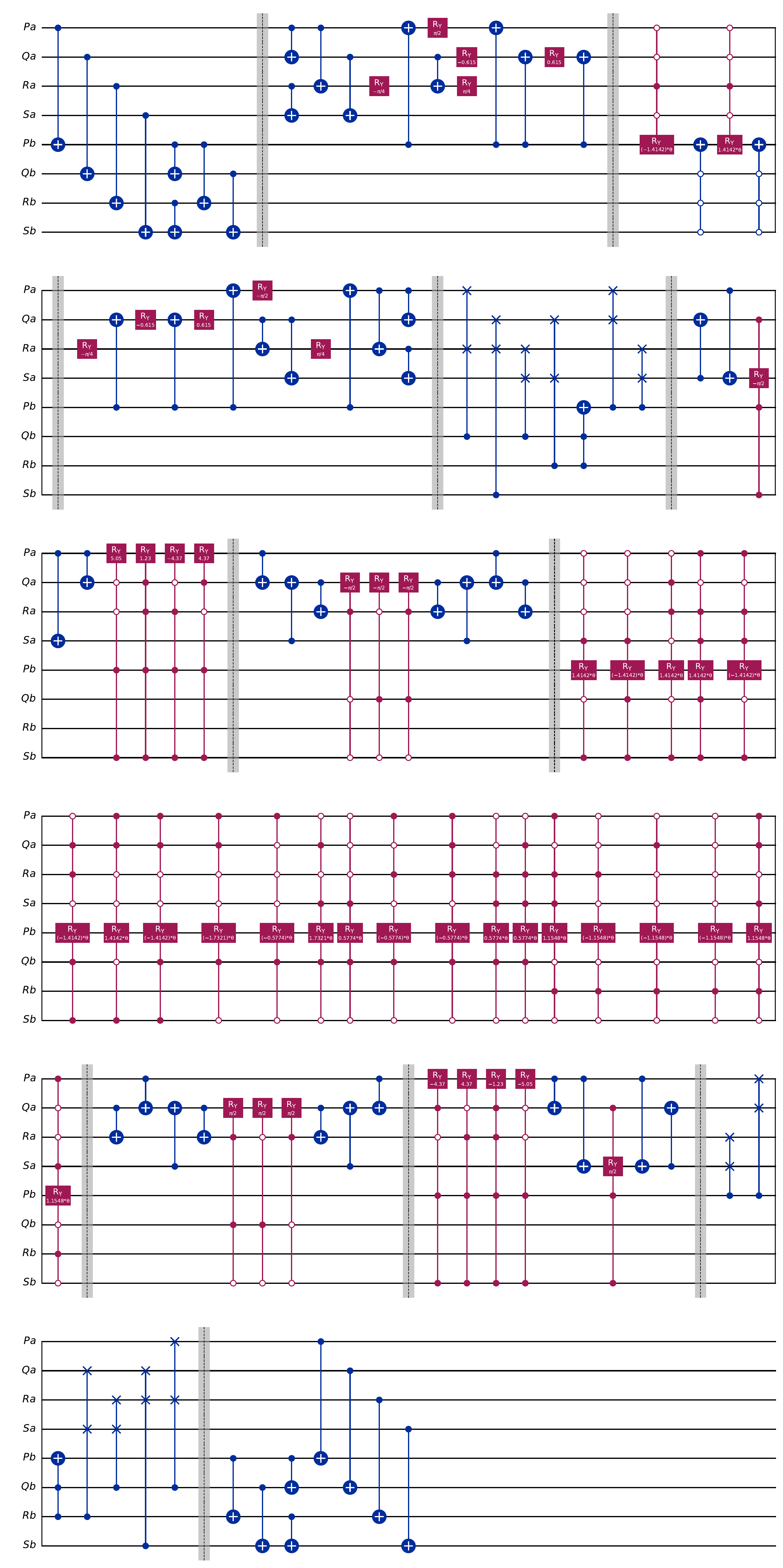}
    \caption{The high-level, intuitive quantum circuit for $\exp \left(\theta \, ^{[1]}\hat{B}_{PQ}^{RS} \right)$. Barriers are used only as a visual aid.}
    \label{fig:1_a_pqrs_high_level}
\end{figure}

The intuitive quantum circuit for $\exp \left(\theta \, ^{[1]}\hat{B}_{PQ}^{RS} \right)$ is shown in Fig.~\ref{fig:1_a_pqrs_high_level}. Decomposition of all non-trivial multi-qubit gates leads to a circuit with $376$ $CX$ gates. There is much room for optimization of the intuitive circuit while still keeping the overall structure. Our optimized circuit is not directly based on the sector decomposition, however. It uses the fact that $^{[1]}\hat{B}_{PQ}^{RS}$ includes the term $\frac{1}{2} \left(\hat{B}_{P \uparrow Q\downarrow}^{R \uparrow S \downarrow} + \hat{B}_{P \uparrow Q\downarrow}^{R \downarrow S \uparrow} + \hat{B}_{P \downarrow Q\uparrow}^{R \uparrow S \downarrow} + \hat{B}_{P \downarrow Q\uparrow}^{R \downarrow S \uparrow}\right)$ to reuse the optimized circuit for $\exp \left(\theta \, ^{[0]}\hat{B}_{PQ}^{RS} \right)$. This is accomplished with an Euler-like decomposition of $\exp \left(\theta \, ^{[1]}\hat{B}_{PQ}^{RS} \right)$  with three composed exponentials: the two outer being the same and defined by the $\frac{1}{\sqrt{3}} \left(\hat{B}_{P \uparrow Q \uparrow}^{R \uparrow S \uparrow} +  \hat{B}_{P \downarrow Q \downarrow}^{R \downarrow S \downarrow}\right)$ part of $^{[1]}\hat{B}_{PQ}^{RS}$, and with a modified version of the $104$ $CX$ circuit for $\exp\left(\theta \, ^{[0]} \hat{B}_{PQ}^{RS} \right)$ as the central rotation. The decomposition results in a $206$ $CX$ circuit with rotation angles that are analytic but non-linear in $\theta$, involving $\arcsin$ and $\arctan$. The formulas for the rotation angles are included in the QASM file for the circuit which are available at https://doi.org/10.5281/zenodo.25087730. The $CX$ depths of the intuitive and optimized circuits are $337$ and $160$, respectively.

%


\section{Summary}
We have presented new and efficient quantum circuits for the spin-adapted fermionic double excitation operators $\exp \left(\theta \hat{A}_{PP}^{QR} \right)$, $\exp \left(\theta \, ^{[0]}\hat{A}_{PQ}^{RS} \right)$, and $\exp \left(\theta \, ^{[1]}\hat{A}_{PQ}^{RS} \right)$. The circuits are mostly based on the sector decomposition which writes the spin-adapted operators as products of sector operators that act on different determinant sectors. By unitarily transforming the sector operators to a form where they are all rotations on the same qubit, the circuit for the sector decomposition in the alternative basis is realized as a single uniformly controlled rotation. Our circuits use up to $80\%$ fewer two-qubit gates compared to previous circuits that rely on the Wei-Norman factorization\cite{Magoulas2025-fa}, making them significantly more viable in near-term quantum computing applications. We used agentic tools with great success to assist with the discovery and optimization of the new circuits, demonstrating the strengths of LLMs in such applications. We have explained the construction of the circuit for $\exp \left(\theta \hat{A}_{PP}^{QR} \right)$ in detail in the main text while the two other operators are treated in the appendix.

We believe that the sector decomposition provides a promising angle of attack for the construction of quantum circuits for higher-rank spin-adapted fermionic operators beyond the double.

\begin{acknowledgement}

We acknowledge the financial support of the Novo Nordisk Foundation for the focused research project \textit{Hybrid Quantum Chemistry on Hybrid Quantum Computers} (HQC)$^2$, grant number NNFSA220080996. This work was also partly funded by the Innovation Fund Denmark (Grand Solutions), grant number 5366-00005B. We further thank The Danish Quantum Algorithm Academy (DQAA) under the Danish e-infrastructure Consortium (DeiC) for financial support in the form of a PhD stipend to OGLR.
AI has been used for experimentation, some figure generation and polishing small parts of the text.

\end{acknowledgement}

\bibliography{main}

\newpage

\appendix
\numberwithin{equation}{section}
\setcounter{page}{1}
\renewcommand{\thepage}{A-\arabic{page}}

\section{$^{[0]}\hat{A}_{PQ}^{RS}$} \label{app:0_a_pqrs}
\subsection{Circuit for the fermionic layer}
We approach the construction of the fermionic layer for $^{[0]}\hat{A}_{PQ}^{RS}$ in a similar way to $\hat{A}_{PP}^{QR}$. We consider the case $P<Q<R<S$ in the blocked spin-order convention, i.e. with states of the general form:
\begin{equation*}
    \ket{\{e_\downarrow \}, q_{S \downarrow}, \{d_\downarrow \}, q_{R \downarrow}, \{c_\downarrow \}, q_{Q \downarrow}, \{b_\downarrow \}, q_{P \downarrow} ,\{a_\downarrow \}, \{e_\uparrow \}, q_{S\uparrow}, \{d_\uparrow \}, q_{R \uparrow}, \{c_\uparrow \}, q_{Q\uparrow}, \{b_\uparrow \}, q_{P \uparrow}, \{a_\uparrow \}}.
\end{equation*}
On the state vectors below, we show the active and phase-contributing qubits with asterisks and color-coding for the generators that constitute $^{[0]}\hat{A}_{PQ}^{RS}$, in the order $\hat{A}_{P \uparrow Q \downarrow}^{R \uparrow S \downarrow}$ $\hat{A}_{P \uparrow Q \downarrow}^{R \downarrow S \uparrow}$ $\hat{A}_{P \downarrow Q \uparrow}^{R \uparrow S \downarrow}$, $\hat{A}_{P \downarrow Q \uparrow}^{R \downarrow S \uparrow}$:
\begin{gather*}
    \ket{\{e_\downarrow \}, \overset{*}{q_{S \downarrow}}, \textcolor{blue}{\{d_\downarrow \}}, \textcolor{blue}{q_{R \downarrow}}, \textcolor{blue}{\{c_\downarrow \}}, \overset{*}{q_{Q \downarrow}}, \{b_\downarrow \}, q_{P \downarrow} ,\{a_\downarrow \}, \{e_\uparrow \}, q_{S\uparrow}, \{d_\uparrow \}, \overset{*}{q_{R \uparrow}}, \textcolor{blue}{\{c_\uparrow \}}, \textcolor{blue}{q_{Q\uparrow}}, \textcolor{blue}{\{b_\uparrow \}}, \overset{*}{q_{P \uparrow}}, \{a_\uparrow \}}, \\
    \ket{\{e_\downarrow \}, q_{S \downarrow}, \{d_\downarrow \}, \overset{*}{q_{R \downarrow}}, \textcolor{cyan}{\{c_\downarrow \}}, \overset{*}{q_{Q \downarrow}}, \{b_\downarrow \}, q_{P \downarrow} ,\{a_\downarrow \}, \{e_\uparrow \}, \overset{*}{q_{S\uparrow}}, \textcolor{cyan}{\{d_\uparrow \}}, \textcolor{cyan}{q_{R \uparrow}}, \textcolor{cyan}{\{c_\uparrow \}}, \textcolor{cyan}{q_{Q\uparrow}}, \textcolor{cyan}{\{b_\uparrow \}}, \overset{*}{q_{P \uparrow}}, \{a_\uparrow \}}, \\
    \ket{\{e_\downarrow \}, \overset{*}{q_{S \downarrow}}, \textcolor{red}{\{d_\downarrow \}}, \textcolor{red}{q_{R \downarrow}}, \textcolor{red}{\{c_\downarrow \}}, \textcolor{red}{q_{Q \downarrow}}, \textcolor{red}{\{b_\downarrow \}}, \overset{*}{q_{P \downarrow}} ,\{a_\downarrow \}, \{e_\uparrow \}, q_{S\uparrow}, \{d_\uparrow \}, \overset{*}{q_{R \uparrow}}, \textcolor{red}{\{c_\uparrow \}}, \overset{*}{q_{Q\uparrow}}, \{b_\uparrow \}, q_{P \uparrow}, \{a_\uparrow \}}, \\
    \ket{\{e_\downarrow \}, q_{S \downarrow}, \{d_\downarrow \}, \overset{*}{q_{R \downarrow}}, \textcolor{magenta}{\{c_\downarrow \}}, \textcolor{magenta}{q_{Q \downarrow}}, \textcolor{magenta}{\{b_\downarrow \}}, \overset{*}{q_{P \downarrow}}, \{a_\downarrow \}, \{e_\uparrow \}, \overset{*}{q_{S\uparrow}}, \textcolor{magenta}{\{d_\uparrow \}}, \textcolor{magenta}{q_{R \uparrow}}, \textcolor{magenta}{\{c_\uparrow \}}, \overset{*}{q_{Q\uparrow}}, \{b_\uparrow \}, q_{P \uparrow}, \{a_\uparrow \}}.
\end{gather*}
$\{c_{\uparrow} \}$ and $\{c_{\downarrow}\}$ contribute to all generators. Conjugation with a $CX$ staircase on all qubits in $\{c_{\uparrow} \} \cup \{c_{\downarrow}\}$ followed by a $CZ$ on $P \uparrow$ and a $CZ$ on $P \downarrow$ will make the qubits $Z$-free: the $CZ$ on $P \uparrow$ handles the first two generators while the $CZ$ on $P \downarrow$ handles the other two. In fact, $CZ$s on any two qubits that do not appear in the same generator will work.

The sets of qubits $\{b_{\uparrow} \}$, $\{b_{\downarrow} \}$, $\{d_{\uparrow} \}$, and $\{d_{\downarrow} \}$ are all handled separately by conjugation with a $CX$ staircase followed by a $CZ$ on one of the qubits that is active in the generator where the set contributes with a phase. Since each of the four sets contribute with a phase to two generators, we let the $CZ$ go to an active qubit that is common to both of the generators. This is possible for all the sets. For example, $\{b_{\uparrow} \}$ contributes to the first two generators, so the $CZ$ should target $P \uparrow$ or $Q \downarrow$.

Conjugating with a $CZ$ between $Q \uparrow$ and $Q \downarrow$ will make $Q \uparrow$ $Z$-free in the first two generators, and $Q \downarrow$ $Z$-free in the last two. Conjugating with a $CZ$ between $R \uparrow$ and $R \downarrow$ will make $R \uparrow$ $Z$-free in the second and fourth generators, and $R \downarrow$ $Z$-free in the first and third.

Finally, we need to deal with minus signs for the second and third generators because of the qubit order. Conjugating with $Z$ operators on $P \uparrow$ and $R \uparrow$, $P\uparrow$ and $S \downarrow$, $Q \downarrow$ and $R \uparrow$, or $Q \downarrow$ and $S \downarrow$ will remove the signs.

In Sec.~\ref{fermionic_layer_0_a_pqrs} in the main text, we provide a bullet point summary of the different parts of the fermionic layer, and we give an equation for the total cost in terms of two-qubit gates.

\subsection{Unitary for the frame}
We consider the qubit form of $^{[0]}\hat{A}_{PQ}^{RS}$,
\begin{equation*}
    ^{[0]}\hat{B}_{PQ}^{RS} = \frac{1}{2} \left(\hat{B}_{P \uparrow Q \downarrow}^{R \uparrow S \downarrow} - \hat{B}_{P \uparrow Q \downarrow}^{R \downarrow S \uparrow} - \hat{B}_{P \downarrow Q \uparrow}^{R \uparrow S \downarrow} + \hat{B}_{P \downarrow Q \uparrow}^{R \downarrow S \uparrow}\right).
\end{equation*}
We will start by performing a parity encoding transformation - similar to previous examples - which encodes the parities of the pairs $\{P \uparrow, Q \downarrow \}$, $\{P \downarrow, Q \uparrow \}$, $\{R \uparrow, S \downarrow \}$ and $\{R \downarrow, S \uparrow \}$. Define the unitary
\begin{equation} \label{pqrs_u1}
 U_1 := \mathrm{CX}_{P \uparrow \rightarrow Q \downarrow} \mathrm{CX}_{P \downarrow \rightarrow Q \uparrow} \mathrm{CX}_{R \uparrow \rightarrow S \downarrow} \mathrm{CX}_{R \downarrow \rightarrow S \uparrow},
\end{equation}
in which case we have
\begin{align} \label{pqrs_after_u1}
\begin{split}
    U_1 (^{[0]}\hat{B}_{PQ}^{RS}) U_1^{\dagger}  &= \frac{1}{2} \big( \ket{0_{S \downarrow}0_{Q\downarrow}} \bra{0_{S \downarrow}0_{Q\downarrow}} \otimes \hat{B}_{P \uparrow}^{R \uparrow} \\
    &- \ket{0_{S \uparrow}0_{Q\downarrow}} \bra{0_{S \uparrow}0_{Q\downarrow}} \otimes  \hat{B}_{P \uparrow}^{R \downarrow} \\
    &- \ket{0_{S \downarrow}0_{Q\uparrow}} \bra{0_{S \downarrow}0_{Q\uparrow}} \otimes \hat{B}_{P \downarrow}^{R \uparrow} \\
    &+ \ket{0_{S \uparrow}0_{Q\uparrow}} \bra{0_{S \uparrow}0_{Q\uparrow}} \otimes \hat{B}_{P \downarrow}^{R \downarrow} \big).
\end{split}
\end{align}
We will look at how $U_1 (^{[0]}\hat{B}_{PQ}^{RS}) U_1^{\dagger}$ behaves in different cases depending on the parities, i.e. we shall essentially use the values of the parities to define the determinant sectors. We consider some larger cases and subcases within those. We use the shorthand notation $[x,y]_{\pi_{PQ}}$ as a condition on $\pi_{P \uparrow Q \downarrow}=x$ and $\pi_{P \downarrow Q \uparrow} = y$, and $[v,w]_{\pi_{RS}}$ as a condition on $\pi_{R \uparrow S \downarrow}=v$ and $\pi_{R \downarrow S \uparrow} = w$. The quadruple parities $\pi_{P \uparrow Q\downarrow P \downarrow Q \uparrow} := n_{P \uparrow} \oplus n_{Q \downarrow} \oplus n_{P \downarrow} \oplus n_{Q \uparrow}$ and $\pi_{R \uparrow S\downarrow R \downarrow S \uparrow}$ are also important for our considerations, and we use them to distinguish between the larger cases. To see some of the value of the quadruple parities, take the example of a case with $\pi_{P \uparrow Q\downarrow P \downarrow Q \uparrow} = 1$. A parity of $1$ implies that either the pair $\{P \uparrow, Q \downarrow \}$ or $\{P \downarrow, Q \uparrow \}$ is half-filled in the determinant, but not both. We can therefore disregard any qubit double excitation operator in $^{[0]}\hat{B}_{PQ}^{RS}$ that involves this half-filled pair: it will vanish.

We now look at the four combinations of values that the quadruple parities $\pi_{P \uparrow Q\downarrow P \downarrow Q \uparrow}$ and $\pi_{R \uparrow S\downarrow R \downarrow S \uparrow}$ can take.

Case 1:
\begin{equation}
    \pi_{P \uparrow Q\downarrow P \downarrow Q \uparrow} = \pi_{R \uparrow S\downarrow R \downarrow S \uparrow} = 0
\end{equation}
This case includes the four subcases $[0, 0]_{\pi_{PQ}} [0, 0]_{\pi_{RS}}$, $[0, 0]_{\pi_{PQ}} [1, 1]_{\pi_{RS}}$, $[1, 1]_{\pi_{PQ}} [0, 0]_{\pi_{RS}}$, and \\ $[1, 1]_{\pi_{PQ}} [1, 1]_{\pi_{RS}}$. From Eq.~\eqref{pqrs_after_u1}, we see that the operator must vanish in all subcases except the first one where, in general, all terms remain. Note that just one condition $[1,1]_{\pi_{PQ}}$ or $[1,1]_{\pi_{RS}}$ is sufficient to make the operator vanish. Those conditions correspond to states with two half-filled pairs on the $PQ$-side (referring to the pairs $\{P \uparrow, Q \downarrow \}$ and $\{P \downarrow, Q \uparrow \}$), or the $RS$-side.

Case 2:
\begin{equation}
    \pi_{P \uparrow Q\downarrow P \downarrow Q \uparrow} = 0, \quad \pi_{R \uparrow S\downarrow R \downarrow S \uparrow} = 1
\end{equation}
In this case, one of the pairs $\{R \uparrow, S \downarrow \}$ or $\{R \downarrow, S \uparrow \}$ is half-filled. The four subcases are $[0, 0]_{\pi_{PQ}} [0, 1]_{\pi_{RS}}$, $[0, 0]_{\pi_{PQ}} [1, 0]_{\pi_{RS}}$, $[1, 1]_{\pi_{PQ}} [0, 1]_{\pi_{RS}}$, and $[1, 1]_{\pi_{PQ}} [1, 0]_{\pi_{RS}}$. Only in the first two subcases is the operator generally non-vanishing. In the subcase $[0, 0]_{\pi_{PQ}} [0, 1]_{\pi_{RS}}$, the behavior of the operator is
\begin{equation}
    \frac{1}{2} \left( \hat{B}_{P \uparrow}^{R \uparrow} - \hat{B}_{P \downarrow}^{R \uparrow} \right),
\end{equation}
while the behavior in the $[0, 0]_{\pi_{PQ}} [1, 0]_{\pi_{RS}}$ subcase is
\begin{equation}
    \frac{1}{2} \left( \hat{B}_{P \downarrow}^{R \downarrow} - \hat{B}_{P \uparrow}^{R \downarrow} \right).
\end{equation}

Case 3:
\begin{equation}
    \pi_{P \uparrow Q\downarrow P \downarrow Q \uparrow} = 1, \quad \pi_{R \uparrow S\downarrow R \downarrow S \uparrow} = 0
\end{equation}
This case is similar to case 2, but it is the $PQ$-side and not the $RS$-side which has a half-filled pair. The subcases are $[0, 1]_{\pi_{PQ}} [0, 0]_{\pi_{RS}}$, $[1, 0]_{\pi_{PQ}} [0, 0]_{\pi_{RS}}$, $[0, 1]_{\pi_{PQ}} [1, 1]_{\pi_{RS}}$ and $[1, 0]_{\pi_{PQ}} [1, 1]_{\pi_{RS}}$. The operator vanishes in the last two subcases. In the subcases \\ $[0, 1]_{\pi_{PQ}} [0, 0]_{\pi_{RS}}$ and $[1, 0]_{\pi_{PQ}} [0, 0]_{\pi_{RS}}$, the operator behaves as
\begin{equation}
    \frac{1}{2} \left( \hat{B}_{P \uparrow}^{R \uparrow} - \hat{B}_{P \uparrow}^{R \downarrow} \right)
\end{equation}
and
\begin{equation}
    \frac{1}{2} \left( \hat{B}_{P \downarrow}^{R \downarrow} - \hat{B}_{P \downarrow}^{R \uparrow} \right),
\end{equation}
respectively.

Case 4
\begin{equation}
        \pi_{P \uparrow Q\downarrow P \downarrow Q \uparrow} = \pi_{R \uparrow S\downarrow R \downarrow S \uparrow} = 1
\end{equation}
The subcases are $[0, 1]_{\pi_{PQ}} [0, 1]_{\pi_{RS}}$, $[0, 1]_{\pi_{PQ}} [1, 0]_{\pi_{RS}}$, $[1, 0]_{\pi_{PQ}} [0, 1]_{\pi_{RS}}$ and $[1, 0]_{\pi_{PQ}} [1, 0]_{\pi_{RS}}$ where the operator behaves as
\begin{equation}
    \frac{1}{2} \hat{B}_{P \uparrow}^{R \uparrow}, \quad -\frac{1}{2} \hat{B}_{P \uparrow}^{R \downarrow}, \quad  -\frac{1}{2} \hat{B}_{P \downarrow}^{R \uparrow}, \quad \frac{1}{2} \hat{B}_{P \downarrow}^{R \downarrow},
\end{equation}
respectively.

With those considerations, we can write Eq.~\eqref{pqrs_after_u1} with the conditional notation as
\begin{align} \label{pqrs_after_u1_conditional_notation}
    \begin{split}
        U_1 (^{[0]}\hat{B}_{PQ}^{RS}) U_1^{\dagger}  &= \frac{1}{2} \Big( \textcolor{magenta}{[0,0]_{\pi_{PQ}} [0,0]_{\pi_{RS}} \left(\hat{B}_{P \uparrow}^{R \uparrow} - \hat{B}_{P \uparrow}^{R \downarrow} - \hat{B}_{P \downarrow}^{R \uparrow} + \hat{B}_{P \downarrow}^{R \downarrow} \right)}  \\
        &\textcolor{blue}{+  [0, 0]_{\pi_{PQ}} [0, 1]_{\pi_{RS}}  \left( \hat{B}_{P \uparrow}^{R \uparrow} - \hat{B}_{P \downarrow}^{R \uparrow} \right)} \\
        &\textcolor{blue}{+ [0, 0]_{\pi_{PQ}} [1, 0]_{\pi_{RS}}  \left( \hat{B}_{P \downarrow}^{R \downarrow} - \hat{B}_{P \uparrow}^{R \downarrow} \right)} \\
        &\textcolor{cyan}{+ [0, 1]_{\pi_{PQ}} [0, 0]_{\pi_{RS}} \left( \hat{B}_{P \uparrow}^{R \uparrow} - \hat{B}_{P \uparrow}^{R \downarrow} \right)} \\ 
        &\textcolor{cyan}{+ [1, 0]_{\pi_{PQ}} [0, 0]_{\pi_{RS}} \left( \hat{B}_{P \downarrow}^{R \downarrow} - \hat{B}_{P \downarrow}^{R \uparrow} \right)} \\
        &\textcolor{red}{+ [0, 1]_{\pi_{PQ}} [0, 1]_{\pi_{RS}} \, \hat{B}_{P \uparrow}^{R \uparrow}} \\
        &\textcolor{red}{- [0, 1]_{\pi_{PQ}} [1, 0]_{\pi_{RS}} \, \hat{B}_{P \uparrow}^{R \downarrow}} \\
        &\textcolor{red}{- [1, 0]_{\pi_{PQ}} [0, 1]_{\pi_{RS}} \, \hat{B}_{P \downarrow}^{R \uparrow}} \\ 
        &\textcolor{red}{+ [1, 0]_{\pi_{PQ}} [1, 0]_{\pi_{RS}} \, \hat{B}_{P \downarrow}^{R \downarrow}} \Big),
    \end{split}
\end{align}
where the terms have been color-coded based on the cases that they belong to (\textcolor{magenta}{case 1}, \textcolor{blue}{case 2}, \textcolor{cyan}{case 3} and \textcolor{red}{case 4}). The expression looks more complicated now compared to Eq.~\eqref{pqrs_after_u1}, but it will be easier to manipulate the operator when it is written like this. Each term represents a sector, while the colors can be seen to group sectors where the determinants transform similarly.

The goal is to bring the operator to a form where most terms include just $\hat{B}_{P \uparrow}^{R \uparrow}$ as the generator. Ideally, it should be all terms, but the intuitive circuit that we describe here needs a separate frame for case $1$, so not all terms are brought to the same form simultaneously. More on this below.

As a first step, define
\begin{equation} \label{pqrs_u2}
    U_2 :=
    \mathrm{CSWAP}(Q \downarrow;  P \downarrow, P \uparrow)
    \mathrm{CSWAP}(S \downarrow; R \downarrow, R \uparrow),
\end{equation}
where the first qubit in the parenthesis following the CSWAP is the control qubit (control state $\ket{1}$), and the last two are the targets. We conjugate Eq.~\eqref{pqrs_after_u1_conditional_notation} with this unitary. The effect of $\mathrm{CSWAP}(S \downarrow; R \downarrow, R \uparrow)$ is to change all occurrences of $R \downarrow$ in terms conditioned on $[1,0]_{\pi_{RS}}$ with $R \uparrow$. There are no occurrences of $R \uparrow$ in those terms, so no $R \uparrow$ ever gets changed to an $R \downarrow$. The effect of the second CSWAP is to change all occurrences of $P \downarrow$ in terms conditioned on $[1, 0]_{\pi_{PQ}}$ with $P \uparrow$. The resulting operator can be written as
\begin{align} \label{pqrs_after_cswaps}
    \begin{split}
        U_2 U_1 (^{[0]}\hat{B}_{PQ}^{RS}) U_1^{\dagger} U_2^{\dagger} &= \frac{1}{2} \Big( \textcolor{magenta}{[0,0]_{\pi_{PQ}} [0,0]_{\pi_{RS}} \left(\hat{B}_{P \uparrow}^{R \uparrow} - \hat{B}_{P \uparrow}^{R \downarrow} - \hat{B}_{P \downarrow}^{R \uparrow} + \hat{B}_{P \downarrow}^{R \downarrow} \right)}  \\
        &\textcolor{blue}{+  [0, 0]_{\pi_{PQ}} [0, 1]_{\pi_{RS}}  \left( \hat{B}_{P \uparrow}^{R \uparrow} - \hat{B}_{P \downarrow}^{R \uparrow} \right)} \\
        &\textcolor{blue}{+ [0, 0]_{\pi_{PQ}} [1, 0]_{\pi_{RS}}  \left( \hat{B}_{P \downarrow}^{R \uparrow} - \hat{B}_{P \uparrow}^{R \uparrow} \right)} \\
        &\textcolor{cyan}{+ [0, 1]_{\pi_{PQ}} [0, 0]_{\pi_{RS}} \left( \hat{B}_{P \uparrow}^{R \uparrow} - \hat{B}_{P \uparrow}^{R \downarrow} \right)} \\ 
        &\textcolor{cyan}{+ [1, 0]_{\pi_{PQ}} [0, 0]_{\pi_{RS}} \left( \hat{B}_{P \uparrow}^{R \downarrow} - \hat{B}_{P \uparrow}^{R \uparrow} \right)} \\
        &\textcolor{red}{+ [0, 1]_{\pi_{PQ}} [0, 1]_{\pi_{RS}} \, \hat{B}_{P \uparrow}^{R \uparrow}} \\
        &\textcolor{red}{- [0, 1]_{\pi_{PQ}} [1, 0]_{\pi_{RS}} \, \hat{B}_{P \uparrow}^{R \uparrow}} \\
        &\textcolor{red}{- [1, 0]_{\pi_{PQ}} [0, 1]_{\pi_{RS}} \, \hat{B}_{P \uparrow}^{R \uparrow}} \\ 
        &\textcolor{red}{+ [1, 0]_{\pi_{PQ}} [1, 0]_{\pi_{RS}} \, \hat{B}_{P \uparrow}^{R \uparrow}} \Big).
    \end{split}
\end{align}
Notice that the last four terms in the equation (those from case $4$) now all include $\textcolor{red}{\pm \hat{B}_{P \uparrow}^{R \uparrow}}$. The terms from case $2$ and $3$ involve $\textcolor{blue}{\pm \left( \hat{B}_{P \uparrow}^{R \uparrow} - \hat{B}_{P \downarrow}^{R \uparrow} \right)}$ and $\textcolor{cyan}{\pm \left( \hat{B}_{P \uparrow}^{R \uparrow} - \hat{B}_{P \uparrow}^{R \downarrow} \right)}$ while those from case $1$ are unchanged.

For case $3$, we use a similar approach that we did for $\hat{B}_{PP}^{QR}$ to rotate $\textcolor{cyan}{\pm \left( \hat{B}_{P \uparrow}^{R \uparrow} - \hat{B}_{P \uparrow}^{R \downarrow} \right)}$ to $\pm \sqrt{2} \hat{B}_{P \uparrow}^{R \uparrow}$ by conjugating with $\textcolor{brown}{\exp\left(\frac{\pi}{4} Z_{P \uparrow} \hat{B}^{R \downarrow}_{R \uparrow}\right)}$. We color code the unitary to make it easier distinguishable from a similar operator that we introduce momentarily. Note in particular the relation
\begin{equation} \label{pqrs_hop_rotation_case_3}
       \textcolor{brown}{\exp\left(\frac{\pi}{4} Z_{P \uparrow} \hat{B}^{R \downarrow}_{R \uparrow}\right)} \textcolor{cyan}{\left(\pm \frac{1}{2} \left(  \hat{B}_{P \uparrow}^{R \uparrow} - \hat{B}_{P \uparrow}^{R \downarrow}\right) \right)} \textcolor{brown}{\exp\left(-\frac{\pi}{4} Z_{P \uparrow} \hat{B}^{R \downarrow}_{R \uparrow}\right)} = \pm \frac{\sqrt{2}}{2} \hat{B}_{P \uparrow}^{R \uparrow}.
\end{equation}
For case $2$, we can rotate $\textcolor{blue}{\pm \left( \hat{B}_{P \uparrow}^{R \uparrow} - \hat{B}_{P \downarrow}^{R \uparrow} \right)}$ with $\textcolor{orange}{\exp\left(\frac{\pi}{4} Z_{R \uparrow} \hat{B}^{P \downarrow}_{P \uparrow}\right)}$,
\begin{equation} \label{pqrs_hop_rotation_case_2}
       \textcolor{orange}{\exp\left(\frac{\pi}{4} Z_{R \uparrow} \hat{B}^{P \downarrow}_{P \uparrow}\right)} \textcolor{blue}{\left( \pm \frac{1}{2} \left(  \hat{B}_{P \uparrow}^{R \uparrow} - \hat{B}_{P \downarrow}^{R \uparrow}\right) \right)} \textcolor{orange}{\exp\left(-\frac{\pi}{4} Z_{R \uparrow} \hat{B}^{P \downarrow}_{P \uparrow}\right)}= \pm \frac{\sqrt{2}}{2} \hat{B}_{P \uparrow}^{R \uparrow}.
\end{equation}
We would like to perform the rotations in Eqs.~\eqref{pqrs_hop_rotation_case_3} and \eqref{pqrs_hop_rotation_case_2} conditioned on case $3$ and $2$, respectively. We choose to condition on just $[0, 0]_{\pi_{PQ}}$ for case $2$ and $[0,0]_{\pi_{RS}}$ for case $3$ which is sufficient to perform the desired transformations. However, this means that the case $1$ terms are also changed. We deal with this in a bit. For now, define
\begin{equation} \label{pqrs_u3}
    U_3 :=
    {\exp\left([0,0]_{\pi_{PQ}} \frac{\pi}{4} Z_{R \uparrow} \hat{B}^{P \downarrow}_{P \uparrow}\right)}
    {\exp\left( [0,0]_{\pi_{RS}} \frac{\pi}{4} Z_{P \uparrow} \hat{B}^{R \downarrow}_{R \uparrow}\right)},
\end{equation}
where we have the excitations with a condition in the exponent. We now write the transformed $^{[0]}\hat{B}_{PQ}^{RS}$ in a preliminary form as
\begin{align} \label{pqrs_after_hops}
    \begin{split}
        U_3 U_2 U_1 (^{[0]}\hat{B}_{PQ}^{RS}) U_1^{\dagger} U_2^{\dagger} U_3^{\dagger}
        &= \frac{1}{2} \Big( \textcolor{magenta}{\mathrm{case \, 1 \, terms}}  \\
        &\textcolor{cyan}{+  [0, 0]_{\pi_{PQ}} [0, 1]_{\pi_{RS}} \, \sqrt{2}\hat{B}_{P \uparrow}^{R \uparrow}}  \\
        &\textcolor{cyan}{- [0, 0]_{\pi_{PQ}} [1, 0]_{\pi_{RS}} \, \sqrt{2} \hat{B}_{P \uparrow}^{R \uparrow}} \\
        &\textcolor{blue}{+ [0, 1]_{\pi_{PQ}} [0, 0]_{\pi_{RS}} \, \sqrt{2} \hat{B}_{P \uparrow}^{R \uparrow}} \\ 
        &\textcolor{blue}{- [1, 0]_{\pi_{PQ}} [0, 0]_{\pi_{RS}} \, \sqrt{2} \hat{B}_{P \uparrow}^{R \uparrow}} \\
        &\textcolor{red}{+ [0, 1]_{\pi_{PQ}} [0, 1]_{\pi_{RS}} \, \hat{B}_{P \uparrow}^{R \uparrow}} \\
        &\textcolor{red}{- [0, 1]_{\pi_{PQ}} [1, 0]_{\pi_{RS}} \, \hat{B}_{P \uparrow}^{R \uparrow}} \\
        &\textcolor{red}{- [1, 0]_{\pi_{PQ}} [0, 1]_{\pi_{RS}} \, \hat{B}_{P \uparrow}^{R \uparrow}} \\ 
        &\textcolor{red}{+ [1, 0]_{\pi_{PQ}} [1, 0]_{\pi_{RS}} \, \hat{B}_{P \uparrow}^{R \uparrow}} \Big).
    \end{split}
\end{align}
Note that the terms for case $2, 3$ and $4$ all include $\hat{B}_{P \uparrow}^{R \uparrow}$. We have therefore succeeded in bringing all the sector operators except one to a form where their exponentials are realized with a rotation on the same qubit.

However, we need to consider the case $1$ terms. They take the general form after the transformations so far:
\begin{equation} \label{pqrs_case_1_term}
    U_3 \left( {[0,0]_{\pi_{PQ}} [0,0]_{\pi_{RS}} \, \frac{1}{2} \left(\hat{B}_{P \uparrow}^{R \uparrow} - \hat{B}_{P \uparrow}^{R \downarrow} - \hat{B}_{P \downarrow}^{R \uparrow} + \hat{B}_{P \downarrow}^{R \downarrow} \right)} \right) U_3^{\dagger}.
\end{equation}
At this point, it is useful to distinguish between two subspaces of the larger $[0,0]_{\pi_{PQ}} [0,0]_{\pi_{RS}}$ space: the subspace of states with an odd number of doubly occupied pairs $\{P \uparrow, Q \downarrow \}$, $\{P \downarrow, Q \uparrow \}$, $\{R \uparrow, S \downarrow \}$, and $\{R \downarrow, S \uparrow \}$, and the subspace of states with an even number. We refer to them as the odd and even subspaces. Consider an example of a state from the odd subspace where we have a single doubly occupied pair $\{P \uparrow, Q \downarrow \}$. The statevector representing this state will take on the following form after the parity encoding transformation and the CSWAPs (the CSWAPs have no effect here but are included for completeness):
\begin{equation}
    U_2 U_1 \ket{0_{S\downarrow}0_{R \downarrow}1_{Q \downarrow}0_{P \downarrow}0_{S \uparrow }0_{R \uparrow}0_{Q \uparrow}1_{P \uparrow}} = \ket{0_{R \downarrow}0_{P \downarrow}0_{R \uparrow}1_{P \uparrow}}.
\end{equation}
References to the $Q$ and $S$ qubits have been omitted in the last equality: they are unchanged in the following example and are in the zero states. We look at the changes that $\ket{0_{R \downarrow}0_{P \downarrow}0_{R \uparrow}1_{P \uparrow}}$ undergoes when acted on by the operator in Eq.~\eqref{pqrs_case_1_term}:
\begin{align}
    \begin{split}
        \ket{0_{R \downarrow}0_{P \downarrow}0_{R \uparrow}1_{P \uparrow}} & \overset{\textcolor{orange}{\exp\left(-\frac{\pi}{4} Z_{R \uparrow} \hat{B}^{P \downarrow}_{P \uparrow}\right)}}{\longrightarrow} \frac{1}{\sqrt{2}} (\ket{0_{R \downarrow}0_{P \downarrow}0_{R \uparrow}1_{P \uparrow}} \\
    &  \quad \quad \quad \quad \quad \quad \quad- \ket{0_{R \downarrow}1_{P \downarrow}0_{R \uparrow}0_{P \uparrow}}
     ) \\
     &\overset{\textcolor{brown}{\exp\left(-\frac{\pi}{4} Z_{P \uparrow} \hat{B}^{R \downarrow}_{R \uparrow}\right)}}{\longrightarrow} (\mathrm{unchanged}) \\
     &\overset{\mathrm{Mid. \, op. \, in \, Eq. \, \eqref{pqrs_case_1_term}}}{\longrightarrow} \frac{1}{2\sqrt{2}} (2 \times \ket{0_{R \downarrow}0_{P \downarrow}1_{R \uparrow}0_{P \uparrow}} \\
    &\quad \quad \quad \quad \quad \quad \quad \quad  -2 \times\ket{1_{R \downarrow}0_{P \downarrow}0_{R \uparrow}0_{P \uparrow}}) \\
    & \overset{\, \, \, \textcolor{brown}{\exp\left(\frac{\pi}{4} Z_{P \uparrow} \hat{B}^{R \downarrow}_{R \uparrow}\right)} \, \, \, }{\longrightarrow} \ket{0_{R \downarrow}0_{P \downarrow}1_{R \uparrow}0_{P \uparrow}} \\
    & \overset{\, \, \, \textcolor{orange}{\exp\left(\frac{\pi}{4} Z_{R \uparrow} \hat{B}^{P \downarrow}_{P \uparrow}\right)} \, \, \,}{\longrightarrow} (\mathrm{unchanged})
    \end{split}
\end{align}
The total change is therefore
\begin{equation}
    \ket{0_{R \downarrow}0_{P \downarrow}0_{R \uparrow}1_{P \uparrow}} \overset{\mathrm{Eq.} \, \ref{pqrs_case_1_term}}{\longrightarrow}
    \ket{0_{R \downarrow}0_{P \downarrow}1_{R \uparrow}0_{P \uparrow}}.
\end{equation}
The key result is that the operator in Eq.~\eqref{pqrs_case_1_term} acts on $\ket{0_{R \downarrow}0_{P \downarrow}0_{R \uparrow}1_{P \uparrow}}$ as $\hat{B}_{P \uparrow}^{R \uparrow}$. In fact, it can be verified that the operator acts as $\hat{B}_{P \uparrow}^{R \uparrow}$ on all states in the odd subspace of $[0,0]_{\pi_{PQ}} [0,0]_{\pi_{RS}}$. For the subspace with an even number of pairs, it can be shown that the operator behaves as
\begin{equation} \label{pqrs_even_subspace}
    {\exp\left( \frac{\pi}{4} Z_{R \uparrow} \hat{B}_{P \uparrow}^{P \downarrow} \right)} \left( \frac{1}{\sqrt{2}} \left( \hat{B}_{P \uparrow}^{R \uparrow} + \hat{B}_{P \downarrow}^{R \downarrow}  \right) \right) {\exp\left(-\frac{\pi}{4} Z_{R \uparrow} \hat{B}_{P \uparrow}^{P \downarrow} \right)}.
\end{equation}
This implies that if the ${\exp\left( \frac{\pi}{4} Z_{R \uparrow} \hat{B}_{P \uparrow}^{P \downarrow} \right)}$ rotation of $U_3$ is omitted, then the operator will behave as $ \frac{1}{\sqrt{2}} \left( \hat{B}_{P \uparrow}^{R \uparrow} + \hat{B}_{P \downarrow}^{R \downarrow}  \right)$ on the even subspace. We are satisfied with the form $ \frac{1}{\sqrt{2}} \left( \hat{B}_{P \uparrow}^{R \uparrow} + \hat{B}_{P \downarrow}^{R \downarrow}  \right)$ since it consists of two commuting operators $\hat{B}_{P \uparrow}^{R \uparrow}$ and $\hat{B}_{P \downarrow}^{R \downarrow}$. We can effectively cancel the effect of ${\exp\left( \frac{\pi}{4} Z_{R \uparrow} \hat{B}_{P \uparrow}^{P \downarrow} \right)}$ from $U_3$ in the even subspace by conjugating Eq.~\eqref{pqrs_after_hops} with the inverse, ${\exp\left(-\frac{\pi}{4} Z_{R \uparrow} \hat{B}_{P \uparrow}^{P \downarrow} \right)}$, conditioned on $[0,0]_{\pi_{PQ}} [0,0]_{\pi_{RS}}$ and $[n_{pairs} = \mathrm{even}]$, where $[n_{pairs} = \mathrm{even}]$ is to be understood as the condition on an even number of doubly occupied pairs. Define
\begin{equation}
    U_4 := \exp\left(-[0,0]_{\pi_{PQ}} [0,0]_{\pi_{RS}} [n_{pairs} = \mathrm{even}]\frac{\pi}{4} Z_{R \uparrow} \hat{B}_{P \uparrow}^{P \downarrow} \right),
\end{equation}
and we can then write
\begin{align} \label{pqrs_after_u4}
    \begin{split}
        U_4 U_3 U_2 U_1 (^{[0]}\hat{B}_{PQ}^{RS}) U_1^{\dagger} U_2^{\dagger} U_3^{\dagger} U_4^{\dagger}
        &= \textcolor{magenta}{
        [0,0]_{\pi_{PQ}} [0,0]_{\pi_{RS}} [n_{pairs}=\mathrm{{odd}}] \hat{B}_{P \uparrow}^{R \uparrow}} \\
        &\textcolor{magenta}{+ [0,0]_{\pi_{PQ}} [0,0]_{\pi_{RS}} [n_{pairs}=\mathrm{{even}}] \left( \frac{1}{\sqrt{2}} \left( \hat{B}_{P \uparrow}^{R \uparrow} + \hat{B}_{P \downarrow}^{R \downarrow} \right) \right) }
          \\
        & + \frac{1}{2}  \Big(\textcolor{cyan}{ [0, 0]_{\pi_{PQ}} [0, 1]_{\pi_{RS}} \, \sqrt{2}\hat{B}_{P \uparrow}^{R \uparrow}}  \\
        &\textcolor{cyan}{- [0, 0]_{\pi_{PQ}} [1, 0]_{\pi_{RS}} \, \sqrt{2} \hat{B}_{P \uparrow}^{R \uparrow}} \\
        &\textcolor{blue}{+ [0, 1]_{\pi_{PQ}} [0, 0]_{\pi_{RS}} \, \sqrt{2} \hat{B}_{P \uparrow}^{R \uparrow}} \\ 
        &\textcolor{blue}{- [1, 0]_{\pi_{PQ}} [0, 0]_{\pi_{RS}} \, \sqrt{2} \hat{B}_{P \uparrow}^{R \uparrow}} \\
        &\textcolor{red}{+ [0, 1]_{\pi_{PQ}} [0, 1]_{\pi_{RS}} \, \hat{B}_{P \uparrow}^{R \uparrow}} \\
        &\textcolor{red}{- [0, 1]_{\pi_{PQ}} [1, 0]_{\pi_{RS}} \, \hat{B}_{P \uparrow}^{R \uparrow}} \\
        &\textcolor{red}{- [1, 0]_{\pi_{PQ}} [0, 1]_{\pi_{RS}} \, \hat{B}_{P \uparrow}^{R \uparrow}} \\ 
        &\textcolor{red}{+ [1, 0]_{\pi_{PQ}} [1, 0]_{\pi_{RS}} \, \hat{B}_{P \uparrow}^{R \uparrow}} \Big).
    \end{split}
\end{align}
In practice, however, we will not bring the case $1$ terms and the case $2, 3$ and $4$ terms to the form in Eq.~\eqref{pqrs_after_u4} simultaneously. We will take care of the case $1$ terms first. We will implement a variant of $U_4$,
\begin{equation} \label{pqrs_u4_prime}
    U_4' := \exp\left(-[n_{R \uparrow} \neq n_{R \downarrow}]\frac{\pi}{4} Z_{R \uparrow} \hat{B}_{P \uparrow}^{P \downarrow} \right),
\end{equation}
with a condition on the occupation numbers of $R \uparrow$ and $R \downarrow$ being different. Some thought shows that this operator behaves the same as $U_4$ on the even subspace of $[0,0]_{\pi_{PQ}} [0,0]_{\pi_{RS}}$, and it acts as the identity on the odd subspace, i.e. we do get the same terms for case $1$ if we replace $U_4$ by $U_4'$ in Eq.~\eqref{pqrs_after_u4}. It will, however, change states outside $[0,0]_{\pi_{PQ}} [0,0]_{\pi_{RS}}$, so some of the other terms will not be the same. This is not a problem if we carry through the transformation,
\begin{multline} \label{pqrs_case_1_transformation}
    C:=\exp \left([0,0]_{\pi_{PQ}} [0,0]_{\pi_{RS}} [n_{pairs}=\mathrm{{odd}}] \theta \hat{B}_{P \uparrow}^{R \uparrow} \right) 
    \\ \times \exp \left( [0,0]_{\pi_{PQ}} [0,0]_{\pi_{RS}} [n_{pairs}=\mathrm{{even}}] \frac{\theta}{\sqrt{2}} \left( \hat{B}_{P \uparrow}^{R \uparrow} + \hat{B}_{P \downarrow}^{R \downarrow} \right) \right),
\end{multline}
and then undo $U_4'$ immediately after by adding $U_4'^{\dagger}$. Note that $C$ only changes states in the $[0,0]_{\pi_{PQ}} [0,0]_{\pi_{RS}}$ space.  If we followed on by adding $U_1^{\dagger} U_2^{\dagger} U_3^{\dagger}$, we would have an implementation of $\exp \left( \theta \, ^{[0]}\hat{B}_{PQ}^{RS} \right)$ on the $[0,0]_{\pi_{PQ}} [0,0]_{\pi_{RS}}$ subspace. Instead, following $U_4'^{\dagger}$, we add
\begin{align} \label{pqrs_case_234_transformation}
    \begin{split}
        D &:= \exp \left( [0, 0]_{\pi_{PQ}} [0, 1]_{\pi_{RS}} \, \frac{\theta}{\sqrt{2}} \hat{B}_{P \uparrow}^{R \uparrow} \right)  \\
        & \times \exp \left( - [0, 0]_{\pi_{PQ}} [1, 0]_{\pi_{RS}} \, \frac{\theta}{\sqrt{2}} \hat{B}_{P \uparrow}^{R \uparrow} \right) \\
        &\times  \exp \left( [0, 1]_{\pi_{PQ}} [0, 0]_{\pi_{RS}} \, \frac{\theta}{\sqrt{2}} \hat{B}_{P \uparrow}^{R \uparrow} \right) \\ 
        &\times \exp \left( - [1, 0]_{\pi_{PQ}} [0, 0]_{\pi_{RS}} \, \frac{\theta}{\sqrt{2}} \hat{B}_{P \uparrow}^{R \uparrow} \right) \\
        &\times \exp \left( [0, 1]_{\pi_{PQ}} [0, 1]_{\pi_{RS}} \, \frac{\theta}{2} \hat{B}_{P \uparrow}^{R \uparrow} \right) \\
        &\times \exp \left( - [0, 1]_{\pi_{PQ}} [1, 0]_{\pi_{RS}} \, \frac{\theta}{2} \hat{B}_{P \uparrow}^{R \uparrow} \right) \\
        &\times \exp \left( - [1, 0]_{\pi_{PQ}} [0, 1]_{\pi_{RS}} \, \frac{\theta}{2} \hat{B}_{P \uparrow}^{R \uparrow} \right) \\ 
        &\times \exp \left( [1, 0]_{\pi_{PQ}} [1, 0]_{\pi_{RS}} \, \frac{\theta}{2} \hat{B}_{P \uparrow}^{R \uparrow} \right),
    \end{split}
\end{align}
which changes states in the case $2, 3$, and $4$ spaces, but acts as the identity in case $1$.
The overall implementation of $\exp \left( \theta \, ^{[0]}\hat{B}_{PQ}^{RS} \right)$ will be
\begin{equation} \label{pqrs_implementation}
    U_1^{\dagger} U_2^{\dagger} U_3^{\dagger} D U_4'^{\dagger} C U_4' U_3 U_2 U_1.
\end{equation}
States in the case $1$ space are transformed as
\begin{equation}
    U_1^{\dagger} U_2^{\dagger} U_3^{\dagger} U_4'^{\dagger} C U_4' U_3 U_2 U_1,
\end{equation}
while states in the case $2, 3$ and $4$ spaces change by
\begin{equation}
    U_1^{\dagger} U_2^{\dagger} U_3^{\dagger} D  U_3 U_2 U_1,
\end{equation}
The greater complexity results from the fact that we need two frames: one for case $1$ and another for the remaining cases.

\subsubsection{Quantum circuit construction}
We now look at a specific quantum circuit realization of $\exp \left( \theta \, ^{[0]}\hat{B}_{PQ}^{RS} \right)$, following Eq.~\eqref{pqrs_implementation}. The high-level circuit is shown in Fig.~\ref{fig:a_pqrs_high_level} in the main text. We explain the details in this section.

We will use a slightly modified version of $U_1$ from the previous section that includes two additional $CX$ gates, $CX_{Q \downarrow \rightarrow Q \uparrow}$ and $CX_{S \downarrow \rightarrow S \uparrow}$:
\begin{equation} \label{pqrs_u1_in_circuit}
    U_1' := CX_{Q \downarrow \rightarrow Q \uparrow} CX_{S \downarrow \rightarrow S \uparrow} CX_{P \uparrow \rightarrow Q \downarrow} CX_{P \downarrow \rightarrow Q \uparrow} CX_{R \uparrow \rightarrow S \downarrow} CX_{R \downarrow \rightarrow S \uparrow}.
\end{equation}
The new effect compared to $U_1$ is to encode $\pi_{P \uparrow Q \downarrow P \downarrow Q \uparrow}$ and $\pi_{R \uparrow S \downarrow R \downarrow S \uparrow}$ on $Q \uparrow$ and $S \uparrow$, respectively. This means that the parity of the pairs $\{P \downarrow, Q \uparrow \}$ and $\{R \downarrow, S \uparrow \}$ are no longer encoded directly on single qubits, but it allows us to condition more easily on the different cases that we will be dealing with. For example, we can condition on $[0,0]_{\pi_{PQ}}$ by controlling on the state of a single qubit $Q \uparrow$ instead of both $Q \downarrow$ and $Q \uparrow$. Slight care must be exercised, however, since $Q \uparrow$ alone cannot distinguish $[0,0]_{\pi_{PQ}}$ from $[1,1]_{\pi_{PQ}}$ where the operator must act as the identity. In some cases, we will therefore need to control on $Q \downarrow$ as well.

The two CSWAPs from $U_2$ in Eq.~\eqref{pqrs_u2} can each be implemented with two $CX$ gates and a Toffoli gate. The Toffoli gate can be decomposed using $6$ $CX$s. Each CSWAP then costs $8$ $CX$ gates.

The first unitary in Eq.~\eqref{pqrs_u3}, $\exp\left( [0,0]_{\pi_{RS}} \frac{\pi}{4} Z_{P \uparrow} \hat{B}^{R \downarrow}_{R \uparrow}\right)$, is implemented as a qubit single excitation between $R \uparrow$ and $R \downarrow$ with a phase contribution from $Z_{P \uparrow}$. To condition on $[0,0]_{\pi_{RS}}$, $S \uparrow$ is added as a control qubit to the central $CR_y$ gate, giving a $C^2R_y$ gate. The $C^2R_y$ gate can be realized with four $CX$s, and the total number of two-qubit gates needed for the excitation is $8$ ($4$ from the $C^2R_y$ gate and $4$ from the surrounding $CX$ and $CZ$ gates).

The second unitary of $U_3$ in Eq.~\eqref{pqrs_u3}, $\exp\left( [0,0]_{\pi_{PQ}} \frac{\pi}{4} Z_{R \uparrow} \hat{B}^{P \downarrow}_{P \uparrow}\right)$, could be implemented similarly. However, since we conjugate afterwards with $U_4' = \exp\left(-[n_{R \uparrow} \neq n_{R \downarrow}]\frac{\pi}{4} Z_{R \uparrow} \hat{B}_{P \uparrow}^{P \downarrow} \right)$ which is the same single excitation operator but with a different condition and rotation angle, we get some cancellation of gates when composing the circuits, and we can use a $UCR_y$ gate to take care of the rotation part. In particular, the uniformly controlled gate will implement the equivalent of four adjacent $C^4R_y$ gates with $P \uparrow$ as the target and $P \downarrow, Q \uparrow, R \uparrow$, and $R \downarrow$ as control qubits. For $\exp\left( [0,0]_{\pi_{PQ}} \frac{\pi}{4} Z_{R \uparrow} \hat{B}^{P \downarrow}_{P \uparrow}\right)$ in isolation, we only need two control qubits, $P \downarrow$ and $Q \uparrow$, but to do the $UCR_y$, all control qubits should formally be the same, so we include $R \uparrow$ and $R \downarrow$ because they are required for $U_4'$ (and, similarly, we add $Q \uparrow$ as control for $U_4'$). Four $C^4R_y$ gates can be shown to be sufficient to do the required rotations, and they can be implemented using $10$ $CX$ gates with the \texttt{UCRYGate} in \texttt{qiskit}. The total cost in terms of two-qubit gates for the implementation of $\exp\left(-[n_{R \uparrow} \neq n_{R \downarrow}]\frac{\pi}{4} Z_{R \uparrow} \hat{B}_{P \uparrow}^{P \downarrow} \right)\exp\left( [0,0]_{\pi_{PQ}} \frac{\pi}{4} Z_{R \uparrow} \hat{B}^{P \downarrow}_{P \uparrow}\right)$ is then $12$ $CX$s. Note that the phase contribution from the $Z_{R \uparrow}$ factor is taken care of in those constructions without the explicit use of $CZ$ gates. Note also that the condition $[n_{R \uparrow} \neq n_{R \downarrow}]$ refers to the occupation numbers in the input statevector \textit{before} any of the unitary transformations (as with all conditions). Even though the first unitary $\exp\left( [0,0]_{\pi_{RS}} \frac{\pi}{4} Z_{P \uparrow} \hat{B}^{R \downarrow}_{R \uparrow}\right)$ of $U_3$ actually changes $R \uparrow$ and $R \downarrow$, the condition is still realized simply by controlling on the states of the two qubits being different.

Now we wish to construct a circuit for the unitary in Eq.~\eqref{pqrs_case_1_transformation}, i.e. the transformation which rotates states in the case $1$ space. We shall conjugate the circuit with $CX_{P \uparrow \rightarrow R \uparrow} CX_{P \downarrow \rightarrow R \downarrow}$. Consider then the first of the two exponentials in Eq.~\eqref{pqrs_case_1_transformation},
\begin{equation} \label{pqrs_case_1_odd_term}
    \exp\left([0,0]_{\pi_{PQ}} [0,0]_{\pi_{RS}} [n_{pairs}=\mathrm{{odd}}] \theta \hat{B}_{P \uparrow}^{R \uparrow}\right).
\end{equation}
We will realize this unitary with an excitation $\exp\left([n_{pairs}=\mathrm{{odd}}] \frac{\theta}{2} \hat{B}_{P \uparrow}^{R \uparrow}\right)$ and its inverse, and two $C^4X$ gates. Strictly speaking, we implement a looser variant of $\exp\left([n_{pairs}=\mathrm{{odd}}] \frac{\theta}{2} \hat{B}_{P \uparrow}^{R \uparrow}\right)$ where we allow states outside the $[0,0]_{\pi_{PQ}} [0,0]_{\pi_{RS}}$ space to be changed. In particular, we use a single $C^2R_y$ gate controlled on $R \uparrow$ and $R \downarrow$ being in the $\ket{1}$ and $\ket{0}$ states, respectively, as the rotation part of the excitation. One can check that those are sufficient conditions to realize $\exp\left(\frac{\theta}{2} \hat{B}_{P \uparrow}^{R \uparrow}\right)$ on $[n_{pairs}=\mathrm{{odd}}]$, keeping in mind that we transformed with $CX_{P \uparrow \rightarrow R \uparrow}$ and $CX_{P \downarrow \rightarrow R \downarrow}$. The inverse excitation will then be conjugated by the $C^4X$ gates with $P \uparrow$ as the target and $S \downarrow, S \uparrow, Q \downarrow$, and $Q \uparrow$ as controls, all with control state $\ket{0}$. The effect of the conjugation is to invert the inverse excitation in the $[0,0]_{\pi_{PQ}} [0,0]_{\pi_{RS}}$ case, allowing the two rotations to combine to give $\exp\left([0,0]_{\pi_{PQ}} [0,0]_{\pi_{RS}}[n_{pairs} = \mathrm{odd}] \theta \hat{B}_{P \uparrow}^{R \uparrow}\right)$ as desired. If we are not in the $[0,0]_{\pi_{PQ}} [0,0]_{\pi_{RS}}$ case, the $C^4X$ gates will have no effect, and the rotations cancel.

The circuit for the second exponential in Eq.~\eqref{pqrs_case_1_transformation},
\begin{equation} \label{pqrs_case_1_even_term}
    \exp \left([0,0]_{\pi_{PQ}} [0,0]_{\pi_{RS}} [n_{pairs} = \mathrm{even}]\frac{\theta}{\sqrt{2}} \left( \hat{B}_{P \uparrow}^{R \uparrow} + \hat{B}_{P \downarrow}^{R \downarrow} \right) \right),
\end{equation}
is implemented similarly. The unitary can be separated into a product of two exponentials since $\hat{B}_{P \uparrow}^{R \uparrow}$ and $\hat{B}_{P \downarrow}^{R \downarrow}$ commute. For each of those, we use the same construction as above with the inverses. The exponential with the generator $\hat{B}_{P \uparrow}^{R \uparrow}$ can be combined with the exponential in Eq.~\eqref{pqrs_case_1_odd_term}, and we can use a construction based on a $UCR_y$ gate as we have seen many examples of by now. The exponential with $\hat{B}_{P \downarrow}^{R \downarrow}$ will need its own separate circuit, and the $C^4X$ gates should also target $P \downarrow$. The $C^4X$ gates can be decomposed with uniformly controlled $R_z$ gates, and Eq.~\eqref{pqrs_case_1_transformation} can be implemented with a total of $56$ two-qubit gates.

Following Eq.~\eqref{pqrs_implementation}, we add the circuit for $U_4'^{\dagger}$ next. To condition on $n_{R \uparrow} \neq n_{R \downarrow}$, we need to control on $R \uparrow$ and $R \downarrow$ being in different states, so we require two $C^3R_y$ gates as the rotation part of the circuit (the last control qubit is $P \downarrow$). Using \texttt{qiskit}'s \texttt{UCRYGate} for the rotation gates, $U_4'^{\dagger}$ can be implemented with $10$ $CX$ gates.

Eq.~\eqref{pqrs_case_234_transformation} is also realized with a central $UCR_y$ gate. To condition on the different cases, we need five control qubits, $Q \uparrow, R \uparrow, S \uparrow, Q \downarrow$, and $S \downarrow$, and eight distinct control states (one for each sector), i.e. eight $C^5R_y$ gates. For example, to realize
\begin{equation}
    \exp \left([0, 0]_{\pi_{PQ}} [0, 1]_{\pi_{RS}} \, \sqrt{2} \theta\hat{B}_{P \uparrow}^{R \uparrow} \right)
\end{equation}
we control on $Q \downarrow$  and $Q \uparrow$ being in the $\ket{0}$ states for the $[0, 0]_{\pi_{PQ}}$ condition, $S \downarrow$ and $S \uparrow$ being in $\ket{0}$ and $\ket{1}$ states, respectively, for the $[0, 1]_{\pi_{RS}}$ condition, and $R \uparrow$ being in the $\ket{1}$ state. The rotations can be implemented with $28$ $CX$ gates and rotation angles that are all linear in $\theta$.

The last part is then to add $U_3^{\dagger}$, $U_2^{\dagger}$, and $U_1'^{\dagger}$ to the circuit, and we have an implementation of $\exp\left(\theta ^{[0]}\hat{B}_{PQ}^{RS}\right)$. The cost of $U_3^{\dagger}$ when no merging with $U_4'^{\dagger}$ is done is $16$ two-qubit gates.

We summarize the cost in terms of the number of two-qubit gates here
\begin{itemize}
    \item $U_1'$ and $U_1'^{\dagger}$, Eq.~\eqref{pqrs_u1_in_circuit}: $2 \times 6 = 12$
    \item $U_2$ and $U_2^{\dagger}$, Eq.~\eqref{pqrs_u2}: $2 \times 16 = 32$
    \item $U_3$ and $U_4'$, Eqs.~\eqref{pqrs_u3} and \eqref{pqrs_u4_prime}: $8 + 12 = 20$
    \item $C$, Eq.~\eqref{pqrs_case_1_transformation}: $56$
    \item $U_4'^{\dagger}$, Eq.~\eqref{pqrs_u4_prime}: $10$
    \item $D$, Eq.~\eqref{pqrs_case_234_transformation}: $28$
    \item $U_3^{\dagger}$, Eq.~\eqref{pqrs_u3}: $16$
\end{itemize}
The total is $174$ two-qubit gates.

\section{$^{[1]}\hat{A}_{PQ}^{RS}$} \label{app:1_a_pqrs}
\subsection{Circuit for the fermionic layer}
We consider the construction of the fermionic layer for $^{[1]}\hat{A}_{PQ}^{RS}$ with states of the general form:
\begin{equation*}
    \ket{\{e_\downarrow \}, q_{S \downarrow}, \{d_\downarrow \}, q_{R \downarrow}, \{c_\downarrow \}, q_{Q \downarrow}, \{b_\downarrow \}, q_{P \downarrow} ,\{a_\downarrow \}, \{e_\uparrow \}, q_{S\uparrow}, \{d_\uparrow \}, q_{R \uparrow}, \{c_\uparrow \}, q_{Q\uparrow}, \{b_\uparrow \}, q_{P \uparrow}, \{a_\uparrow \}}.
\end{equation*}
We do as in previous sections and color code the qubits that contribute with a phase to the different operators that constitute $^{[1]}\hat{A}_{PQ}^{RS}$. The first two statevectors below show the qubits that contribute to $\hat{A}_{P \uparrow Q\uparrow}^{R \uparrow S \uparrow}$ and $\hat{A}_{P \downarrow Q\downarrow}^{R \downarrow S \downarrow}$, respectively. The remaining four show those that contribute to $\hat{A}_{P \uparrow Q\downarrow}^{R \uparrow S \downarrow}, \hat{A}_{P \uparrow Q\downarrow}^{R \downarrow S \uparrow}, \hat{A}_{P \downarrow Q\uparrow}^{R \uparrow S \downarrow}$, and $\hat{A}_{P \downarrow Q\uparrow}^{R \downarrow S \uparrow}$: they are the same as for $^{[0]}\hat{A}_{PQ}^{RS}$, but they are repeated here for convenience:
\begin{align*}
    \ket{\{e_\downarrow \}, q_{S \downarrow}, \{d_\downarrow \}, q_{R \downarrow}, \{c_\downarrow \}, q_{Q \downarrow}, \{b_\downarrow \}, q_{P \downarrow} ,\{a_\downarrow \}, \{e_\uparrow \}, \overset{*}{q_{S\uparrow}}, \textcolor{brown}{\{d_\uparrow \}}, \overset{*}{q_{R \uparrow}}, \{c_\uparrow \}, \overset{*}{q_{Q\uparrow}}, \textcolor{brown}{\{b_\uparrow \}}, \overset{*}{q_{P \uparrow}}, \{a_\uparrow \}}, \\
    \ket{\{e_\downarrow \}, \overset{*}{q_{S \downarrow}}, \textcolor{orange}{\{d_\downarrow \}}, \overset{*}{q_{R \downarrow}}, \{c_\downarrow \}, \overset{*}{q_{Q \downarrow}}, \textcolor{orange}{\{b_\downarrow \}}, \overset{*}{q_{P \downarrow}} ,\{a_\downarrow \}, \{e_\uparrow \}, q_{S\uparrow}, \{d_\uparrow \}, q_{R \uparrow}, \{c_\uparrow \}, q_{Q\uparrow}, \{b_\uparrow \}, q_{P \uparrow}, \{a_\uparrow \}}, \\
        \ket{\{e_\downarrow \}, \overset{*}{q_{S \downarrow}}, \textcolor{blue}{\{d_\downarrow \}}, \textcolor{blue}{q_{R \downarrow}}, \textcolor{blue}{\{c_\downarrow \}}, \overset{*}{q_{Q \downarrow}}, \{b_\downarrow \}, q_{P \downarrow} ,\{a_\downarrow \}, \{e_\uparrow \}, q_{S\uparrow}, \{d_\uparrow \}, \overset{*}{q_{R \uparrow}}, \textcolor{blue}{\{c_\uparrow \}}, \textcolor{blue}{q_{Q\uparrow}}, \textcolor{blue}{\{b_\uparrow \}}, \overset{*}{q_{P \uparrow}}, \{a_\uparrow \}}, \\
    \ket{\{e_\downarrow \}, q_{S \downarrow}, \{d_\downarrow \}, \overset{*}{q_{R \downarrow}}, \textcolor{cyan}{\{c_\downarrow \}}, \overset{*}{q_{Q \downarrow}}, \{b_\downarrow \}, q_{P \downarrow} ,\{a_\downarrow \}, \{e_\uparrow \}, \overset{*}{q_{S\uparrow}}, \textcolor{cyan}{\{d_\uparrow \}}, \textcolor{cyan}{q_{R \uparrow}}, \textcolor{cyan}{\{c_\uparrow \}}, \textcolor{cyan}{q_{Q\uparrow}}, \textcolor{cyan}{\{b_\uparrow \}}, \overset{*}{q_{P \uparrow}}, \{a_\uparrow \}}, \\
    \ket{\{e_\downarrow \}, \overset{*}{q_{S \downarrow}}, \textcolor{red}{\{d_\downarrow \}}, \textcolor{red}{q_{R \downarrow}}, \textcolor{red}{\{c_\downarrow \}}, \textcolor{red}{q_{Q \downarrow}}, \textcolor{red}{\{b_\downarrow \}}, \overset{*}{q_{P \downarrow}} ,\{a_\downarrow \}, \{e_\uparrow \}, q_{S\uparrow}, \{d_\uparrow \}, \overset{*}{q_{R \uparrow}}, \textcolor{red}{\{c_\uparrow \}}, \overset{*}{q_{Q\uparrow}}, \{b_\uparrow \}, q_{P \uparrow}, \{a_\uparrow \}}, \\
    \ket{\{e_\downarrow \}, q_{S \downarrow}, \{d_\downarrow \}, \overset{*}{q_{R \downarrow}}, \textcolor{magenta}{\{c_\downarrow \}}, \textcolor{magenta}{q_{Q \downarrow}}, \textcolor{magenta}{\{b_\downarrow \}}, \overset{*}{q_{P \downarrow}}, \{a_\downarrow \}, \{e_\uparrow \}, \overset{*}{q_{S\uparrow}}, \textcolor{magenta}{\{d_\uparrow \}}, \textcolor{magenta}{q_{R \uparrow}}, \textcolor{magenta}{\{c_\uparrow \}}, \overset{*}{q_{Q\uparrow}}, \{b_\uparrow \}, q_{P \uparrow}, \{a_\uparrow \}}.
\end{align*}
We notice that $\{b_{\uparrow}\}$, $\{b_{\downarrow}\}$, $\{d_{\uparrow}\}$, and $\{d_{\downarrow}\}$ each contribute with a phase to three operators. For example, $\{b_{\uparrow}\}$ contributes to the first, third, and fourth operators. The three operators have a single shared active qubit that is not active in the other operators. The same is the case for the other sets. The shared active qubits are $P \uparrow$, $P \downarrow$, $S \uparrow$, and $S \downarrow$ for the operators with contributions from $\{b_{\uparrow}\}$, $\{b_{\downarrow}\}$, $\{d_{\uparrow}\}$, and $\{d_{\downarrow}\}$, respectively. Conjugation with $CX$ staircases on the qubits in the sets followed by $CZ$s on the shared active qubits will make the qubits in the sets $Z$-free.

As for $^{[0]}\hat{A}_{PQ}^{RS}$, $\{c_{\uparrow}\}$ and $\{c_{\downarrow}\}$ contribute to the last four operators, and we can make the qubits $Z$-free as previously described. The two $CZ$s that we use for this will inevitably target qubits that are active in one of the first two operators, however. The $CZ$s should therefore target two active qubits from the first operator or two from the second. Targeting one from each, for example $P \uparrow$ and $P \downarrow$, will not work, because then we have added $Z$ operators to those generators.

What remains is to take care of the phase contributions from $Q \uparrow$, $Q \downarrow$, $R \uparrow$, and $R \downarrow$ to the last four operators as well as minus signs. For $^{[0]}\hat{A}_{PQ}^{RS}$, the contributions were dealt with by two $CZ$s: one between $Q \uparrow$ and $Q \downarrow$, and one between $R \uparrow$ and $R \downarrow$. This will not work here, because the $CZ$s would add $Z$ operators to the first two generators. We shall not go into the details of the solution, but the problem can be expressed as a system of linear equations over $\mathrm{GF}(2)$, i.e. with bit matrices and bit vectors, and where addition is modulo two. One solution uses a layer of seven $CZ$ gates on the pairs $\{Q \uparrow, R \uparrow \}$, $\{S \uparrow, P \downarrow \}$, $\{Q \uparrow, S \uparrow \}$, $\{P \downarrow, Q \downarrow \}$, $\{R \uparrow, P \downarrow \}$, $\{R \uparrow, R \downarrow \}$, and $\{S \uparrow, R \downarrow \}$, including a single $Z$ gate on $P \downarrow$. The construction also takes care of the signs for $\hat{A}_{P\uparrow Q \downarrow }^{R\downarrow S \uparrow}$ and $\hat{A}_{P\downarrow Q \uparrow }^{R\uparrow S \downarrow}$.

A summary of the different elements of the fermionic layer is given in Sec.~\ref{fermionic_layer_1_a_pqrs} in the main text.

\subsection{Unitary for the frame}
We look at the qubit form of $^{[1]}\hat{A}_{PQ}^{RS}$,
\begin{equation}
        ^{[1]}\hat{B}_{PQ}^{RS} = \frac{1}{\sqrt{3}} \left(\hat{B}_{P \uparrow Q\uparrow}^{R \uparrow S \uparrow} + \hat{B}_{P \downarrow Q\downarrow}^{R \downarrow S \downarrow} + \frac{1}{2} \left(\hat{B}_{P \uparrow Q\downarrow}^{R \uparrow S \downarrow} + \hat{B}_{P \uparrow Q\downarrow}^{R \downarrow S \uparrow} + \hat{B}_{P \downarrow Q\uparrow}^{R \uparrow S \downarrow} + \hat{B}_{P \downarrow Q\uparrow}^{R \downarrow S \uparrow}\right)\right).
\end{equation}
For the two other spin-adapted operators, $\hat{A}_{PP}^{QR}$ and $^{[0]}\hat{A}_{PQ}^{RS}$, the first transformation that we do after the fermionic layer is a parity encoding transformation that encodes the parities of qubit pairs that move together under the action of the spin-adapted operator: for $\hat{A}_{PP}^{QR}$ the pairs $\{P \uparrow, P \downarrow \}$, $\{Q \uparrow, R \downarrow\}$, and $\{Q \downarrow, R \uparrow \}$ move together, so we conjugate with $CX_{P \uparrow \rightarrow P \downarrow}$, $CX_{Q \uparrow \rightarrow R \downarrow}$, and $CX_{Q \downarrow \rightarrow R \uparrow}$. We do the same for the four pairs relevant to $^{[0]}\hat{A}_{PQ}^{RS}$ (with some extra $CX$s in the quantum circuit implementation). However, $^{[1]}\hat{A}_{PQ}^{RS}$ has eight such pairs, and we take a different approach.

Instead of looking at the parities of the pairs that move together under the action of the spin-adapted operator, we shall look at the parities $\pi_{PQ} := \pi_{P \uparrow P \downarrow Q \uparrow Q \downarrow}$, $\pi_{PR} := \pi_{P \uparrow P \downarrow R \uparrow R \downarrow}$, and $\pi_{PQRS} = \pi_{P \uparrow P \downarrow Q \uparrow Q \downarrow R \uparrow R \downarrow S \uparrow S \downarrow}$. They provide information on how the spatial orbitals are occupied relative to each other. For example, $\pi_{PQ} = 0$ implies that either $P$ and $Q$ both have an even number of electrons (i.e. two holes or two electrons), or they are both singly occupied. In either case, we shall say that $P$ and $Q$ "agree". If $\pi_{PQ} = 1$, then one and only one of $P$ and $Q$ is singly occupied, and we shall say that $P$ and $Q$ "disagree". $\pi_{PR}$ is the same. From $\pi_{PQ}$, $\pi_{PR}$, and $\pi_{PQRS}$ we can get information on the agreement / disagreement between all pairs of spatial orbitals by summing the parities together appropriately, modulo $2$.

Before considering the unitaries $U_1$, $U_2$ etc. that we shall conjugate $^{[1]}\hat{B}_{PQ}^{RS}$ with to transform the sector operators, we first look at how the values of $\pi_{PQRS}$, $\pi_{PR}$, and $\pi_{PQ}$ partition the determinants into different sets which relate to the determinant sectors. $^{[1]}\hat{B}_{PQ}^{RS}$ acts on eight qubits, so the space is $256$-dimensional. We shall write the parity "pattern" in short as $[\pi_{PQRS}, \pi_{PR}, \pi_{PQ}]$. The different cases are:
\begin{itemize}
    \item $[\pi_{PQRS}, \pi_{PR}, \pi_{PQ}] = \textcolor{brown}{[0,0,0]}$: all spatial orbitals agree. Therefore, for the determinants in this case 1) all spatial orbitals are singly occupied or 2) all spatial orbitals contain an even number of electrons.
    \item $\textcolor{blue}{[1, 0, 0]}$: $P$, $Q$, and $R$ agree, but they disagree with $S$. Therefore, $P$, $Q$, and $R$ all contain an even number of electrons and $S$ is singly occupied, or vice versa.
    \item $\textcolor{cyan}{[0, 1, 0]}$: $P$ and $Q$ agree, and $R$ and $S$ agree, but they disagree across. Therefore, $P$ and $Q$ are both singly occupied, and $R$ and $S$ both contain an even number of electrons, or vice versa.
    \item $\textcolor{blue}{[1, 1, 0]}$: $P$, $Q$, and $S$ agree, but they disagree with $R$.
    \item $\textcolor{red}{[0, 0, 1]}$: $P$ and $R$ agree, and $Q$ and $S$ agree, but they disagree across.
    \item $\textcolor{blue}{[1, 0, 1]}$: $P$, $R$, and $S$ agree, but they disagree with $Q$.
    \item $\textcolor{red}{[0, 1, 1]}$: $P$ and $S$ agree, and $Q$ and $R$ agree, but they disagree across.
    \item $\textcolor{blue}{[1, 1, 1]}$: $Q$, $R$, and $S$ agree, but they disagree with $P$.
\end{itemize}
Cases that are similar have been given the same color. For example, the blue cases $\textcolor{blue}{[1,0,0]}$, $\textcolor{blue}{[1,1,0]}$, $\textcolor{blue}{[1,0,1]}$, and $\textcolor{blue}{[1,1,1]}$ are similar in that three spatial orbitals agree in all the cases. The cyan case $\textcolor{cyan}{[0,1,0]}$ is somewhat similar to the red cases $\textcolor{red}{[0,0,1]}$ and $\textcolor{red}{[0,1,1]}$, but the pairs of spatial orbitals that agree makes a difference. Each color either represents a determinant sector (the brown case is a single sector) or groups of sectors that behave similarly.

$^{[1]}\hat{B}_{PQ}^{RS}$ cannot change a determinant from one parity pattern to another; the pattern is conserved (except if $^{[1]}\hat{B}_{PQ}^{RS}$ makes the determinant vanish). For the different patterns, we can illustrate the determinant transitions induced by $^{[1]}\hat{B}_{PQ}^{RS}$ with transition graphs which will be useful for understanding the circuit implementation of $\exp\left(\theta \, ^{[1]}\hat{B}_{PQ}^{RS}\right)$. We use the term to denote a graph where the vertices are determinants, and the edges connect determinants that change into each other under the action of the operator.

\begin{figure}
    \centering
    \includegraphics[width=0.5\linewidth]{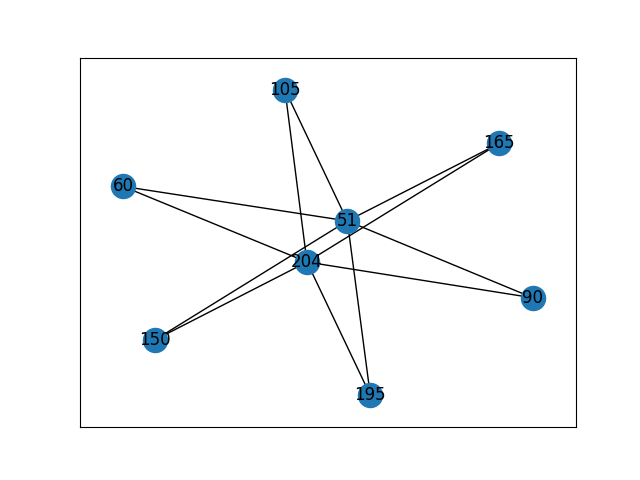}
    \caption{Transition graph for the brown $[\pi_{PQRS}, \pi_{PR}, \pi_{PQ}] = [0,0,0]$ case. The graph shows how different determinants transition to each other under $^{[1]}\hat{B}_{PQ}^{RS}$.}
    \label{fig:hop_graph_brown}
\end{figure}

\begin{figure}
    \centering
    \includegraphics[width=1\linewidth]{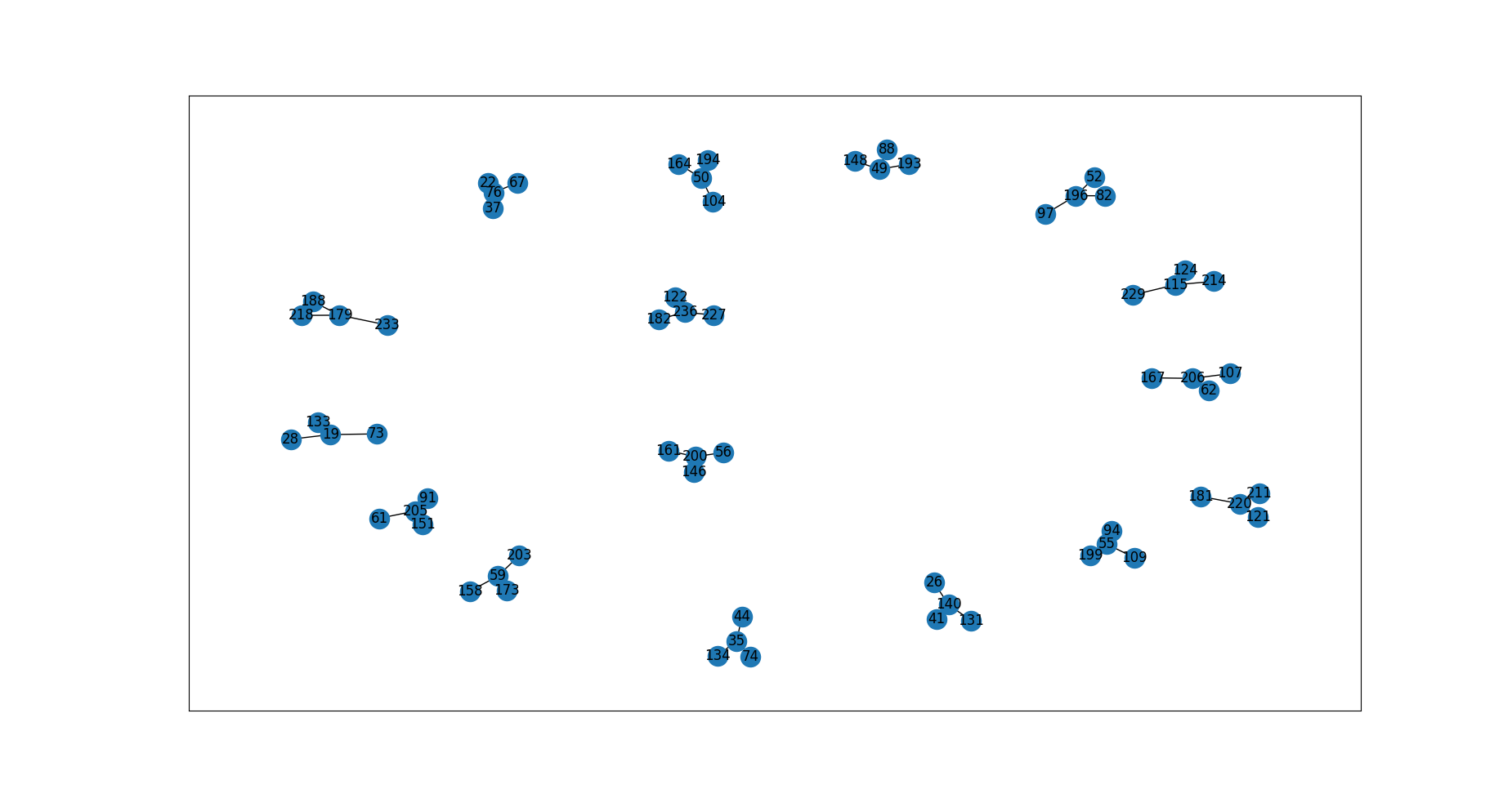}
    \caption{Transition graph for the blue cases.}
    \label{fig:hop_graph_blue}
\end{figure}

\begin{figure}
    \centering
    \includegraphics[width=1\linewidth]{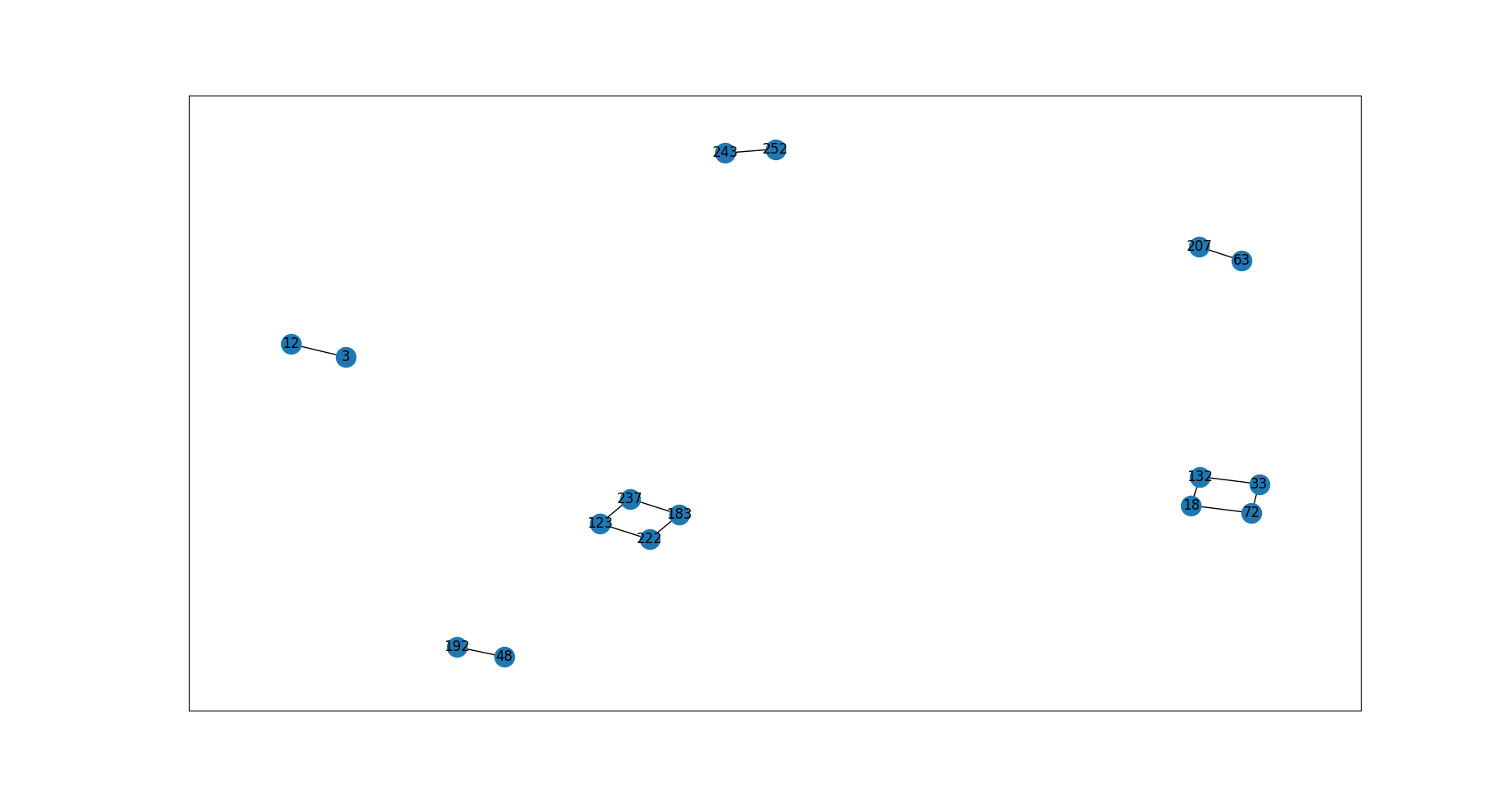}
    \caption{Transition graph for the cyan case.}
    \label{fig:hop_graph_cyan}
\end{figure}

\begin{figure}
    \centering
    \includegraphics[width=1\linewidth]{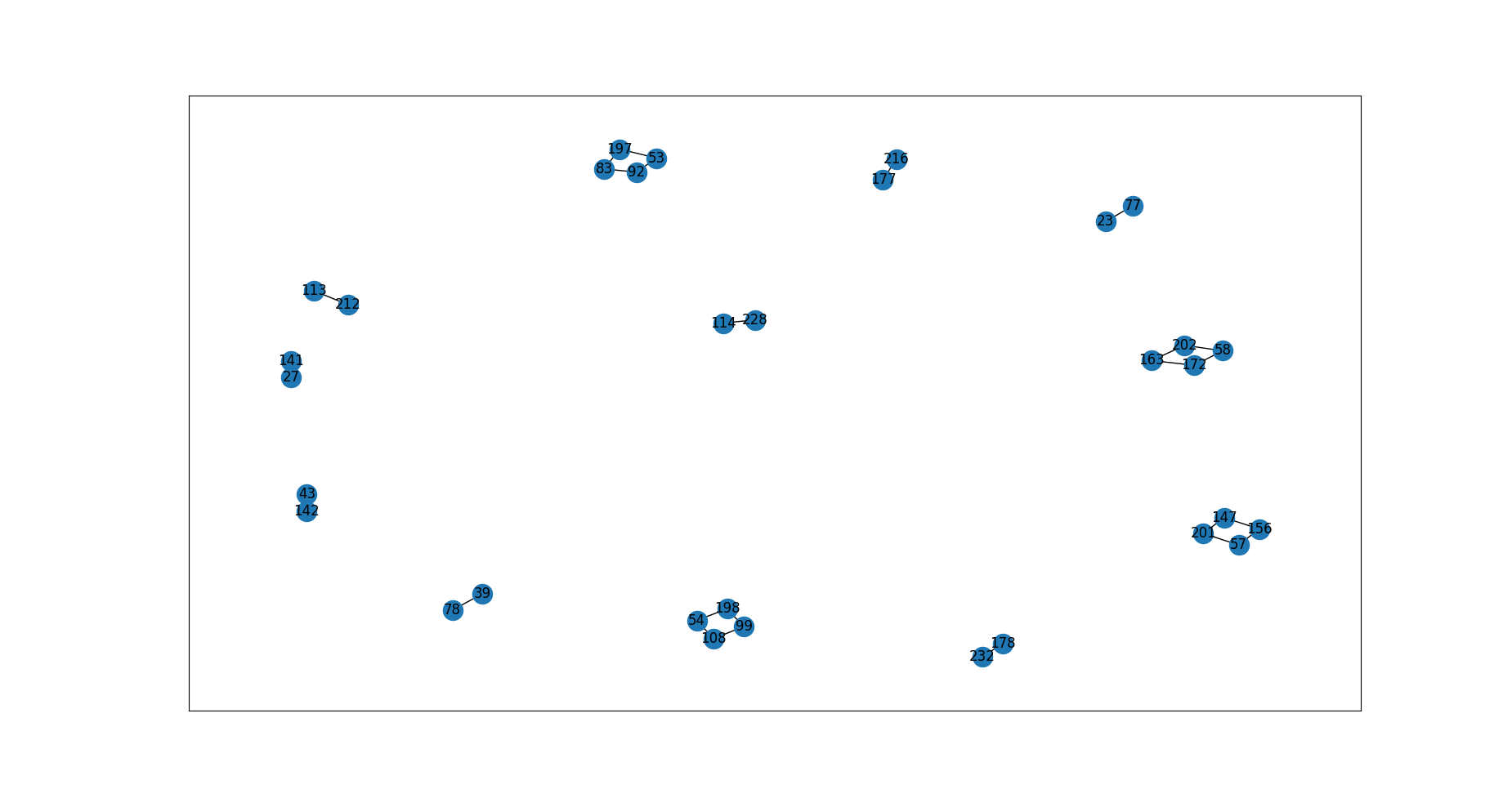}
    \caption{Transition graph for the red cases.}
    \label{fig:hop_graph_red}
\end{figure}

The transition graphs for the brown, blue, cyan, and red cases are shown in Figs.~\ref{fig:hop_graph_brown}-\ref{fig:hop_graph_red}. The graphs are disconnected except for the brown $[0,0,0]$ case. For the connected components that make up the disconnected graphs, there are only three distinct types. The blue cases contain only the type where a single, central node is connected to three leaf nodes. The red and cyan cases contain the type with two connected nodes, and the type with four nodes that form a cycle.

The numbers on the vertices in the graphs correspond to determinants. For example, $105$ corresponds to the determinant $\ket{0_{S\downarrow}1_{R\downarrow}1_{Q\downarrow}0_{P\downarrow}1_{S\uparrow}0_{R\uparrow}0_{Q\uparrow}1_{P\uparrow}}$. This determinant transitions to the states $\ket{0_{S\downarrow}0_{R\downarrow}1_{Q\downarrow}1_{P\downarrow}0_{S\uparrow}0_{R\uparrow}1_{Q\uparrow}1_{P\uparrow}}$ and $\ket{1_{S\downarrow}1_{R\downarrow}0_{Q\downarrow}0_{P\downarrow}1_{S\uparrow}1_{R\uparrow}0_{Q\uparrow}0_{P\uparrow}}$ under $^{[1]}\hat{B}_{PQ}^{RS}$ which are $51$ and $204$ in base $10$, respectively. Hence, the vertex with label $105$ is connected to the vertices with labels $51$ and $204$ in Fig.~\ref{fig:hop_graph_brown}.

We now move on to the discussion of the unitary for the frame which we will explain differently than we did for the two previous spin-adapted operators. Instead of looking at how the generator changes, we shall look at changes in the determinants. We will deal with the brown case separately, and focus on the other cases first: the brown case needs its own frame.

The first transformation that we do is an encoding of $\pi_{P}$, $\pi_{PQ}$, $\pi_{PR}$, and $\pi_{PQRS}$ on the qubits $P \downarrow$, $Q \downarrow$, $R \downarrow$, and $S \downarrow$, respectively, leaving the other qubits unchanged. This is realized with the unitary
\begin{equation} \label{1_apqrs_u1}
    U_1 :=
     CX_{Q \downarrow \rightarrow S \downarrow}
     CX_{P \downarrow \rightarrow R \downarrow}
     CX_{R \downarrow \rightarrow S \downarrow}
     CX_{P \downarrow \rightarrow Q \downarrow}
     CX_{S \uparrow \rightarrow S \downarrow}
     CX_{R \uparrow \rightarrow R \downarrow}
     CX_{Q \uparrow \rightarrow Q \downarrow}
     CX_{P \uparrow \rightarrow P \downarrow}.
\end{equation}

The goal is then to transform the determinants of the blue, cyan, and red cases in a way such that all transitions on the transition graphs can be realized with the same type of operator: a conditioned $\pm iY$ on qubit $P \downarrow$ which becomes a (multi)controlled $R_y$ gate when exponentiated. In other words, we seek to transform all sector operators for the blue, cyan, and red cases such that their exponentials are rotations on the same qubit. For the subgraphs which contain only two nodes, this means that the two connected determinants should be transformed such that they differ only in the $P \downarrow$ position. For determinants that are connected to more than one node, the neighboring nodes should be transformed in a way such that their \textit{sum} differs from the parent node only in the $P \downarrow$ position, also taking into consideration the factors of $\pm 1/\sqrt{3}$ and $\pm 1/(2\sqrt{3})$ from $^{[1]}\hat{B}_{PQ}^{RS}$ that accompany every transition. In some cases, it is also sufficient to have the parent node and the sum of the neighboring nodes be superpositions of states as long as some of the states in the superpositions are the same (except in the $P \downarrow$ position - this is where the only difference should be).

\begin{figure}
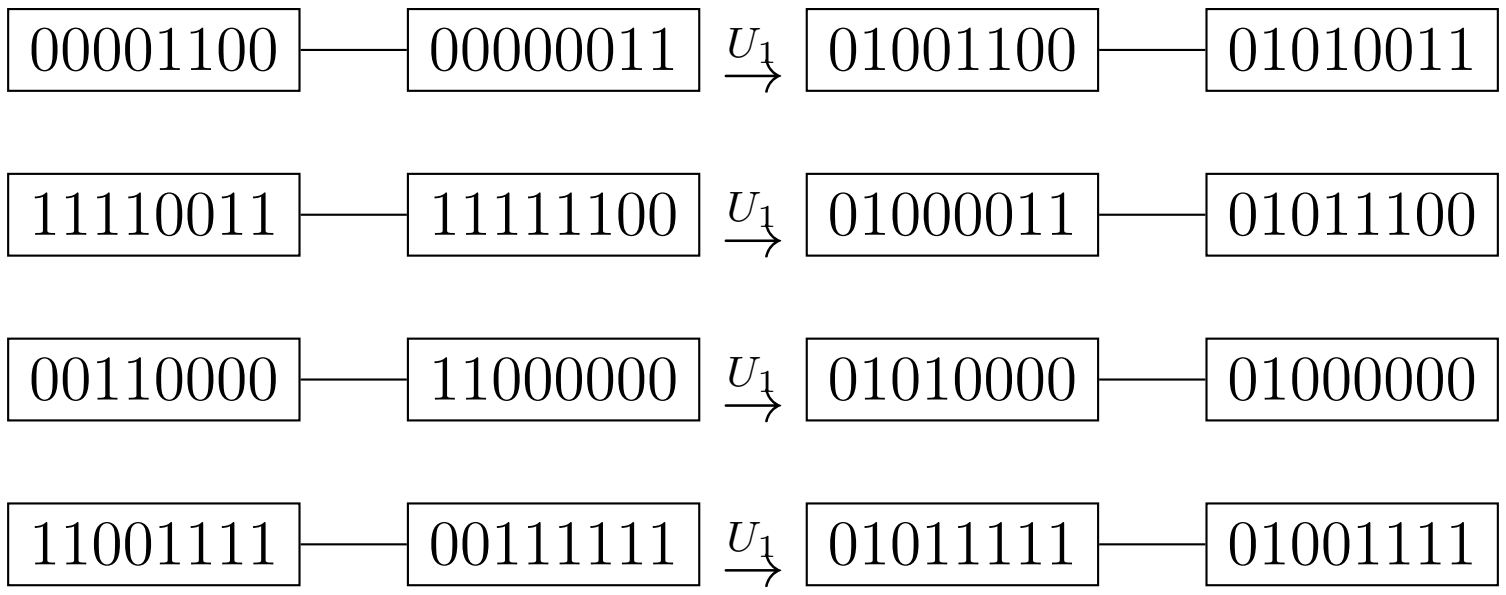

    \centering
\tikz \graph[grow right sep=20, nodes={draw,rectangle}] {
  a [as = $00001100$] -- b [as = $00000011$],
};
$\overset{U_1}{\rightarrow}$
\tikz \graph[grow right sep=20,nodes={draw,rectangle}] {
  a [as = $01001100$] -- b [as = $01010011$],
};
\\ \vspace{5mm}
    \centering
\tikz \graph[grow right sep=20, nodes={draw,rectangle}] {
  a [as = $11110011$] -- b [as = $11111100$],
};
$\overset{U_1}{\rightarrow}$
\tikz \graph[grow right sep=20, nodes={draw,rectangle}] {
  a [as = $01000011$] -- b [as = $01011100$],
};
\\ \vspace{5mm}
    \centering
\tikz \graph[grow right sep=20, nodes={draw,rectangle}] {
  a [as = $00110000$] -- b [as = $11000000$],
};
$\overset{U_1}{\rightarrow}$
\tikz \graph[grow right sep=20, nodes={draw,rectangle}] {
  a [as = $01010000$] -- b [as = $01000000$],
};
\\ \vspace{5mm}
    \centering
\tikz \graph[grow right sep=20, nodes={draw,rectangle}] {
  a [as = $11001111$] -- b [as = $00111111$],
};
$\overset{U_1}{\rightarrow}$
\tikz \graph[grow right sep=20, nodes={draw,rectangle}] {
  a [as = $01011111$] -- b [as = $01001111$],
};
\caption{The effect of $U_1$ on the four two-node connected components of the cyan $[0,1,0]$ transition graph.}
\label{fig:transition_u1}
\end{figure}

As a first concrete example, we look at four of the connected components from the cyan $[0,1,0]$ transition graph: those that contain two nodes. The graphs before and after the transformation by $U_1$ are shown in Fig.~\ref{fig:transition_u1}. The determinants are written as bitstrings with the leftmost bit representing $S \downarrow$ and the rightmost bit representing $P \uparrow$, i.e. the same order as in the blocked spin-order convention with $P < Q < R < S$.
%
%
Note already that the connected states in the bottom two graphs differ only in the $P \downarrow$ position after the transformation: the Hamming distance is $1$. This is what we are looking for. The connected states in the top two graphs differ in more than one position, and they are not in a desirable form. A way to fix those graphs is with two CSWAPs, both controlled on $P \downarrow$, and with the pairs $\{P \uparrow, S \uparrow \}$, and $\{Q \uparrow, R \uparrow\}$ as targets ($\{P \uparrow, R \uparrow \}$ and $\{Q \uparrow, S \uparrow \}$ would work as well). One can see that such a transformation would leave the bottom two graphs unchanged while the top two graphs would be cast into the desired form where the only difference between connected states is at $P \downarrow$.

\begin{figure}
    \centering
    \includegraphics[width=0.5\linewidth]{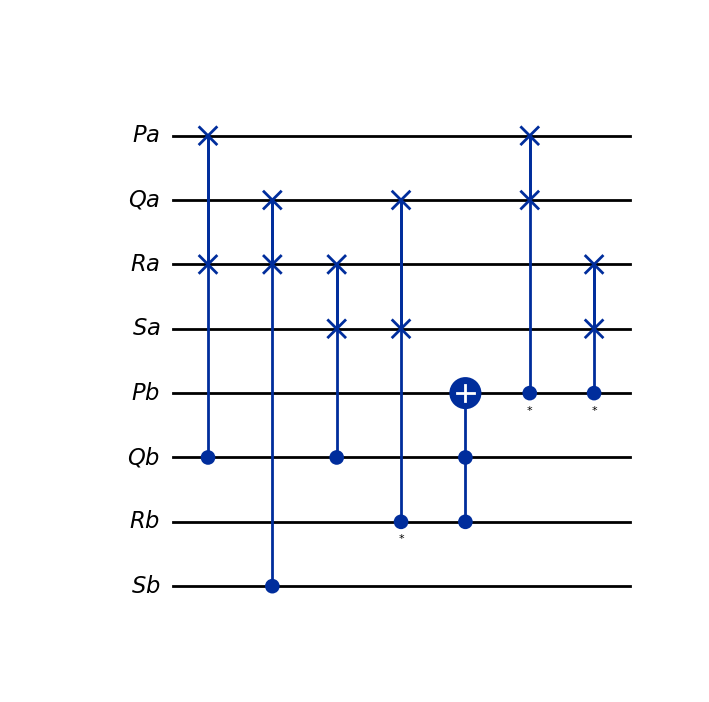}
    \caption{The $U_2$ unitary where $U_2U_1$ transforms subgraphs with two nodes to a form where the states differ only in the $P \downarrow$ position. The asterisks mark the gates relevant to the $[0,1,0]$ case.}
    \label{fig:u2}
\end{figure}

In the end circuit, we have swapped $Q \uparrow$ and $S \uparrow$ beforehand (to take care of other determinants) in which case the two aforementioned CSWAPs should have the targets $\{P \uparrow, Q \uparrow\}$, and $\{R \uparrow, S \uparrow\}$. The full unitary $U_2$ that we transform with after $U_1$ is shown in Fig.~\ref{fig:u2}. The gates relevant to the states in Fig.~\ref{fig:transition_u1} that we mentioned in the preceding paragraph have been marked with an asterisk, while the remaining gates target other basis states. It can be shown that $U_2U_1$ brings all subgraphs with two nodes (of which there are $24$ in total across the transition graphs) to a form where the connected states differ only in the $P \downarrow$ position, i.e. we have already accomplished our goal for many of the determinants.

\begin{figure}
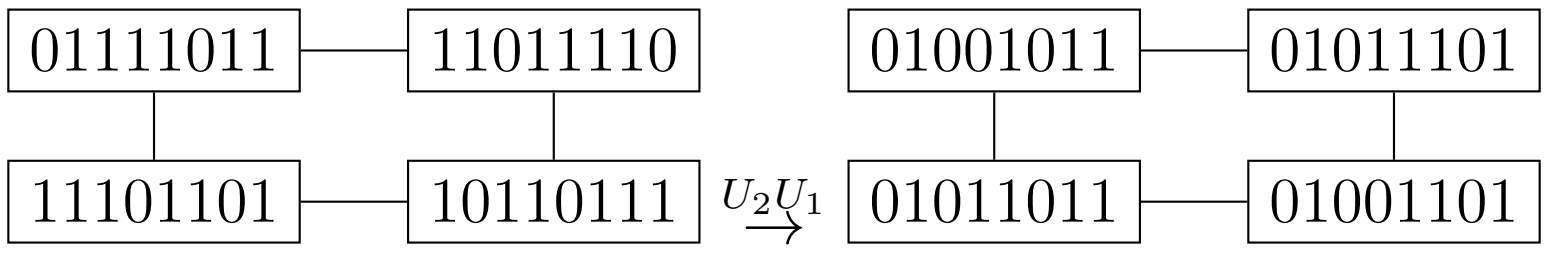

    \centering
\tikz \graph[grow right sep=20, nodes={draw,rectangle}] {
  a [as = $01111011$] -- b [as = $11011110$],
  c [as = $11101101$] -- d [as = $10110111$],
  a -- c,
  b -- d
};
$\overset{U_2U_1}{\rightarrow}$
\tikz \graph[grow right sep=20,nodes={draw,rectangle}] {
  a [as = $01001011$] -- b [as = $01011101$],
  c [as = $01011011$] -- d [as = $01001101$],
  a -- c,
  b -- d
};
\caption{The effect of $U_2U_1$ on one of the four-node connected components of the cyan $[0,1,0]$ transition graph.}
\label{fig:transition_u2u1}
\end{figure}

\begin{figure}
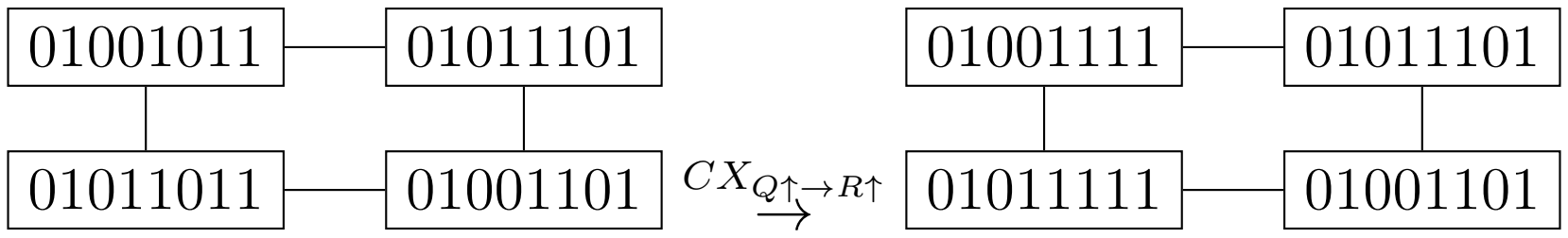

    \centering
\tikz \graph[grow right sep=20, nodes={draw,rectangle}] {
  a [as = $01001011$] -- b [as = $01011101$],
  c [as = $01011011$] -- d [as = $01001101$],
  a -- c,
  b -- d
};
$\overset{CX_{Q \uparrow \rightarrow R \uparrow}}{\rightarrow}$
\tikz \graph[grow right sep=20,nodes={draw,rectangle}] {
  a [as = $01001111$] -- b [as = $01011101$],
  c [as = $01011111$] -- d [as = $01001101$],
  a -- c,
  b -- d
};
\caption{The effect of $CX_{Q \uparrow \rightarrow R \uparrow}$ on the graph in Fig.~\ref{fig:transition_u2u1}. after $U_2U_1$.}
\label{fig:transition_cx_u2u1}
\end{figure}

Next, we look at one of the subgraphs with four nodes from the cyan  $[0,1,0]$ case. There are two such four-node subgraphs as seen in Fig.~\ref{fig:hop_graph_cyan}. The subgraph that we consider is shown before and after the transformation by $U_2U_1$ in Fig.~\ref{fig:transition_u2u1}.
Consider the state at the top left in the graph which is $01001011$ after the transformation. The XOR with the neighboring state to the right and the state below is $00010110$ and $00010000$, respectively. The top left state already differs from the state below only in the $P \downarrow$ position while the Hamming distance to the state to the right is $3$. This can be reduced to $2$ by transforming with $CX_{Q \uparrow \rightarrow R \uparrow}$ which changes the subgraph as shown in Fig.~\ref{fig:transition_cx_u2u1}.
We then apply $R_y(-\pi/2)$ to $Q \uparrow$ which is the only position where the two neighbors of the top left node differ. This will change the states as follows
\begin{align}
    & R_y\left( -\frac{\pi}{2}; Q \uparrow \right) \ket{01001111} = \frac{1}{\sqrt{2}} \left(\ket{01001101} + \ket{01001111}  \right), \\ 
    & R_y\left( -\frac{\pi}{2}; Q \uparrow \right) \ket{01011101} = \frac{1}{\sqrt{2}} \left(\ket{01011101} - \ket{01011111}  \right),\label{ry_transformation_4_nodes_1} \\
    & R_y\left( -\frac{\pi}{2}; Q \uparrow \right) \ket{01011111} = \frac{1}{\sqrt{2}} \left(\ket{01011101} + \ket{01011111}  \right) \label{ry_transformation_4_nodes_2},
\end{align}
where we use $R_y(\theta ; x)$ to denote the rotation angle $\theta$ and the target qubit $x$. Taking the sum of the neighboring states (Eqs.~\eqref{ry_transformation_4_nodes_1} and \eqref{ry_transformation_4_nodes_2}), and multiplying with the factor from $^{[1]}\hat{B}_{PQ}^{RS}$ (which is $\frac{1}{2\sqrt{3}}$ for both transitions), the top left node,
\begin{equation*}
    \frac{1}{\sqrt{2}} \left(\ket{01001101} + \ket{01001111} \right),
\end{equation*}
should transform into
\begin{equation*}
    \frac{1}{\sqrt{6}} \, \ket{01011101},
\end{equation*}
and we can realize this transformation by applying $-iY/\sqrt{3}$ to qubit $P \downarrow$ and projecting onto the zero state of qubit $Q \uparrow$. The exponential then becomes a rotation on $P \downarrow$ (controlled on $Q \uparrow$) which is what we want: $\exp \left(-i \frac{\theta}{\sqrt{3}}\ket{0_{Q \uparrow}} \bra{0_{Q \uparrow}} \otimes  Y_{P \downarrow}\right)$. 

We have explained this from the point of view of the top left node, but regardless of which vertex that we start at, the transitions to the neighbors are realized by $-i\frac{1}{\sqrt{3}}\ket{0_{Q \uparrow}} \bra{0_{Q \uparrow}} \otimes  Y_{P \downarrow}$. Note that while controlling on only $Q \uparrow$ is sufficient for an implementation of $\exp \left(\theta \, ^{[1]} \hat{B}_{PQ}^{RS} \right)$ that works for the few basis states considered here, we are going to include more control qubits in the end circuit to not change other sectors unwantedly. The rotation on $Q \uparrow$ will also include control qubits.

\begin{figure}
    \centering
    \includegraphics[width=0.3\linewidth]{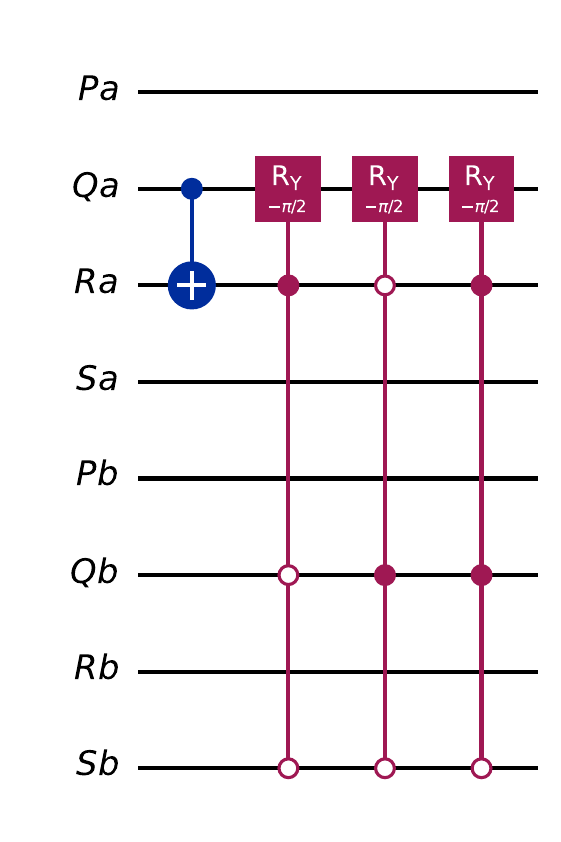}
    \caption{The unitary which helps bring the four-node connected components of the cases $[0,0,1]$, $[0,1,1]$, and $[0,1,0]$ to a proper form, without changing other determinant sectors unintentionally.}
    \label{fig:givens_E}
\end{figure}

Across all transition graphs, there are five more four-node connected components of the type considered above, i.e. where each vertex has two neighbors and the vertices form a cycle. There is one more from the cyan $[0,1,0]$ case and four from the red cases $[0,0,1]$ and $[0,1,1]$. It can be shown that the transformation $R_y(-\pi/2; Q\uparrow) CX_{Q \uparrow \rightarrow R \uparrow} U_2 U_1$ will bring \textit{all} those four-node connected components to a form where the transitions are realized with conditioned $-iY$ operators on $P \downarrow$ (with different factors multiplying $-iY$ depending on the subgraph: it was $1/\sqrt{3}$ in the example above). By controlling the $R_y$ gate on $Q \uparrow$ appropriately, we can make sure that it does not change other basis states unintentionally. The multicontrolled rotations on $Q \uparrow$ that we use in our intuitive circuit for $\exp \left(\theta \, ^{[1]} \hat{B}_{PQ}^{RS} \right)$ is shown in Fig.~\ref{fig:givens_E}.

\begin{figure}
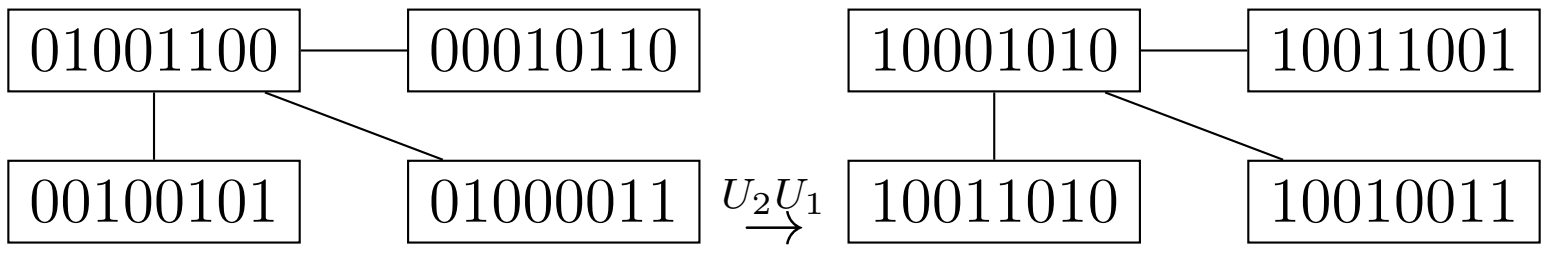

    \centering
\tikz \graph[grow right sep=20, nodes={draw,rectangle}] {
  a [as = $01001100$]  -- d [as = $00010110$],
  c [as = $00100101$] -- a -- b [as = $01000011$]
};
$\overset{U_2U_1}{\rightarrow}$
\tikz \graph[grow right sep=20,nodes={draw,rectangle}] {
  a [as = $10001010$]  -- d [as = $10011001$],
  c [as = $10011010$] -- a -- b [as = $10010011$]
};
\caption{The effect of $U_2U_1$ on one of the connected components from the blue transition graph.}
\label{fig:transition_blue_case_u2u1}
\end{figure}

\begin{figure}
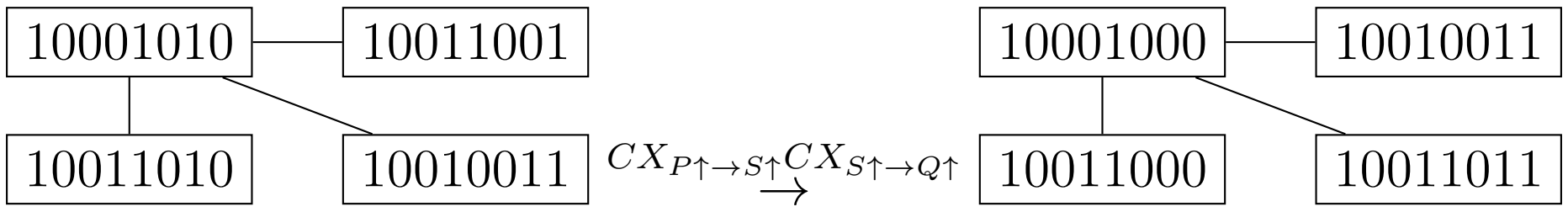

    \centering
\tikz \graph[grow right sep=20,nodes={draw,rectangle}] {
  a [as = $10001010$]  -- d [as = $10011001$],
  c [as = $10011010$] -- a -- b [as = $10010011$]
};
$\overset{CX_{P \uparrow \rightarrow S \uparrow} CX_{S \uparrow \rightarrow Q \uparrow}}{\rightarrow}$
\tikz \graph[grow right sep=20,nodes={draw,rectangle}] {
  a [as = $10001000$]  -- d [as = $10010011$],
  c [as = $10011000$] -- a -- b [as = $10011011$]
};
\caption{The effect of $CX_{P \uparrow \rightarrow S \uparrow} CX_{S \uparrow \rightarrow Q \uparrow}$ on the graph in Fig.~\ref{fig:transition_blue_case_u2u1} after $U_2 U_1$.}
\label{fig:transition_blue_case_cxs}
\end{figure}

We move on to consider the connected components from the blue transition graph. In Fig.~\ref{fig:transition_blue_case_u2u1}, we show the effect of $U_2U_1$ on one of the connected components.
We shall focus our attention on the state at the top left. The goal will essentially be to merge the three neighboring states. We shall start out by transforming with $CX_{P \uparrow \rightarrow S \uparrow} CX_{S \uparrow \rightarrow Q \uparrow}$, the effect of which is shown in Fig.~\ref{fig:transition_blue_case_cxs}.
We note that after this transformation the two states to the right in the graph differ only in the $S \uparrow$ position. Similar to our treatment of the other type of four-node connected component that we discussed above, we rotate at the position where the difference is. That is, we apply $R_y(-\pi/2)$ to $S \uparrow$, controlled on $Q \uparrow$ being $\ket{1}$ in this case (which leaves the two states to the left unchanged). The two states to the right in the graph will then change as follows:
\begin{align}
    \begin{split}
        & R_y\left(-\frac{\pi}{2}; S \uparrow \right) \ket{10010011} = \frac{1}{\sqrt{2}} \left( \ket{10010011} - \ket{10011011} \right), \\
        &R_y\left(-\frac{\pi}{2}; S \uparrow \right) \ket{10011011} = \frac{1}{\sqrt{2}} \left(  \ket{10010011} + \ket{10011011} \right).
    \end{split}
\end{align}
Taking the sum of the transformed states gives $\sqrt{2} \ket{10010011}$. If we multiply with the factor from $^{[1]} \hat{B}_{PQ}^{RS}$ (which is $-\frac{1}{2 \sqrt{3}}$ for both transitions from the point of view of the parent node), we get $-\frac{1}{\sqrt{6}} \ket{10010011}$.

We then apply $CX_{P\uparrow \rightarrow Q \uparrow}CX_{P\uparrow \rightarrow S\uparrow}$ which has no effect on the states to the left, but it transforms $-\frac{1}{\sqrt{6}} \ket{10010011}$ to $-\frac{1}{\sqrt{6}} \ket{10011001}$. This state differs from the state in the bottom left, $\ket{10011000}$, only in the $P \uparrow$ position. The factor from $^{[1]} \hat{B}_{PQ}^{RS}$ is $-\frac{1}{\sqrt{3}}$ for that state, and we would then like that the sum
\begin{equation*}
    -\frac{1}{\sqrt{3}} \ket{10011000} - \frac{1}{\sqrt{6}} \ket{10011001}
\end{equation*}
be transformed to
\begin{equation*}
  c \times \ket{10011000}
\end{equation*}
for some constant $c$. This state differs from the state of the parent node, $\ket{10001000}$, only in the $P \downarrow$ position. We can realize the transformation by applying $R_y\left(2 \times\left(\pi - \arctan \left(\frac{1}{\sqrt{2}} \right) \right) \right)$ to $P \uparrow$ controlled on $P \downarrow$ being in the $\ket{1}$ state (again, with more controls in the end circuit to not change other sectors). The coefficient $c$ is $\frac{1}{\sqrt{2}}$. We have then effectively merged the three child nodes in a way such that the transition from the parent is realized using $-i\frac{1}{\sqrt{2}}Y$ on $P \downarrow$. Looking from the point of view of one of the child nodes, they will transform to the parent node with the same $-i\frac{1}{\sqrt{2}}Y$ operator on $P \downarrow$, followed by a projection. As usual in the circuit implementation, the projection simply means that we add control qubits to the rotation on $P \downarrow$.

\begin{figure}
    \centering
    \includegraphics[width=0.5\linewidth]{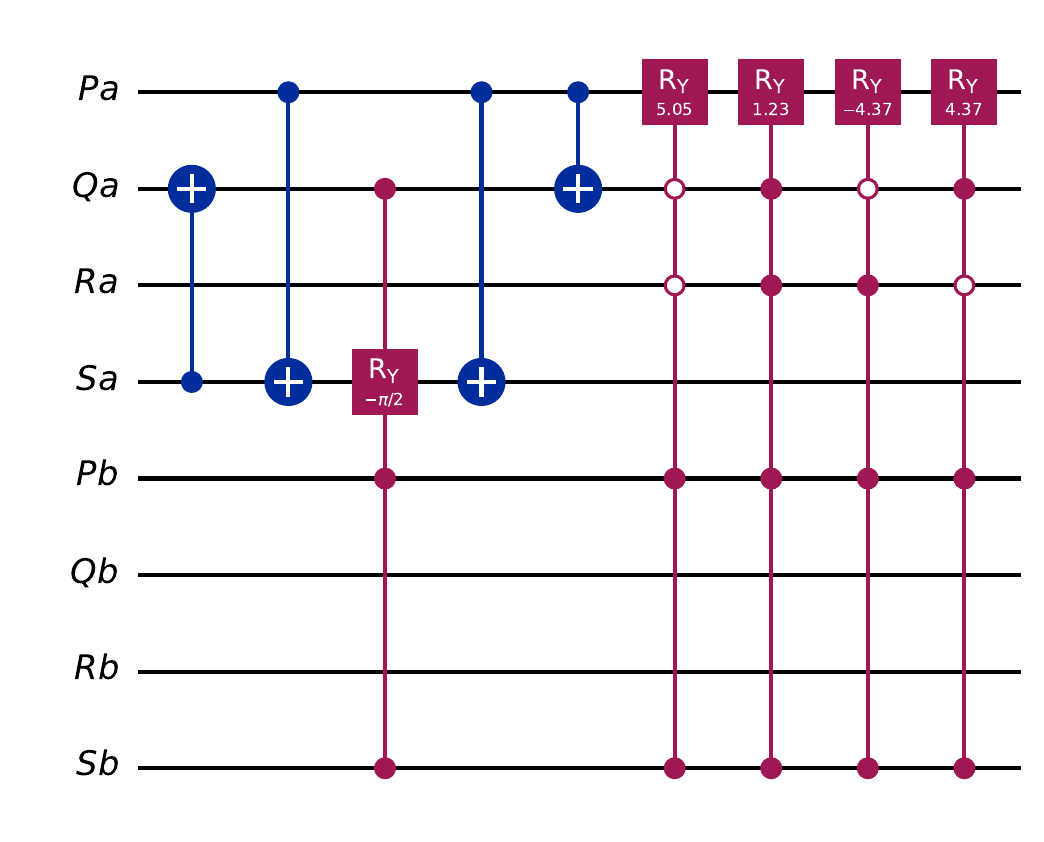}
    \caption{The unitary which - together with $U_2U_1$ - transforms the connected components from the blue transition graph to a proper form without compromising other sectors.}
    \label{fig:givens_oe}
\end{figure}

The treatment of the $15$ remaining four-node subgraphs of the blue transition graph is similar. The only differences between the transformations of the subgraphs are the angles for the rotation on $P \uparrow$ which will vary depending on the factors from $^{[1]} \hat{B}_{PQ}^{RS}$, and the control qubits for the rotation. Otherwise, the result is the exact same in that the transitions end up being realized with $\pm i\frac{1}{\sqrt{2}}Y$ on $P \downarrow$. The circuit which carries through the desired transformation on the blue four-node connected components is shown in Fig.~\ref{fig:givens_oe}.

\begin{figure}
    \centering
    \includegraphics[width=0.8\linewidth]{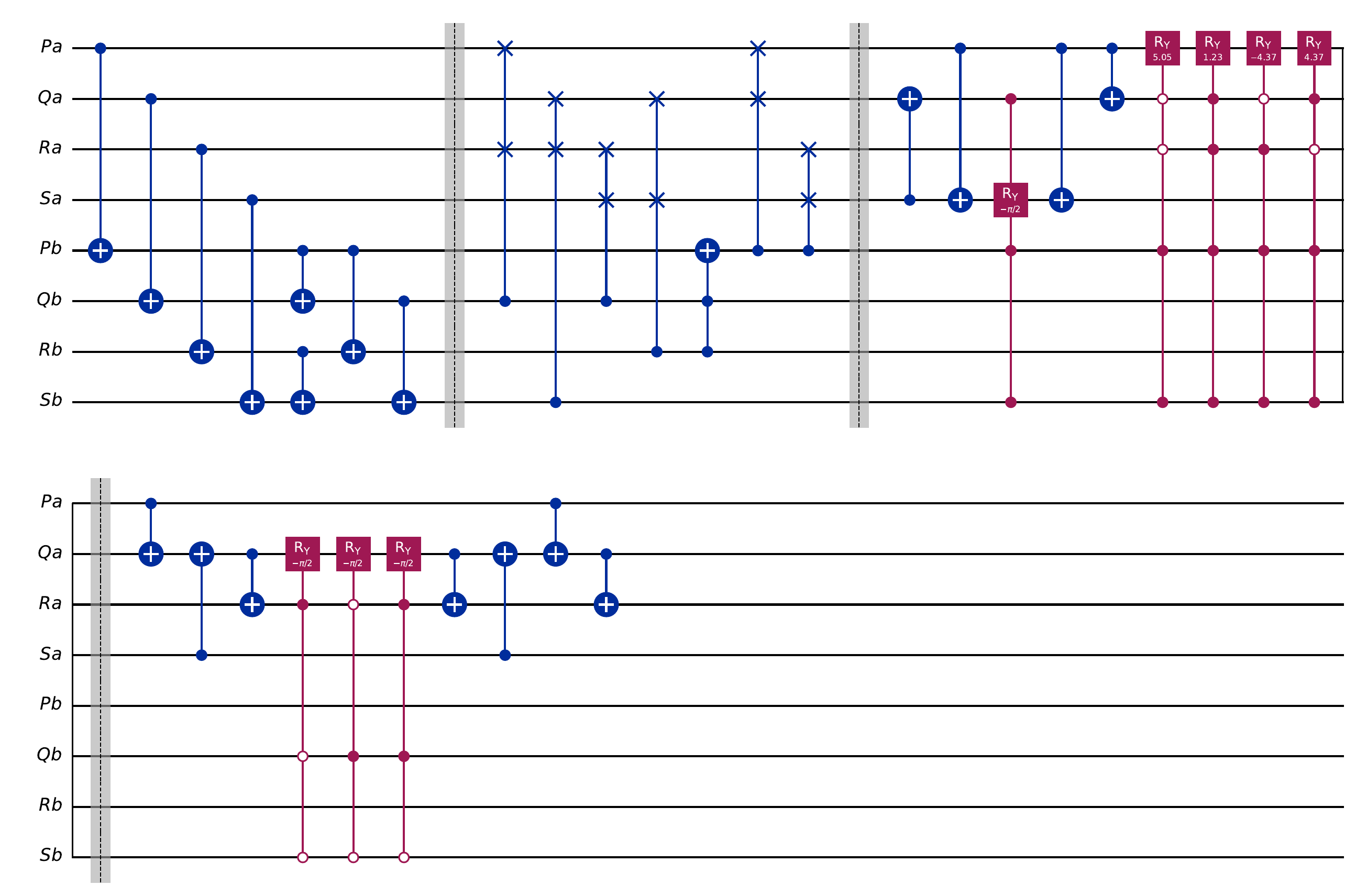}
    \caption{The frame for the blue, cyan, and red cases. Barriers are used to distinguish the different circuit elements.}
    \label{fig:frame_blue_red_cyan}
\end{figure}

We have considered the transformations of the two different types of four-node connected components separately. In the full circuit, we add the circuit in Fig.~\ref{fig:givens_oe} after $U_2U_1$ but before the circuit in Fig.~\ref{fig:givens_E}. The $CX$s in the circuit in Fig.~\ref{fig:givens_oe} will change some of the states that we talked about in the discussion that led us to the circuit in Fig.~\ref{fig:givens_E}. This is not a problem, however, since we can always naively undo those $CX$s before composing with the Fig.~\ref{fig:givens_E} circuit, and then add the $CX$s again afterwards. We do this in the final circuit. The frame which transforms the blue, cyan, and red determinants to the desired basis is shown in its entirety in Fig.~\ref{fig:frame_blue_red_cyan}.

\begin{figure}
    \centering
    \includegraphics[width=0.8\linewidth]{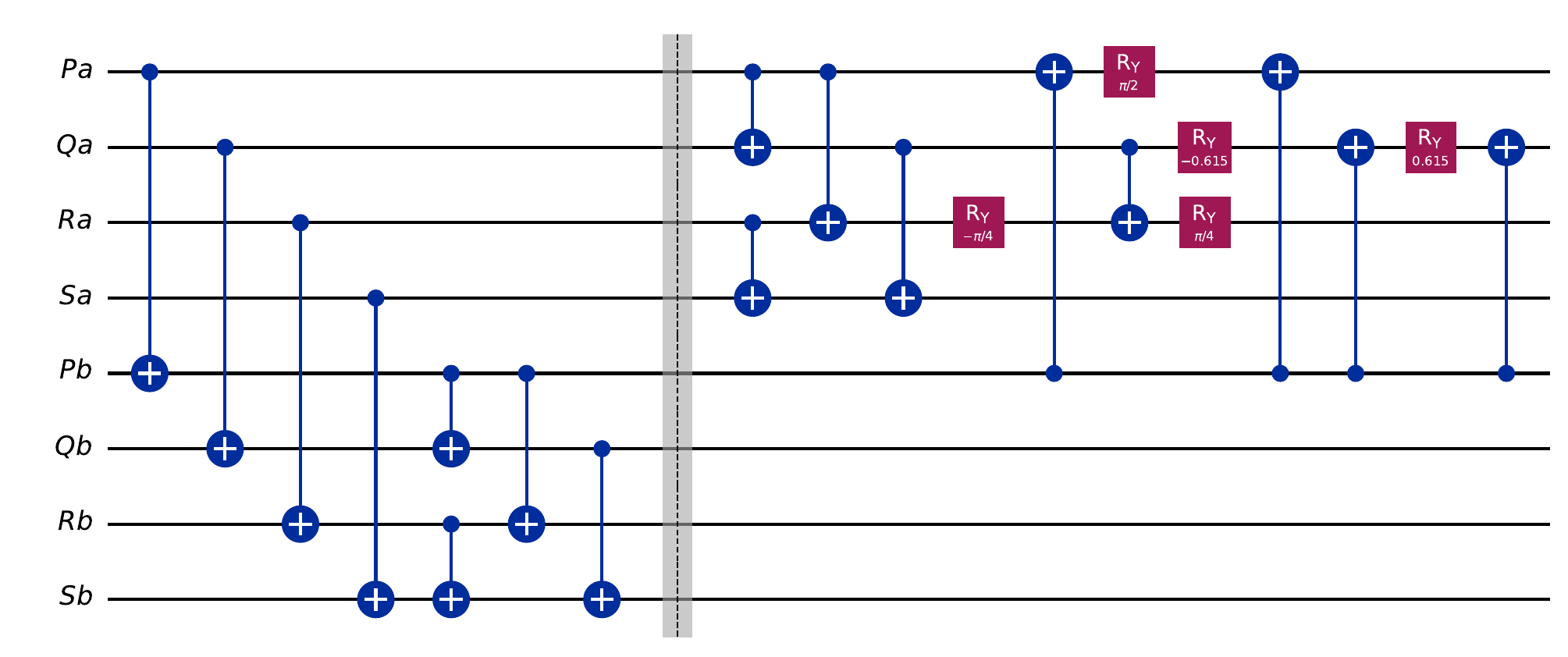}
    \caption{The frame for the brown case.}
    \label{fig:u1_v_prime}
\end{figure}

We shall not spend much time discussing the brown case. We use a frame that consists of $U_1$ followed by a unitary which was found using a search algorithm in the agentic workflow. The frame is shown in Fig.~\ref{fig:u1_v_prime}.

\subsubsection{Quantum circuit} 
The final circuit which realizes $\exp \left(\theta \, ^{[1]} \hat{B}_{PQ}^{RS} \right)$ is shown in Fig.~\ref{fig:1_a_pqrs_high_level} in the main text. The circuit applies the brown frame and transforms the brown states first. The actual rotations on $P \downarrow$ for the brown states are realized with a construction similar to one that was used for $\exp \left(\theta \, ^{[0]} \hat{B}_{PQ}^{RS} \right)$: We perform half the required rotation twice with two distinct rotations. When the pattern qubits are in the right state, the rotation angles add and give the full rotation. When they are not, the signs of the rotation angles will be opposite, and the rotations cancel. We realize this by conjugating one of the rotations with multicontrolled $X$ ($MCX$) gates with the pattern qubits as controls.

After having taken care of the brown states, we undo the part of the brown frame circuit which is not shared with the frame for the remaining states, and we apply the full frame for those. For the rotations on $P \downarrow$ in this frame, we control on $6$ or $7$ qubits, and we can realize the many multicontrolled rotations with a single $UCR_y$ gate. When all the non-trivial gates are decomposed with similar techniques as described in previous sections, the total number of two-qubit gates is $376$ for the intuitive circuit.

\end{document}